\documentclass[11pt,letterpaper,oneside]{article}
\newif\ifShowDisclosure   \ShowDisclosurefalse

\newcommand{\PaperTitle}{Joint Multiplier Bootstrap With Leave-Out Standardization%
  \texorpdfstring{\\[2pt]}{\space}for Growing-Order U-Statistics and Maxima}
\newcommand{\RunningTitle}{Joint Bootstrap for U-Statistics and Maxima}
\newcommand{\AuthorNames}{Haozhen Shu and Tianming Zhu}
\newcommand{\AuthorLine}{%
    \AuthorNames\par
    {\small National Institute of Education, Nanyang Technological University\par}
    {\small\href{mailto:haozhen.shu@nie.edu.sg}{haozhen.shu@nie.edu.sg}\qquad
           \href{mailto:tianming.zhu@nie.edu.sg}{tianming.zhu@nie.edu.sg}\par}}

\newcommand{\displaytitle}{%
  {\linespread{1.08}\fontsize{16}{20}\selectfont\bfseries\spaceskip=.26em\relax \PaperTitle\par}}

\usepackage[margin=1in]{geometry}
\usepackage{fancyhdr}

\usepackage[T1]{fontenc}
\usepackage{lmodern,amsmath,amssymb,amsthm,booktabs,array,xcolor,graphicx}
\usepackage[round,authoryear]{natbib}
\bibpunct{(}{)}{;}{a}{}{,}
\definecolor{blueink}{HTML}{14344B}
\definecolor{accent}{HTML}{00695F}
\usepackage[hidelinks]{hyperref}
\hypersetup{pdfauthor={\AuthorNames},pdfsubject={High-dimensional inference}}
\allowdisplaybreaks[2]

\newtheorem{theorem}{Theorem}
\newtheorem{proposition}[theorem]{Proposition}
\newtheorem{lemma}[theorem]{Lemma}
\newtheorem{corollary}[theorem]{Corollary}
\theoremstyle{definition}\newtheorem{assumption}{Assumption}
\theoremstyle{remark}\theoremstyle{plain}
\newcounter{algorithm}
\makeatletter
\newcommand{\fps@algorithm}{htbp}
\newcommand{\ftype@algorithm}{4}
\newcommand{\ext@algorithm}{loa}
\newenvironment{algbox}[1]{%
  \@float{algorithm}[htbp]%
  \refstepcounter{algorithm}%
  \linespread{1.18}\selectfont\small
  \hrule height 0.85pt\vspace{4pt}%
  \noindent\textbf{Algorithm~\thealgorithm.} \textbf{#1}\par\vspace{3pt}%
  \hrule height 0.4pt\vspace{5pt}%
}{%
  \vspace{4pt}\hrule height 0.85pt%
  \end@float
}
\makeatother
\newcommand{\E}{\mathbb E}
\newcommand{\PP}{\mathbb P}
\newcommand{\R}{\mathbb R}
\newcommand{\Q}{\mathcal Q}
\newcommand{\La}{\mathcal L}
\newcommand{\He}{\operatorname{He}}
\newcommand{\var}{\operatorname{Var}}
\newcommand{\Cov}{\operatorname{Cov}}
\newcommand{\diag}{\operatorname{diag}}
\newcommand{\tr}{\operatorname{tr}}

\newcommand{\norm}[1]{\lVert #1\rVert}
\newcommand{\mx}[1]{\norm{#1}_\infty}
\newcommand{\db}{d_{\mathcal R}}

\newcommand{\ind}{\mathbf 1}

\newcommand{\cA}{\mathcal A}
\newcommand{\tS}{\widetilde\Sigma}
\newcommand{\tsig}{\widetilde\sigma}
\newcommand{\tZ}{\widetilde Z}

\newcommand{\dd}{\,\mathrm d}

\newcommand{\doi}[1]{\href{https://doi.org/#1}{doi:\nolinkurl{#1}}}
\newcommand{\arx}[1]{\href{https://arxiv.org/abs/#1}{arXiv:\nolinkurl{#1}}}
\IfFileExists{pict2e.sty}{\usepackage{pict2e}}{}
\makeatletter
\@ifpackageloaded{pict2e}{}{%
  \ifdefined\pdfliteral
    \let\PlotLiteral\pdfliteral
  \else\ifdefined\pdfextension
    \def\PlotLiteral#1{\pdfextension literal {#1}}%
  \else
    \def\PlotLiteral#1{}%
  \fi\fi
  \def\PlotStroke#1{\put(0,0){\PlotLiteral{q .996264 0 0 .996264 0 0 cm
      \strip@pt\@wholewidth\space w 1 J 1 j #1 S Q}}}%
  \def\Line(#1,#2)(#3,#4){\PlotStroke{#1 #2 m #3 #4 l}}%
  \def\polyline(#1,#2){\def\PlotPath{#1 #2 m}\PlotMore}%
  \def\PlotMore{\@ifnextchar({\PlotNext}{\PlotStroke{\PlotPath}}}%
  \def\PlotNext(#1,#2){\edef\PlotPath{\PlotPath\space #1 #2 l}\PlotMore}%
}
\makeatother

\hypersetup{pdftitle={\PaperTitle},bookmarksopen=true,bookmarksopenlevel=1,
  bookmarksdepth=2,plainpages=false,linktoc=page}
\definecolor{repoink}{HTML}{12568D}
\newcommand{\CodeRepository}{%
  \href{https://github.com/shuhaozhen1/JointBootstrap}{\textcolor{repoink}{\texttt{JointBootstrap}}}}

\makeatletter
\renewcommand*\l@section[2]{\vskip .2pt\@dottedtocline{1}{0em}{2.65em}{#1}{#2}}
\newcommand{\ArticleLayout}{%
  \renewcommand\section{\@startsection{section}{1}{\z@}%
    {-2.6ex plus -0.5ex minus -.2ex}{1.1ex plus .2ex}{\normalfont\large\bfseries\raggedright}}%
  \renewcommand\subsection{\@startsection{subsection}{2}{\z@}%
    {-2.0ex plus -.4ex minus -.2ex}{.8ex plus .2ex}{\normalfont\normalsize\bfseries}}%
  \def\@seccntformat##1{\csname the##1\endcsname\csname suffix@##1\endcsname\quad}%
  \def\suffix@section{.}%
  \renewcommand{\refname}{REFERENCES}%
}
\newcommand{\SupplementLayout}{%
  \newgeometry{margin=.96in,top=.95in,bottom=.94in,headheight=14pt}%
  \linespread{1.04}%
  \renewcommand\normalsize{%
    \@setfontsize\normalsize{10.95}{13.6}%
    \abovedisplayskip 11pt plus 3pt minus 6pt
    \belowdisplayskip \abovedisplayskip
    \abovedisplayshortskip 0pt plus 3pt
    \belowdisplayshortskip 6.5pt plus 3.5pt minus 3pt
    \let\@listi\@listI}%
  \renewcommand\small{\@setfontsize\small{10}{12}}%
  \renewcommand\footnotesize{\@setfontsize\footnotesize{9}{11}}%
  \renewcommand\scriptsize{\@setfontsize\scriptsize{8}{9.5}}%
  \renewcommand\large{\@setfontsize\large{12}{14}}%
  \renewcommand\Large{\@setfontsize\Large{14.4}{18}}%
  \renewcommand\LARGE{\@setfontsize\LARGE{17.28}{22}}%
  \normalsize
  \setlength{\parindent}{1.4em}%
  \setlength{\topskip}{11pt}%
  \setlength{\maxdepth}{5.5pt}%
  \setlength{\bibsep}{3.4pt}%
  \setlength{\headwidth}{\textwidth}%
  \pagestyle{fancy}\fancyhf{}%
  \fancyhead[L]{\small\RunningTitle}%
  \fancyhead[R]{\small Supplementary Material}%
  \fancyfoot[C]{\thepage}%
  \renewcommand{\headrulewidth}{0.3pt}%
  \setcounter{page}{1}\renewcommand{\thepage}{S\arabic{page}}%
  \setcounter{section}{0}\renewcommand{\thesection}{S\arabic{section}}%
  \setcounter{equation}{0}\renewcommand{\theequation}{S\arabic{equation}}%
  \setcounter{theorem}{0}\renewcommand{\thetheorem}{S\arabic{theorem}}%
  \setcounter{table}{0}\renewcommand{\thetable}{S\arabic{table}}%
  \setcounter{figure}{0}\renewcommand{\thefigure}{S\arabic{figure}}%
  \setcounter{algorithm}{0}\renewcommand{\thealgorithm}{S\arabic{algorithm}}%
  \renewcommand{\theHsection}{supp.\arabic{section}}%
  \renewcommand{\theHequation}{supp.\arabic{equation}}%
  \renewcommand{\theHtheorem}{supp.\arabic{theorem}}%
  \renewcommand{\theHtable}{supp.\arabic{table}}%
  \renewcommand{\theHfigure}{supp.\arabic{figure}}%
  \renewcommand{\theHalgorithm}{supp.\arabic{algorithm}}%
}
\makeatother

\newenvironment{suppalgbox}[1]{%
  \par\addvspace{0.9\baselineskip}%
  \noindent\begin{minipage}{\linewidth}%
  \refstepcounter{algorithm}%
  \linespread{1.18}\selectfont\small
  \hrule height 0.85pt\vspace{4pt}%
  \noindent\textbf{Algorithm~\thealgorithm.} \textbf{#1}\par\vspace{3pt}%
  \hrule height 0.4pt\vspace{5pt}%
}{%
  \vspace{4pt}\hrule height 0.85pt%
  \end{minipage}%
  \par\addvspace{0.9\baselineskip}%
}

\begin{document}

\begingroup
\ArticleLayout
\addtocontents{toc}{\protect\setcounter{tocdepth}{-1}}
\pdfbookmark[0]{Article}{article-start}

\begin{center}
\displaytitle
\medskip
{\linespread{1.12}\normalsize\AuthorLine}
\bigskip
{\bfseries ABSTRACT\par}
\end{center}
\noindent
Adaptive high-dimensional mean tests combine multilinear U-statistics across orders with a maximum-type statistic for unknown signal sparsity, yet existing theory typically relies on weak dependence, fixed orders, or asymptotic independence.
To enable valid joint inference under strong dependence and nonnormal limits, we develop a multiplier bootstrap sharing one random weight per observation across a linear score, completely degenerate U-statistics of growing orders, and a coordinatewise maximum.
We establish general Gaussian and conditional bootstrap approximations uniformly over rectangles, allowing singular covariances, exponential dimension growth, and diverging orders.
Building on this general theory, we resolve two key practical obstacles: unknown feature scales and an unknown common mean in two-sample testing.
Using exact leave-out standardization and a cross-sample bootstrap, we prove joint validity and consistency, show how naive shortcuts can fail, and give polynomial-time algorithms.
Power analysis further shows that every individual fixed order can be indispensable and that growing orders detect signals missed by all fixed-order collections and the maximum.
Simulations and a breast cancer pathway study demonstrate the method's finite-sample calibration and adaptivity.

\medskip\noindent
\textbf{Keywords.} Adaptive testing, Behrens--Fisher problem, Gaussian chaos,\\
\mbox{High-dimensional inference}, Bootstrap approximation, Sparse detection.

\section{INTRODUCTION}\label{sec:intro}

Adaptive high-dimensional inference frequently combines multi-order U-statistics with a maximum-type statistic to maintain power across unknown signal sparsity regimes.
A canonical example arises in modern biomedical studies testing whether high-dimensional molecular profiles differ in mean across two clinical groups.
In the breast cancer gene-expression study of Section~\ref{sec:realdata}, curated biological pathways exhibit sharply different marginal evidence patterns: some yield small $p$-values at linear or quadratic orders, whereas others are missed by quadratic sums in our cohort yet yield small $p$-values at higher orders or the maximum.
Because low-order sums pool weak shifts while higher orders target concentrated ones, selecting a single statistic requires knowing signal sparsity in advance.

Adaptive tests avoid this choice by combining statistics across sparsity regimes: a quadratic score targets dense shifts, a maximum targets isolated shifts, and intermediate powers bridge the two \citep{Xu,He,KP}.
How efficiently these scores combine depends on their null overlap: Bonferroni adjustments waste power when rejections overlap, whereas assuming independence distorts size under strong dependence.
Joint resampling procedures estimate this overlap directly \citep{Zhou,Kong}, for example via label permutation under exchangeability \citep{Xu} or parametric Gaussian resampling from estimated covariances \citep{LinPan}.

Existing high-dimensional theory still leaves three core gaps.
First, many U-statistic adaptive tests impose mixing or cumulant conditions yielding independent normal limits across fixed orders \citep{ZWS} and asymptotic independence from the maximum \citep{He}, alongside related sum-and-maximum independence results \citep{FJLL}.
Under strong dependence such as a common factor, however, orders two and above can remain strongly dependent nonnormal Gaussian chaos despite being uncorrelated.
Recent work allowing nonnormal limits or growing orders addresses several related settings: a single quadratic score \citep{WX}, a single growing-order U-statistic \citep{HAO}, collections whose leading Hoeffding projections are all quadratic \citep{CH,LFPW,CB}, or a growing-order extension under coordinate independence noted in Remark~2.3 of \citet{He}.
Alternatively, evaluating $\ell_q$ norms directly on the sample mean \citep{GF,KP} retains repeated-observation V-statistic terms at even integer powers, so some existing sufficient conditions impose stricter polynomial dimension constraints such as $d=o(n)$ for centered Euclidean balls and stricter rates for general convex sets \citep{FK}, or polynomial-in-$n$ bounds for whitened multi-norm tests \citep{KP}.
Distinct-observation U-statistics remove these diagonal biases while estimating powers of the population mean without bias, and hence extend naturally to high-dimensional regimes.

Even with U-statistics, however, feasible calibration faces two further obstacles.
In two-sample testing with an unknown common mean, Gaussian approximation of the sampling law does not ensure bootstrap validity: multiplying observations directly reintroduces the common mean, whereas subtracting group means before weighting introduces dependence and distorts the quadratic bootstrap variance \citep{WX}.
Units also matter sharply at high orders, where rescaling one feature by ten multiplies its sixth-order contribution by a million, yet full-sample variance plug-in couples each product with its denominator and can induce biases that accumulate across features \citep{FZWZ}.
Leave-out variance corrections have been developed for quadratic mean tests \citep{PA,FS}, and while \citet{He} note feature standardization as a weighting strategy, jointly calibrating leave-out standardized growing-order scores with a maximum under strong dependence remains undeveloped.

We develop a unified joint multiplier bootstrap for a linear score, general completely degenerate multilinear U-statistics of growing orders, and a coordinatewise maximum.
In Section~\ref{sec:calib}, we share a single random weight per observation across all features, orders, and the maximum, calibrating the entire collection simultaneously through minimum empirical upper-tail $p$-values without estimating the covariance matrix.
Under marginal sub-Gaussian tail and moment-equivalence conditions that permit singular covariances and nonnormal limits, Theorem~\ref{main:joint} establishes uniform rectangle approximations for both the sampling and conditional bootstrap laws relative to a common Gaussian sample, allowing exponential dimension growth alongside diverging orders. We apply this framework directly to one-sample mean testing in Section~\ref{sec:onesample}.

Section~\ref{sec:method} addresses unknown feature scales and two-sample testing with an unknown common mean, unequal sample sizes, and unequal covariances through exact leave-out standardization and a cross-sample multiplier bootstrap.
Under the additional scale and odd-order cancellation conditions of Theorem~\ref{main:lo}, both feasible procedures retain the high-dimensional joint null approximation and asymptotic level.
We establish sufficient conditions for consistency accounting for scale estimation, illustrate two natural plug-in and naive weighting failure modes, and develop exact recursions for raw scores alongside accuracy-controlled polynomial-cost approximations for leave-out scores.
For the raw one-sample test with unit marginal variances, Section~\ref{sec:power} investigates power and order choice, showing both that omitting any individual fixed order, odd or even, can eliminate power and that adding a growing order can detect moving-sparsity signals missed by all fixed-order collections and the maximum.
Sections~\ref{sec:experiments}--\ref{sec:discussion} present simulation studies, a breast cancer pathway application, and concluding remarks. All technical proofs, algorithmic details, and additional numerical results are provided in the Supplementary Material.

Throughout the paper, for a vector $\mathbf w=(w_1,\ldots,w_d)^\top\in\R^d$, write its $\ell_q$-norm as $\|\mathbf w\|_q=(\sum_{j=1}^d|w_j|^q)^{1/q}$ for $1\le q<\infty$ and its $\ell_\infty$-norm as $\mx{\mathbf w}=\max_{1\le j\le d}|w_j|$, and let $\mathbf I_d$ and $\mathbf 1_d$ denote the $d\times d$ identity matrix and the $d$-vector of ones.
For a real random variable $Y$, write its $L^p$-norm as $\|Y\|_{L^p}=(\E|Y|^p)^{1/p}$ for $p\ge1$.
For a real number $x$, let $\lfloor x\rfloor$ and $\lceil x\rceil$ denote its floor and ceiling, and for a finite set $A$, let $|A|$ denote its cardinality.
We denote the deterministic set of positive integer orders by $\Q$, with largest order $Q=\max\Q$ and total number of combined scores $s=|\Q|+1$ including the maximum.
Let $\ind\{\cdot\}$ denote the indicator function, $\varnothing$ the empty set, $(m)_q=m!/(m-q)!$ the falling factorial (with $(m)_0=1$ and empty products equal to $1$), $B$ the number of bootstrap draws, $\La(\cdot)$ and $\La^*(\cdot)$ sampling and conditional laws given the data, $\xrightarrow{\PP}$ convergence in probability, and $\Phi$ the standard normal distribution function with upper quantiles $z_t=\Phi^{-1}(1-t)$.
For sequences $a_n$ and $b_n>0$, write $a_n=O(b_n)$ if $|a_n|/b_n$ is bounded, $a_n=o(b_n)$ if $a_n/b_n\to0$, $a_n\asymp b_n$ if both $a_n=O(b_n)$ and $b_n=O(a_n)$, and $a_n\sim b_n$ if $a_n/b_n\to1$, with $O_{\PP}(\cdot)$ and $o_{\PP}(\cdot)$ denoting the corresponding stochastic orders in probability.
For laws $P,P'$ on $\R^s$, define the rectangle distance $\db(P,P')=\sup_{C\in\mathcal R_s}|P(C)-P'(C)|$ over all products of intervals $\mathcal R_s$ in $\R^s$.
Asymptotics hold as the sample size grows, allowing $d$, data distributions, $\Q$, and $\cA_q$ to vary with sample size.

\section{JOINT APPROXIMATION FOR GROWING-ORDER U-STATISTICS AND A MAXIMUM}\label{sec:calib}

\subsection{Joint Gaussian and Multiplier Bootstrap Approximation}\label{sec:theory}

To calibrate an adaptive test that combines U-statistics across orders with a coordinatewise maximum, we must approximate their joint distribution under the null hypothesis.
This subsection establishes a general joint Gaussian and multiplier bootstrap approximation for centered high-dimensional vectors; Section~\ref{sec:onesample} applies it directly to one-sample mean testing.

Let $\mathbf X_1,\ldots,\mathbf X_n$ be independent copies of a centered random vector in $\R^d$ with covariance $\boldsymbol\Sigma=(\Sigma_{jl})$, and write $X_{ij}$ for feature $j$ of observation $i$.
Fix a nonempty order set $\Q\subseteq\{1,\ldots,n\}$.

For each $q\in\Q$, let $\cA_q:(\R^d)^q\to\R$ be a deterministic symmetric multilinear form, meaning that $\cA_q$ is invariant to permuting its arguments and linear in each argument with the others held fixed; the order-two inner product $\cA_2(\mathbf x,\mathbf y)=\mathbf x^\top\mathbf y$ is a leading example.
For any subset $I\subseteq\{1,\ldots,n\}$ of size $q$, symmetry ensures that $\cA_q(\mathbf X_I)$ is well defined regardless of how the elements of $I$ are ordered.
Define
\begin{equation}\label{m:poly}
 U_q=\binom nq^{-1/2}\sum_{|I|=q}\cA_q(\mathbf X_I),
 \qquad
 M_0=\mx{\mathbf W_0},\qquad
 \mathbf W_0=n^{-1/2}\sum_{i=1}^n\mathbf X_i ,
\end{equation}
and form $\mathbf U=((U_q)_{q\in\Q},M_0)$ with the finite orders listed in increasing order.
Any two summands with distinct index sets involve at least one observation appearing in only one of them, so conditioning on the remaining observations gives mean zero by linearity and centering.
Consequently, all $(n)_q/q!$ summands in $U_q$ are pairwise uncorrelated with common variance $\E\{\cA_q(\mathbf X_1,\ldots,\mathbf X_q)^2\}$, and U-statistics of different orders are uncorrelated as well.
Dividing the sum by $\{(n)_q/q!\}^{1/2}$ in \eqref{m:poly} therefore sets the variance of $U_q$ equal to $D_q=\var(U_q)=\E\{\cA_q(\mathbf X_1,\ldots,\mathbf X_q)^2\}$.

In the mean tests of this paper, we specialize to the coordinate-product forms. For vectors $\mathbf x_i=(x_{i1},\ldots,x_{id})^\top$, this gives
\begin{equation}\label{m:diagonal}
 \cA_q(\mathbf x_1,\ldots,\mathbf x_q)=
 \sum_{j=1}^d x_{1j}\cdots x_{qj},\qquad
 D_q=\sum_{j,l=1}^d\Sigma_{jl}^{q}.
\end{equation}
For illustration, at order one $U_1=\sum_{j=1}^d W_{0j}$ aggregates the normalized coordinate sums, while at orders two and four distinct index sets contribute $\mathbf X_i^\top\mathbf X_k$ and $\sum_{j=1}^d X_{ij}X_{kj}X_{lj}X_{mj}$, respectively.

To construct a common Gaussian reference, let $\mathbf g_1,\ldots,\mathbf g_n$ be independent $N_d(\mathbf0,\boldsymbol\Sigma)$ vectors matching the zero mean of the centered observations $\mathbf X_1,\ldots,\mathbf X_n$ and sharing their covariance matrix $\boldsymbol\Sigma$.
Evaluating the same statistics \eqref{m:poly} on this Gaussian sample yields $\mathbf U^{\mathbf g}=((U_q^{\mathbf g})_{q\in\Q},M_0^{\mathbf g})$ with
\begin{equation}\label{m:gauss}
 U_q^{\mathbf g}=\binom nq^{-1/2}\sum_{|I|=q}\cA_q(\mathbf g_I),
 \qquad M_0^{\mathbf g}=\mx{n^{-1/2}\sum_{i=1}^n\mathbf g_i}.
\end{equation}
To approximate this joint law without estimating $\boldsymbol\Sigma$, we generate iid multipliers $\xi_1,\ldots,\xi_n$ independently of the data, drawn from either the Rademacher distribution (equal probabilities on $-1$ and $1$) or the standard normal distribution.
Applying \eqref{m:poly} to the weighted observations $\xi_i\mathbf X_i$ gives the bootstrap vector $\mathbf U^*=((U_q^*)_{q\in\Q},M_0^*)$ with
\begin{equation}\label{m:star}
 U_q^*=\binom nq^{-1/2}\sum_{|I|=q}
       \left(\prod_{i\in I}\xi_i\right)\cA_q(\mathbf X_I),
 \qquad M_0^*=\mx{n^{-1/2}\sum_{i=1}^n\xi_i\mathbf X_i}.
\end{equation}
Sharing each observation's multiplier across all orders and the maximum enables the bootstrap to capture the joint dependence among the scores, including how often they exceed their cutoffs simultaneously.

We evaluate distributional accuracy through the rectangle distance $\db$, so that every score may receive its own cutoff.

\begin{assumption}\label{ass:tail}
In suitable common units, $\min_j\Sigma_{jj}\ge1$, and the coordinates are uniformly sub-Gaussian with
$\max_j\E\exp(X_{1j}^2/B_0^2)\le2$ for a fixed $B_0<\infty$.
\end{assumption}
\begin{assumption}\label{ass:kernel}
For every $q\in\Q$, $D_q>0$.
For fixed $p>2$ and $K_0\ge1$, every such $q$ satisfies
\begin{equation}\label{m:kernel}
 \|\cA_q(\mathbf X_1,\ldots,\mathbf X_q)\|_{L^p}
 \le K_0^q\|\cA_q(\mathbf X_1,\ldots,\mathbf X_q)\|_{L^2}.
\end{equation}
\end{assumption}

By Lemma~\ref{lem:projection} in the supplementary material, the moment-equivalence bound \eqref{m:kernel} holds whenever all linear projections satisfy
\begin{equation}\label{ass:errors}
 \|\mathbf u^\top\mathbf X_1\|_{L^p}\le K_0\|\mathbf u^\top\mathbf X_1\|_{L^2}
 \qquad\text{for every deterministic }\mathbf u\in\R^d.
\end{equation}
This projection condition holds automatically for Gaussian vectors, even with singular covariance, and for linear transformations of independent standardized variables with uniformly bounded $p$th moments.
At $p=4$, \citet{MZ} adopt this condition for covariance estimation, and an equivalent quadratic-form bound appears in Assumption~2 of \citet{WX} for two-sample testing.
The necessity of the moment-equivalence bound is illustrated in Section~\ref{discussion} of the supplementary material, where dropping \eqref{m:kernel} invalidates the approximation even for bounded coordinates.

Set $\ell=\log(2dn)$ and $\gamma=\min\{1/2-1/p,1/4\}$.
\begin{theorem}\label{main:joint}
Under Assumptions~\ref{ass:tail} and~\ref{ass:kernel}, suppose that as $n\to\infty$,
\begin{equation}\label{m:general}
 \ell^3\log n\,(\log\log n)^2=o(n),\qquad
 Q\le\frac{2\gamma}{3}\frac{\log n}{\log\log n}
 \quad\text{eventually}.
\end{equation}
Then for either multiplier distribution,
\begin{equation}\label{m:core}
 \db(\La(\mathbf U),\La(\mathbf U^{\mathbf g}))\to0,\qquad
 \db(\La^*(\mathbf U^*),\La(\mathbf U^{\mathbf g}))\xrightarrow{\PP}0 .
\end{equation}
\end{theorem}

By the triangle inequality, \eqref{m:core} implies $\db(\La(\mathbf U),\La^*(\mathbf U^*))\xrightarrow{\PP}0$. That is, the conditional bootstrap law approximates the sampling law of $\mathbf U$ uniformly over all hyperrectangles in $\R^s$, and in particular uniformly over all coordinatewise cutoff vectors.
Three features of \eqref{m:general} and \eqref{m:core} stand out.
First, the dimension ceiling in \eqref{m:general} is nearly optimal under Assumptions~\ref{ass:tail} and~\ref{ass:kernel}, even though it simultaneously accommodates growing-order U-statistics.
Indeed, Proposition~\ref{jb:lower} of the supplementary material constructs observations satisfying both assumptions for which \eqref{m:core} already fails for the maximum alone when $(\log d)^3\log n\asymp n$, leaving at most a $(\log\log n)^2$ gap in sample size between \eqref{m:general} and impossibility.
Within this regime, the dimension may grow exponentially as $d=\lfloor\exp(n^\nu)\rfloor$ for any $\nu<1/3$, while $\Q$ may include every integer through $Q=\lfloor\log n/(6\log\log n)\rfloor$ at $p=4$.
Our result complements the single-statistic approximation in \citet[Proposition~8]{HAO} and work on quadratic-leading collections \citep{CB,LFPW,CH} by treating a growing set of symmetric multilinear forms jointly with a coordinatewise maximum under both sampling and conditional multiplier laws.

Second, using a common Gaussian sample permits singular covariances and nonnormal, dependent limits rather than forcing independent normality as under mixing conditions \citep{He,ZWS}.
For the inner-product form, letting $\lambda_1,\ldots,\lambda_d$ be the eigenvalues of $\boldsymbol\Sigma$ and $\zeta_j\stackrel{\mathrm{iid}}{\sim}N(0,1)$, Section~\ref{sec:chisq} of the supplementary material shows that $U_2^{\mathbf g}/\sqrt{D_2}$ is asymptotically equivalent to $\sum_{j=1}^d\lambda_j(\zeta_j^2-1)/\{2\sum_{j=1}^d\lambda_j^2\}^{1/2}$, related to Theorem~1 of \citet{WX}.
When all coordinates coincide with unit variance, this reduces to $(\zeta_1^2-1)/\sqrt2$, nonlinearly linked to the maximum via $\E(U_2^{\mathbf g}/d\mid M_0^{\mathbf g})=\sqrt{(n-1)/(2n)}\{(M_0^{\mathbf g})^2-1\}$.

Third, distinct-observation products eliminate diagonal V-statistic biases that restrict some direct norm tests.
For instance, Lemma~3.4 of \citet{KP} includes a sufficient condition requiring $d(\log n/n)^{2/5}\to0$, and in the independent standardized Beta design of Section~\ref{sec:sim-one}, $\boldsymbol\Sigma=\mathbf I_d$ and $\E\|\mathbf W_0\|_4^4-3d=-3d/(2n)$ while independent coordinates give fluctuations of order $\sqrt d$, so this bias dominates whenever $d/n^2\to\infty$.
Extending the diagonal-free principle at order two \citep{CQ,ChenICM} to all $q\in\Q$ keeps dimension dependence strictly logarithmic in \eqref{m:general}.
We next apply Theorem~\ref{main:joint} to construct a calibrated one-sample mean test.

\subsection{A Direct Application to One-Sample Mean Testing}\label{sec:onesample}

Consider independent vectors $\mathbf X_i=\boldsymbol\mu+\boldsymbol\varepsilon_i\in\R^d$ ($i=1,\ldots,n$) with iid mean-zero errors having covariance $\boldsymbol\Sigma$, and test $H_0:\boldsymbol\mu=\boldsymbol\mu_0$ against $H_1:\boldsymbol\mu\ne\boldsymbol\mu_0$.
Write $\boldsymbol\Delta=\boldsymbol\mu-\boldsymbol\mu_0$ and $\widetilde{\mathbf X}_i=\mathbf X_i-\boldsymbol\mu_0=\boldsymbol\Delta+\boldsymbol\varepsilon_i$.
Under $H_0$, $\widetilde{\mathbf X}_i=\boldsymbol\varepsilon_i$ is already centered, so Theorem~\ref{main:joint} applies directly to the raw scores $(U_q,M_0)$ and shared-multiplier draws $(U_q^*,M_0^*)$ defined by evaluating \eqref{m:poly}--\eqref{m:diagonal} and \eqref{m:star} on $\widetilde{\mathbf X}_1,\ldots,\widetilde{\mathbf X}_n$.

Fix a nominal level $\alpha\in(0,1)$ and an order set $\Q$ in advance.
Under a shift $\boldsymbol\Delta$, the normalized score has mean $\binom nq^{-1/2}\E_{\boldsymbol\Delta}U_q=\sum_{j=1}^d\Delta_j^q$, which equals $\|\boldsymbol\Delta\|_q^q$ at even orders and a signed sum across features at odd orders.
For two-sided testing, we take absolute values at odd orders after summing over features, noting for example that $|U_1|/(d\sqrt n)$ is the absolute average difference across features.
This forms $\mathbf S=(S_q)_{q\in\Q\cup\{\infty\}}$ with $S_q=U_q$ for even $q$, $S_q=|U_q|$ for odd $q$, and $S_\infty=M_0$, together with $B$ conditionally independent bootstrap vectors $\mathbf S^{*(1)},\ldots,\mathbf S^{*(B)}$ computed from $(U_q^*,M_0^*)$ using shared multipliers across all orders and the maximum.
We combine these scores by calibrating their minimum empirical upper-tail $p$-value jointly \citep{RW,Zhou,Kong}, as summarized in Algorithm~\ref{alg:calib}, which we reuse unchanged in Section~\ref{sec:method}.

\begin{algbox}{Joint Minimum-$p$-Value Calibration}\label{alg:calib}
\noindent\textbf{Input:} Observed score vector $\mathbf S=(S_q)_{q\in\Q\cup\{\infty\}}$ (with absolute values at odd orders), $B$ conditionally independent joint bootstrap draws $\mathbf S^{*(1)},\ldots,\mathbf S^{*(B)}$ generated with shared multipliers, and nominal level $\alpha\in(0,1)$.
\begin{enumerate}
\setlength{\itemsep}{2pt}\setlength{\parskip}{0pt}
\item \emph{Marginal upper-tail $p$-values.} For each $q\in\Q\cup\{\infty\}$ and $x\in\R$, compute
\[
 \widehat p_q(x)=\frac1B\sum_{b=1}^B\ind\{S_q^{*(b)}\ge x\},
 \qquad
 P_{\min}(\mathbf x)=\min_{q\in\Q\cup\{\infty\}}\widehat p_q(x_q).
\]
\item \emph{Joint $p$-value and decision.} Evaluate $P_{\min}(\mathbf S)$ and $P_{\min}(\mathbf S^{*(b)})$ ($b=1,\ldots,B$), compute
\begin{equation}\label{m:rank}
 \widehat p_{\mathrm{joint}}
 =\frac1B\sum_{b=1}^B\ind\bigl\{P_{\min}(\mathbf S^{*(b)})\le P_{\min}(\mathbf S)\bigr\},
\end{equation}
and reject $H_0$ if $\widehat p_{\mathrm{joint}}\le\alpha$.
\end{enumerate}
\noindent\textbf{Output:} Joint bootstrap $p$-value $\widehat p_{\mathrm{joint}}$ and test decision.
\end{algbox}

Algorithm~\ref{alg:calib} admits an equivalent simultaneous-cutoff formulation, summarized as Algorithm~\ref{alg:cutoff} of the supplementary material, that links directly to the rectangle bound of Theorem~\ref{main:joint}.
Letting $c_q(u)$ denote the $\lceil Bu\rceil$th smallest bootstrap value of score $q$, counting ties separately, this formulation chooses the smallest level $\widehat u$ on $\mathcal G_B=\{k/B:k=\lceil B(1-\alpha)\rceil,\ldots,B\}$ for which at least $\lceil B(1-\alpha)\rceil$ joint draws satisfy $S_q^{*(b)}\le c_q(\widehat u)$ simultaneously, and rejects when $S_q>c_q(\widehat u)$ for some $q$.
Its exact equivalence to Algorithm~\ref{alg:calib}, including ties, and its asymptotic validity are established in Proposition~\ref{prop:equiv} and Section~\ref{sec:proof-prop2} of the supplementary material.
Whereas \citet[equations~(16)--(17)]{KP} scale component norms by marginal critical values and calibrate the maximum of the resulting ratios, Algorithm~\ref{alg:calib} uses empirical marginal tail ranks to enforce a common quantile level across heterogeneous nonnormal scores \citep{RW}.
Moreover, dividing each $U_q$ and its bootstrap draws by $\sqrt{D_q}$ leaves every marginal $p$-value and the final decision unchanged, so the unknown variances $D_q$ need not be estimated.

Write $m_q=\E_{\boldsymbol\Delta}U_q=\{(n)_q/q!\}^{1/2}\sum_{j=1}^d\Delta_j^q$ and $\mathcal V_q=\var_{\boldsymbol\Delta}(U_q)$, retaining $D_q$ for the null variance.
\begin{proposition}\label{main:onesamp}
Suppose the errors $\boldsymbol\varepsilon_i$ and the forms \eqref{m:diagonal} satisfy the conditions of Theorem~\ref{main:joint}, and $s^2\log(2s)=o(B)$ with $s=|\Q|+1$.
For either multiplier law, Algorithm~\ref{alg:calib} rejects with probability $\alpha+o(1)$ under $H_0$.
Under location shifts with the error distribution unchanged, its power tends to one whenever either
\begin{equation}\label{m:onesamp-snr}
 \max_{q\in\Q}\frac{|m_q|}{\sqrt{\mathcal V_q+sD_q}}\to\infty
 \qquad\text{or}\qquad
 \frac{\sqrt n\,\mx{\boldsymbol\Delta}}{\sqrt{\ell\max_j\Sigma_{jj}}}\to\infty.
\end{equation}
\end{proposition}

Condition \eqref{m:onesamp-snr} ensures consistency whenever some order's signal $|m_q|$ dominates its alternative fluctuation $\sqrt{\mathcal V_q}$ and multiplicity allowance $\sqrt{sD_q}$, or when $M_0$ detects an isolated shift, with no upper bound on $\boldsymbol\Delta$ because uncentered signal terms add coherently in $U_q$ but cancel across distinct multiplier products in $U_q^*$.

\section{LEAVE-OUT STANDARDIZATION AND TWO-SAMPLE INFERENCE}\label{sec:method}

Because rescaling a single feature by ten multiplies its contribution to $U_6$ by a million, standardizing features by their standard deviations is essential for scale invariance \citep{LLM}.
When feature scales are unknown, estimating them from the full sample lets observations enter both a product and its denominator, potentially inducing coordinatewise biases that accumulate across features.
We prevent this reuse through leave-out (LO) standardization, estimating each denominator exclusively from observations outside the product. In the two-sample case, we further remove the unknown common mean via cross-sample differences for the U-statistics and within-sample centering for the maximum.
Throughout this section, $(T_q,M)$ denotes the LO standardized scores, distinct from the raw scores $(U_q,M_0)$ of Section~\ref{sec:calib}.

\subsection{Leave-Out Standardization in One Sample}\label{sec:lo-one}

In the one-sample setting of Section~\ref{sec:onesample} with $\widetilde{\mathbf X}_i=\mathbf X_i-\boldsymbol\mu_0$ and unknown feature standard deviations $\sigma_j>0$, plugging in the full-sample second moment couples each product with its denominator and can drive the null rejection probability to one despite uniform variance consistency, as Proposition~\ref{main:fail} illustrates in the two-sample case and Proposition~\ref{prop:onefail} of the supplementary material confirms in the one-sample case.
Following the leave-out principle of \citet{PA}, we fix $\Q$ with $Q<n$ and estimate $\sigma_j^2$ for each subset $I\subseteq\{1,\ldots,n\}$ with $|I|\le Q$ exclusively from the observations outside $I$:
\[
 V_{I,j}=\frac{1}{n-|I|}\sum_{i\notin I}\widetilde X_{ij}^2,
 \qquad V_j=V_{\varnothing,j}=\frac1n\sum_{i=1}^n\widetilde X_{ij}^2.
\]
Conditional on the leave-out denominator $V_{I,j}$, the numerator product $\prod_{i\in I}\widetilde X_{ij}$ has mean zero under $H_0$.
Throughout Section~\ref{sec:method}, any exact term with a zero denominator is set to zero in both the observed statistics and bootstrap draws.

With $\mathbf W=n^{-1/2}\sum_{i=1}^n\widetilde{\mathbf X}_i$ and $\mathbf W^*=n^{-1/2}\sum_{i=1}^n\xi_i\widetilde{\mathbf X}_i$ for iid Rademacher or standard normal multipliers $\xi_1,\ldots,\xi_n$, the one-sample LO statistics and their bootstrap counterparts are
\begin{equation}\label{m:one}
\begin{aligned}
 T_q&=\binom nq^{-1/2}\sum_{|I|=q}\sum_{j=1}^d
 \frac{\prod_{i\in I}\widetilde X_{ij}}{V_{I,j}^{q/2}},
 &M&=\max_{1\le j\le d}\frac{|W_j|}{\sqrt{V_j}},\\
 T_q^*&=\binom nq^{-1/2}\sum_{|I|=q}\sum_{j=1}^d
 \frac{\prod_{i\in I}(\xi_i\widetilde X_{ij})}{V_{I,j}^{q/2}},
 &M^*&=\max_{1\le j\le d}\frac{|W_j^*|}{\sqrt{V_j}}.
\end{aligned}
\end{equation}
All orders and the maximum share the same multipliers per draw while denominators remain fixed at their observed values. Assembling $\mathbf S$ and $\mathbf S^{*(b)}$ with absolute values at odd orders, we apply Algorithm~\ref{alg:calib}.
Theorem~\ref{main:lo}(a) below shows that \eqref{m:one} preserves the joint approximation of the known-scale oracle.

\subsection{A Cross-Sample Multiplier Bootstrap for Two-Sample Testing}\label{sec:lo-two}

Consider two independent samples $\mathbf X_i=\boldsymbol\mu_X+\boldsymbol\varepsilon_i$ ($i=1,\ldots,n_1$) and $\mathbf Y_k=\boldsymbol\mu_Y+\boldsymbol\eta_k$ ($k=1,\ldots,n_2$) in $\R^d$ with iid mean-zero errors within each group and possibly unequal covariances $\boldsymbol\Sigma_X$ and $\boldsymbol\Sigma_Y$.
Writing $\boldsymbol\Delta=\boldsymbol\mu_X-\boldsymbol\mu_Y$, we test $H_0:\boldsymbol\Delta=\mathbf0$ against $H_1:\boldsymbol\Delta\ne\mathbf0$.
Let $n_m=\min(n_1,n_2)$, $n_e=n_1n_2/(n_1+n_2)$, and $\mathbf W=\sqrt{n_e}\,(\overline{\mathbf X}-\overline{\mathbf Y})$, and fix $\Q$ in advance with $Q+2\le n_m$.

For ordered lists $I=(i_1,\ldots,i_q)$ and $J=(k_1,\ldots,k_q)$ of distinct indices from the first and second samples, cross-sample differences eliminate the unknown common mean with $\E\{\prod_{r=1}^q(X_{i_rj}-Y_{k_rj})\}=\Delta_j^q$.
The ordered cross-sample product average equals equation~(4.2) of \citet[Section~4.1]{He}, and our raw score multiplies it by $n_e^{q/2}/\sqrt{q!}$. We attach a leave-out variance denominator to each product and reuse the same pairings in the cross-sample bootstrap.
Excluding all $2q$ indices in $I$ and $J$, define the retained sample mean $\overline X_{-I,j}=(n_1-|I|)^{-1}\sum_{i\notin I}X_{ij}$ and unbiased variance $\widehat\sigma_{X,j}^2(I)=(n_1-|I|-1)^{-1}\sum_{i\notin I}(X_{ij}-\overline X_{-I,j})^2$, with $\widehat\sigma_{Y,j}^2(J)$ analogous, and combine them into
\[
 V_j(I,J)=n_e\left\{\frac{\widehat\sigma_{X,j}^2(I)}{n_1}
                      +\frac{\widehat\sigma_{Y,j}^2(J)}{n_2}\right\},
 \qquad V_j=V_j(\varnothing,\varnothing).
\]
Summing over all $(n_1)_q(n_2)_q$ ordered list pairs $(I,J)$ uses both samples in full and defines the two-sample LO scores
\begin{equation}\label{m:two}
 T_q=\frac{n_e^{q/2}}{\sqrt{q!}\,(n_1)_q(n_2)_q}
  \sum_{I,J}\sum_{j=1}^d
 \frac{\prod_{r=1}^q(X_{i_rj}-Y_{k_rj})}{V_j(I,J)^{q/2}},
 \qquad M=\max_{1\le j\le d}\frac{|W_j|}{\sqrt{V_j}}.
\end{equation}
Conditional on the leave-out denominator $V_j(I,J)$, the numerator product $\prod_{r=1}^q(X_{i_rj}-Y_{k_rj})$ has mean zero under $H_0$.
When all retained variances are positive, $T_2$ is proportional to the quadratic statistic of \citet{FS} and $M$ is the largest absolute Welch statistic.

For one bootstrap draw, generate $n_1+n_2$ i.i.d. Rademacher or standard normal multipliers $\xi_i^X$ and $\xi_k^Y$ independently of the data.
If the common null mean $\boldsymbol\mu=\boldsymbol\mu_X=\boldsymbol\mu_Y$ were known, the weighted pair contrast would be $\xi_i^X(X_{ij}-\mu_j)-\xi_k^Y(Y_{kj}-\mu_j)$.
Since each observation in \eqref{m:two} is already paired with an independent partner from the other sample that is unbiased for $\boldsymbol\mu$ under $H_0$, substituting $Y_{kj}$ for the first $\mu_j$ and $X_{ij}$ for the second gives $\xi_i^X(X_{ij}-Y_{kj})-\xi_k^Y(Y_{kj}-X_{ij})$, yielding the cross-sample replacement
\begin{equation}\label{m:swap}
 X_{ij}-Y_{kj}\quad\longmapsto\quad
 w_{ik}(X_{ij}-Y_{kj}),\qquad w_{ik}=\xi_i^X+\xi_k^Y .
\end{equation}
For the maximum, we center each sample at its own mean as in equation~(3) of \citet{XY} and set $\mathbf W^*=\sqrt{n_e}\{n_1^{-1}\sum_{i=1}^{n_1}\xi_i^X(\mathbf X_i-\overline{\mathbf X})-n_2^{-1}\sum_{k=1}^{n_2}\xi_k^Y(\mathbf Y_k-\overline{\mathbf Y})\}$.
Keeping all denominators fixed gives the joint bootstrap scores
\begin{equation}\label{m:boot}
 T_q^*=\frac{n_e^{q/2}}{\sqrt{q!}\,(n_1)_q(n_2)_q}
  \sum_{I,J}\sum_{j=1}^d
  \frac{\prod_{r=1}^q\{w_{i_rk_r}(X_{i_rj}-Y_{k_rj})\}}{V_j(I,J)^{q/2}},
 \quad
 M^*=\max_{1\le j\le d}\frac{|W_j^*|}{\sqrt{V_j}},
\end{equation}
which we assemble across $B$ draws with absolute values at odd orders and calibrate via Algorithm~\ref{alg:calib}.
Whereas the quadratic randomization of \citet{WX} eliminates the common mean by forming disjoint within-group pairs, under LO standardization every extra observation introduced into the numerator would also need to be excluded from the variance estimate.
Our cross-sample rule \eqref{m:swap} lets already paired observations center one another with no extra deletions, preserving the exact pairings and LO denominators of \eqref{m:two} at every order.
By contrast, Proposition~\ref{main:fail} shows that separately weighting observations or group-centered residuals can collapse null rejection toward zero even at order two.

\subsection{Joint Approximation and Power in One and Two Samples}\label{sec:plugin}

Let $\boldsymbol\Sigma=\Cov(\mathbf W)$ denote the contrast covariance matrix, where $\boldsymbol\Sigma=\Cov(\boldsymbol\varepsilon_1)$ in the one-sample case and $\boldsymbol\Sigma=n_e(\boldsymbol\Sigma_X/n_1+\boldsymbol\Sigma_Y/n_2)$ in the two-sample case, with $\sigma_j^2=\Sigma_{jj}>0$ and correlation matrix $\mathbf R=(R_{jl})$ given by $R_{jl}=\Sigma_{jl}/(\sigma_j\sigma_l)$.
To define the common Gaussian reference $\mathbf T^{\mathbf g}=((T_q^{\mathbf g})_{q\in\Q},M^{\mathbf g})$, let $\mathbf g_1,\ldots,\mathbf g_n\stackrel{\mathrm{iid}}{\sim}N_d(\mathbf0,\boldsymbol\Sigma)$ in the one-sample case, and let $\mathbf g_1^X,\ldots,\mathbf g_{n_1}^X\stackrel{\mathrm{iid}}{\sim}N_d(\mathbf0,\boldsymbol\Sigma_X)$ and $\mathbf g_1^Y,\ldots,\mathbf g_{n_2}^Y\stackrel{\mathrm{iid}}{\sim}N_d(\mathbf0,\boldsymbol\Sigma_Y)$ be independent in the two-sample case.
We then obtain $\mathbf T^{\mathbf g}$ by evaluating \eqref{m:one} or \eqref{m:two} on these centered Gaussian samples with every variance estimate for feature $j$ replaced by the known scale $\sigma_j^2$.
We compare $\mathbf T^{\mathbf g}$ with $\mathbf T=((T_q)_{q\in\Q},M)$ and $\mathbf T^*=((T_q^*)_{q\in\Q},M^*)$, where rectangle approximation directly covers two-sided cutoffs $|T_q|\le r$ at odd orders.

Define $D_q=\sum_{j,l=1}^d R_{jl}^q$, which equals $\var(T_q^{\mathbf g})$ in the one-sample case.
In the two-sample case, Section~\ref{s:rows} of the supplementary material shows that $\var(T_q^{\mathbf g})=D_q\{1+O(q^2/n_m)\}$ uniformly over $\Q$ under the order-growth condition of Theorem~\ref{main:lo}(b).
To prevent nearly cancelling signed terms at odd orders from amplifying scale-estimation errors, we assume the following bound, which holds automatically under nonnegative correlations or even-only order grids.
\begin{assumption}\label{ass:kappa}
For some fixed $C_0\ge1$, $\sum_{j,l=1}^d |R_{jl}|^q\le C_0 D_q$ for every odd $q\in\Q$.
\end{assumption}

Set $n_e=n$ in the one-sample case and $n_e=n_1n_2/(n_1+n_2)$ in the two-sample case, and define the standardized shift vector $\boldsymbol\theta=(\theta_1,\ldots,\theta_d)^\top$ with coordinates $\theta_j=\sqrt{n_e}\,\Delta_j/\sigma_j$.
Let $m_q=(g_q/\sqrt{q!})\sum_{j=1}^d\theta_j^q$ and $\mathcal V_q$ be the mean and variance under $\boldsymbol\Delta$ of the oracle score replacing each variance estimate in $T_q$ by $\sigma_j^2$, and set $\bar m_q=(g_q/\sqrt{q!})\sum_{j=1}^d|\theta_j|^q$, where $g_q=\sqrt{(n)_q/n^q}$ in the one-sample case and $g_q=1$ in the two-sample case.

\begin{theorem}\label{main:lo}
Suppose that Assumption~\ref{ass:kappa} holds and $\min_j\sigma_j\ge c_0$ for a fixed $c_0>0$.
Impose the sub-Gaussian tail bound of Assumption~\ref{ass:tail} and the linear projection condition \eqref{ass:errors} on the following error distributions.
\begin{enumerate}
\setlength{\itemsep}{2pt}\setlength{\parskip}{0pt}
\item[\textup{(a)}] In the one-sample case, let $\boldsymbol\varepsilon_1$ satisfy both bounds, use \eqref{m:one} with $Q<n$, and assume that $\ell=\log(2dn)$ satisfies $\ell^3\log n\,(\log\log n)^2=o(n)$ and $Q\le(2\gamma/3)\log n/\log\log n$ eventually.
\item[\textup{(b)}] In the two-sample case, let $\boldsymbol\varepsilon_1$ and $\boldsymbol\eta_1$ satisfy both bounds separately with common constants $B_0,p,K_0$, use \eqref{m:two} and \eqref{m:boot} with $Q+2\le n_m$, and assume the same dimension and order conditions as in part~(a) with $n_m=\min(n_1,n_2)$ in place of $n$ and $\ell=\log(2dn_m)$.
\end{enumerate}
Under $H_0$, for either Rademacher or standard normal multipliers,
\begin{equation}\label{m:box}
 \db(\La(\mathbf T),\La(\mathbf T^{\mathbf g}))\to0,\qquad
 \db(\La^*(\mathbf T^*),\La(\mathbf T^{\mathbf g}))\xrightarrow{\PP}0,
\end{equation}
and for fixed $\alpha\in(0,1)$ with $s^2\log(2s)=o(B)$ and $s=|\Q|+1$, Algorithm~\ref{alg:calib} rejects with probability $\alpha+o(1)$.
Under location shifts with centered error distributions unchanged, its power tends to one whenever either
\begin{equation}\label{m:lo-snr}
 \max_{q\in\Q}\frac{|m_q|}{\sqrt{\mathcal V_q+sD_q+(q^2/n)\bar m_q^2}}\to\infty
 \qquad\text{or}\qquad
 \frac{\mx{\boldsymbol\theta}}{\sqrt\ell}\to\infty,
\end{equation}
with $n_m$ in place of $n$ in \eqref{m:lo-snr} in the two-sample case of part~(b).
\end{theorem}

Theorem~\ref{main:lo} preserves the full dimension and order range of Theorem~\ref{main:joint} despite estimating feature scales and eliminating the unknown common mean, with $n_m$ governing rates in part~(b) for arbitrary sample-size ratios $n_1/n_2$ and contrast lower bound $\min_j\sigma_j\ge c_0$ even allowing zero variance in one group.
Here Lemma~\ref{lem:projection} of the supplementary material supplies the moment-equivalence bound \eqref{m:kernel} for the transformed inputs, while nondegeneracy follows for the contrast since $D_q\ge d$ for even $q$ and Assumption~\ref{ass:kappa} gives $D_q\ge d/C_0$ for odd $q$.
Part~(b) builds on two-sample quadratic and quadratic-leading degenerate U-statistic resampling \citep{HLP,CSYZ,WX} by treating growing orders jointly with the maximum.
Write $N=n$ in the one-sample case and $N=n_m$ in the two-sample case.
The term $(q^2/N)\bar m_q^2$ in \eqref{m:lo-snr} reflects scale-estimation error on the signal.
The finite-order condition holds along any order with $m_q\ne0$ if $\mathcal V_q+sD_q=o(m_q^2)$ and $q\bar m_q=o(\sqrt N\,|m_q|)$.
The latter bound is automatic for even orders or common-sign shifts, where $\bar m_q=|m_q|$. It prevents scale noise from masking a nearly cancelling signal at an odd order.

The next proposition illustrates why cross-sample weighting and leave-out standardization matter even in a simple independent Gaussian model.
\begin{proposition}\label{main:fail}
In the two-sample case with $n_1=n_2=n$, let all entries be independent with $X_{ij}\sim N(1,1)$ and $Y_{kj}\sim N(1,t^2)$ for any fixed $t>0$, including $t=1$, so $H_0:\boldsymbol\mu_X=\boldsymbol\mu_Y$ holds.
Assume $d/n^2\to\infty$ with $\log d=O(\log n)$, use Rademacher multipliers, fix $\alpha=0.05$, and let $B\to\infty$.
Consider the quadratic test at nominal level $0.05$ that rejects $H_0$ when the observed quadratic score exceeds the empirical $0.95$-quantile of its $B$ bootstrap draws.
\begin{enumerate}
\setlength{\itemsep}{2pt}\setlength{\parskip}{0pt}
\item[\textup{(a)}] \emph{Separate weighting.} Keeping $T_2$ and $V_j(I,J)$, replacing $w_{ik}(X_{ij}-Y_{kj})$ in \eqref{m:boot} by either $\xi_i^X X_{ij}-\xi_k^Y Y_{kj}$ or $\xi_i^X(X_{ij}-\overline X_j)-\xi_k^Y(Y_{kj}-\overline Y_j)$ drives the rejection probability to $0$.
\item[\textup{(b)}] \emph{Proposed cross-sample LO.} With the scores $T_2$ and $T_2^*$ in \eqref{m:two} and \eqref{m:boot}, the rejection probability tends to $0.05$.
\item[\textup{(c)}] \emph{Full-sample standardization.} Replacing $V_j(I,J)$ by the full-sample Welch variance $V_j$ in both $T_2$ and $T_2^*$ drives the rejection probability to $1$, and the same holds for any fixed-order joint test in Algorithm~\ref{alg:calib} with $2\in\Q$.
\end{enumerate}
\end{proposition}

Proposition~\ref{main:fail} requires neither skewness nor dependence.
In part~(a), separate uncentered weighting reintroduces the common mean while group-mean centering couples distinct observations, inflating bootstrap cutoffs to orders $d$ and $d/n$ against the $\sqrt d$ scale of $T_2$.
In part~(c), letting $T_F$ denote the resulting full-sample standardized quadratic statistic, substituting $V_j$ yields the exact identity $T_F=2^{-1/2}\sum_{j=1}^d(W_j^2/V_j-1)$.
Despite uniform consistency $\max_j|V_j-(1+t^2)/2|\xrightarrow{\PP}0$, Jensen's inequality induces an $O(n^{-1})$ positive mean bias per feature, shifting $T_F/\sqrt d$ upward by order $\sqrt d/n\to\infty$ while a single conditionally centered cross-sample bootstrap draw satisfies $T_F^*/\sqrt d=O_{\PP}(1+\sqrt d/n^2)$.
Failure at order two immediately rules out joint rectangle approximation to the same Gaussian reference.

\subsection{Efficient Computation of Raw and Leave-Out Scores}\label{sec:comp}

Direct enumeration of all finite-order products is infeasible, because at $n=100$ the sixth-order score alone involves $(100)_6/6!>1.19\times10^9$ products per feature on every bootstrap draw, and leave-out standardization further attaches a subset-dependent denominator to every product.
We compute raw scores exactly and approximate leave-out scores across all orders up to $Q$ simultaneously in polynomial time by exploiting elementary symmetric recursions and decoupling the denominators.

In the one-sample case, the raw sum over all $q$-subsets is the degree-$q$ elementary symmetric polynomial, evaluated for all $q\le Q$ in a single descending pass of $O(nQ)$ updates per feature, with bootstrap draws simply replacing $\widetilde X_{ij}$ by $\xi_i\widetilde X_{ij}$.
In the two-sample case, expanding the paired product separates the two groups so that raw observed scores follow from one elementary symmetric pass per sample, while expanding $(\xi_i^X+\xi_k^Y)(x_i-y_k)$ into four group-separable terms yields an exact three-index generating-polynomial recursion for each raw bootstrap draw.

For one-sample LO scores, the leave-out variance $V_{I,j}$ is additive over the deleted observations, so a Gamma-integral representation decouples $V_{I,j}^{-q/2}$ into a product of single-observation factors.
Evaluating the elementary symmetric recursion at $L_g$ common quadrature nodes then produces all orders simultaneously with order-specific weights.
For two-sample LO scores, group recentering prevents the Gamma integral from factorizing, so whenever $V_j>0$ we expand $V_j(I,J)^{-q/2}$ in a degree-$L_t$ Taylor series in $\delta=\{V_j(I,J)-V_j\}/V_j$ around $V_j$, tracking the deleted sums and centered sums of squares within each sample via an augmented generating-polynomial recursion.

Table~\ref{tab:comp} summarizes the resulting operation counts for the coordinate-product kernels across all orders through $Q$ together with the maximum and the $O(sB\log B)$ calibration step of Algorithm~\ref{alg:calib}.
\begin{table}[htbp]
\linespread{1.08}\footnotesize\centering
\caption{Operation counts for evaluating the coordinate-product scores through $Q$ together with the maximum, where $n_+=n_1+n_2$, $s=|\Q|+1$, $L_g$ is the number of one-sample Gamma quadrature nodes, and $L_t$ is the two-sample Taylor series degree. The final column combines the observed scores, $B$ bootstrap draws, and the $O(sB\log B)$ sorting cost of Algorithm~\ref{alg:calib}.}\label{tab:comp}
\begin{tabular*}{\linewidth}{@{\extracolsep{\fill}}llll@{}}
\toprule
Procedure & Observed scores & One bootstrap draw & Full test ($B$ draws)\\
\midrule
One sample, raw & $O(dnQ)$ & $O(dnQ)$ & $O(BdnQ+sB\log B)$\\
One sample, LO (quadrature) & $O(L_gdnQ)$ & $O(L_gdnQ)$ & $O(BL_gdnQ+sB\log B)$\\
Two samples, raw & $O(d(n_+Q+Q^2))$ & $O(dn_+Q^3)$ & $O(Bdn_+Q^3+sB\log B)$\\
Two samples, LO (Taylor) & $O(dn_+Q^4L_t^3)$ & $O(dn_+Q^4L_t^3)$ & $O(Bdn_+Q^4L_t^3+sB\log B)$\\
\bottomrule
\end{tabular*}
\end{table}
The raw recursions are exact. The LO rows give the costs of numerical approximations with $L_g$ quadrature nodes or Taylor degree $L_t$.
For fixed $Q$, $L_g$, and $L_t$, the total cost grows linearly in $d$, $n_+$, and $B$ aside from sorting.
Section~\ref{sec:comp-details} of the supplementary material gives the recursions and proofs. Proposition~\ref{prop:trunc-acc} and Corollary~\ref{cor:quad-acc} give sufficient growth rates for $L_t$ and $L_g$ to preserve Theorem~\ref{main:lo} in exact arithmetic.

\section{POWER AND THE CHOICE OF ORDERS}\label{sec:power}

We now examine what power gains justify including intermediate, odd, and growing orders once a test already combines the quadratic score and the maximum.
To isolate order selection cleanly, we work in the one-sample model of Section~\ref{sec:onesample} with known unit marginal variances, applying raw scores and Algorithm~\ref{alg:calib} at nominal level $\alpha$.
Let $\boldsymbol\theta=(\theta_1,\ldots,\theta_d)^\top=\sqrt n\,\boldsymbol\Delta$ denote the standardized shift vector, and define the expected signal of $U_q$ in null standard deviations as
\begin{equation}\label{m:drift}
 \eta_q=\frac{\E_{\boldsymbol\theta}U_q}{\sqrt{D_q}}
 =\sqrt{\frac{\binom nq}{n^q D_q}}\sum_{j=1}^d\theta_j^q ,
\end{equation}
where $D_q$ is defined in \eqref{m:diagonal}.
Throughout this section, $d>n\to\infty$, $\Q$ is a deterministic nonempty set of positive integers, and $s^2\log(2s)=o(B)$ with $s=|\Q|+1$.

\subsection{The Cost of Omitting an Order}\label{sec:power-omit}

Under independent Gaussian noise, Theorem~3.3 of \citet{KP23} shows that direct $\ell_q$-norm tests have nested consistency sets across finite orders $1\le p<q<\infty$: consistency at a finite order implies consistency at every higher finite order.
Under correlation, however, distinct-observation U-statistics behave very differently.
In the equicorrelated model of \citet{KG} with common correlation $\rho\in(0,1)$, we have $D_q=d+d(d-1)\rho^q$: raising $q$ reduces the correlation variance term while shrinking weak shift terms $\theta_j^q$ ($|\theta_j|<1$) in \eqref{m:drift}.
Balancing these two effects can concentrate the signal at a single order $q_0$, so omitting $q_0$ lowers limiting power from one to $\alpha$ even when every other admissible order and the maximum are retained.

\begin{theorem}\label{main:sep}
Fix an integer $q_0\ge1$, let $d=n^2$,
and suppose $\boldsymbol\varepsilon_i\stackrel{\mathrm{iid}}{\sim}N_d(\mathbf0,\boldsymbol\Sigma)$
with $\boldsymbol\Sigma=(1-\rho)\mathbf I_d+\rho\mathbf1_d\mathbf1_d^\top$
and $\rho=d^{-1/q_0}$.
Assume $\boldsymbol\theta$ has $k=\lfloor d^{3/4}\rfloor$ nonzero entries,
each equal to $a=d^{-1/(4q_0+2)}$, and the rest equal to zero.
For either Rademacher or standard normal multipliers
and any grid with $Q\le\log n/(6\log\log n)$,
$\PP_{\boldsymbol\theta}(\mathrm{reject})=1-o(1)$ if $q_0\in\Q$,
whereas $\PP_{\boldsymbol\theta}(\mathrm{reject})=\alpha+o(1)$ if $q_0\notin\Q$.
\end{theorem}

For illustration, when $q_0=1$, we have $\rho=d^{-1}$, $D_1=2d-1$, and $D_q\sim d$ for $q\ge2$.
With $k=\lfloor d^{3/4}\rfloor$ and $a=d^{-1/6}$, \eqref{m:drift} gives $\eta_1\asymp d^{1/12}\to\infty$ whereas $\eta_q\le d^{1/4-q/6}\to0$ for every $q\ge2$ and $\mx{\boldsymbol\theta}=d^{-1/6}\to0$.
Thus any admissible grid omitting order one has limiting power $\alpha$ even when all higher orders and the maximum are included, whereas retaining $|U_1|$ achieves limiting power one.
More generally, every fixed order $q_0\ge1$, odd or even, can be indispensable.

\subsection{The Benefit of Growing Orders}\label{sec:power-moving}

Allowing the largest order $Q$ to grow with $n$ provides a further power gain even under uncorrelated features.
Consider moving sparsity where $k=\lfloor\sqrt d\,e^{-w}\rfloor$ coordinates of $\boldsymbol\theta$ have common magnitude $a>0$, with arbitrary locations and signs, and the remaining coordinates are zero, so larger $w$ indicates sparser signals.

\begin{theorem}\label{main:moving}
Suppose $\boldsymbol\Sigma=\mathbf I_d$,
the errors satisfy Assumption~\ref{ass:tail} and the projection bound \eqref{ass:errors},
and \eqref{m:general} holds.
Assume $w\to\infty$, $w=o(\log d)$,
and $a^2\le Cw$ for a fixed $C>0$.
Put $v_s=(1-\alpha)^{1/s}$ and $t_s=1-v_s$.
For either multiplier distribution and any deterministic set $\Q$ of positive integer orders,
the power of Algorithm~\ref{alg:calib} satisfies
\begin{equation}\label{m:profile}
 \PP_{\boldsymbol\theta}(\mathrm{reject})
 =1-v_s\prod_{q\in\Q}\pi_q+o(1),
\end{equation}
where $\pi_q=\Phi(z_{t_s}-\eta_q)$ for even $q$
and $\pi_q=\Phi(z_{t_s/2}-\eta_q)-\Phi(-z_{t_s/2}-\eta_q)$
for odd $q$.
\end{theorem}

The product form \eqref{m:profile} reflects asymptotic independence under $\boldsymbol\Sigma=\mathbf I_d$, with each factor $\pi_q$ giving the $N(\eta_q,1)$ nonrejection probability at marginal tail $t_s$ and $v_s$ reflecting the maximum attained at an unshifted coordinate.
There exist moving-sparsity sequences along which a single growing order separates from all fixed-order collections: taking $d=n^2$, $w=\lfloor\sqrt{\log n}\rfloor$, and $a=2\sqrt w$ gives $|\eta_q|\le e^{-w}(2\sqrt w)^q/\sqrt{q!}\to0$ for every fixed $q$, so every fixed grid combined with the maximum has limiting power $\alpha$.
By contrast, adding the even growing order $2w\asymp\sqrt{\log n}=o(\log n/\log\log n)$ lies well within \eqref{m:general} and lifts limiting power to one because Stirling's formula yields $\eta_{2w}\sim 2^w/(4\pi w)^{1/4}\to\infty$ regardless of the signal signs.
Scanning a growing grid of admissible orders therefore adapts across such moving-sparsity sequences without knowing $k$ in advance.

\section{SIMULATION STUDIES}\label{sec:experiments}

We evaluate finite-sample size and power in one- and two-sample problems at the $5\%$ level and illustrate the order-choice phenomena of Section~\ref{sec:power}.
Section~\ref{sec:supp-sim} of the supplementary material gives additional results and diagnostics.
Write $A_Q=\{1,\ldots,Q,\infty\}$.
Unless noted otherwise, we use $Q=6$ and denote our leave-out standardized and unstandardized $A_6$ tests by LO and Raw, respectively.
We calibrate both tests by Algorithm~\ref{alg:calib} with $B=1{,}000$ shared Rademacher draws in each of $2{,}000$ null replications and $1{,}000$ replications per alternative.
Mean shifts are parameterized by $\theta_j=\sqrt{n_e}\,\Delta_j/\sigma_j$ with $n_e=n$ in the one-sample case and $n_e=n_1n_2/(n_1+n_2)$ in the two-sample case.
Throughout Sections~\ref{sec:experiments} and~\ref{sec:realdata}, LO scores use the fixed approximation settings of Section~\ref{sec:comp} with $L_g=24$ in the one-sample case and $L_t=3$ in the two-sample case.

\subsection{One-Sample Calibration and Power}\label{sec:sim-one}

We test $H_0:\boldsymbol\mu=\mathbf0$ in $\mathbf X_i=\boldsymbol\Delta+\boldsymbol\varepsilon_i$ ($i=1,\ldots,n$) for $n\in\{60,120\}$ and $d\in\{500,2{,}000\}$ under four centered error models.
\begin{enumerate}
\setlength{\itemsep}{1pt}\setlength{\parskip}{0pt}\setlength{\topsep}{3pt}
\item[\textup{(i)}] In the AR model, $\boldsymbol\varepsilon_i\sim N_d(\mathbf0,\boldsymbol\Sigma)$ with $\Sigma_{jl}=0.5^{|j-l|}$.
\item[\textup{(ii)}] In the Factor model, $\boldsymbol\varepsilon_i\sim N_d(\mathbf0,\boldsymbol\Sigma)$ with $\Sigma_{jj}=1$ and $\Sigma_{jl}=0.9$ for $j\ne l$.
\item[\textup{(iii)}] In the Beta model, $\varepsilon_{ij}=\sqrt{2}\,(2B_{ij}-1)$ with $B_{ij}\stackrel{\mathrm{iid}}{\sim}\mathrm{Beta}(1/2,1/2)$. Each coordinate lies in $[-\sqrt{2},\sqrt{2}]$ and has unit variance and excess kurtosis $-1.5$.
\item[\textup{(iv)}] In the Heteroscedastic model, coordinates are independent with $\varepsilon_{ij}=\sigma_j Z_{ij}$, $Z_{ij}\sim N(0,1)$, $\sigma_j=0.5$ for $j\le d/2$, and $\sigma_j=2.0$ for $j>d/2$.
\end{enumerate}

We compare LO and Raw with three benchmarks that use the known $\sigma_j$ and the same Rademacher draws.
On the population-standardized coordinates, Oracle applies $A_6$, while Quad and Max use $U_2$ and $M_0$ separately.
Oracle coincides with Raw in the unit-variance models.
Competitors are the adaptive U-statistic test of \citet{He} over $A_6$, denoted HXWP, which combines two-sided normal $p$-values for unstandardized finite-order sums with a studentized Gumbel maximum, the even-order test of \citet{ZWS} over $\{2,4,6\}$, denoted ZWS, using one-sided upper-tail normal $p$-values and their centered variance estimator with no maximum, and an unwhitened direct-norm variant borrowing the combination rule of \citet{KP} over $\{2,3,4,5,6,\infty\}$, denoted Vstats, calibrated via $B=1{,}000$ draws of $\mathbf W_0^*=n^{-1/2}\sum_{i=1}^n g_i\widetilde{\mathbf X}_i$ with $g_i\stackrel{\mathrm{iid}}{\sim}N(0,1)$.
Table~\ref{tab:sim-one} reports $5\%$ null rejection percentages.

\begin{table}[htbp]
\centering\linespread{1.08}\small
\caption{One-sample null rejection percentages at the $5\%$ level. LO, Raw, and Oracle use $A_6$, while ZWS combines orders $\{2,4,6\}$. Oracle applies our test to population-standardized coordinates and coincides with Raw in the unit-variance models.}\label{tab:sim-one}
\smallskip
\begin{tabular*}{\linewidth}{@{\extracolsep{\fill}}lrr*{8}{r}@{}}
\toprule
Errors & $n$ & $d$ & LO & Raw & Oracle & Quad & Max & HXWP & ZWS & Vstats\\
\midrule
AR & 60 & 500 & 6.55 & 6.05 & --- & 4.30 & 6.20 & 6.60 & 7.75 & 0.75\\
 & 60 & $2{,}000$ & 4.95 & 5.15 & --- & 5.10 & 5.50 & 6.65 & 7.10 & 0.35\\
 & 120 & 500 & 5.00 & 5.25 & --- & 4.80 & 4.95 & 5.35 & 6.80 & 1.10\\
 & 120 & $2{,}000$ & 5.60 & 5.65 & --- & 5.10 & 5.45 & 6.35 & 7.80 & 1.20\\
Factor & 60 & 500 & 5.05 & 5.75 & --- & 5.10 & 5.35 & 2.90 & 5.20 & 4.80\\
 & 60 & $2{,}000$ & 5.50 & 5.65 & --- & 5.30 & 5.05 & 2.90 & 5.55 & 4.40\\
 & 120 & 500 & 5.55 & 5.10 & --- & 5.55 & 5.45 & 2.95 & 5.15 & 5.30\\
 & 120 & $2{,}000$ & 5.00 & 5.05 & --- & 5.50 & 5.65 & 3.15 & 5.45 & 5.30\\
Beta & 60 & 500 & 5.30 & 5.30 & --- & 5.80 & 4.55 & 5.95 & 7.45 & 1.50\\
 & 60 & $2{,}000$ & 6.55 & 5.70 & --- & 4.55 & 5.10 & 9.60 & 7.75 & 1.20\\
 & 120 & 500 & 5.10 & 5.05 & --- & 4.55 & 5.35 & 5.10 & 6.40 & 1.10\\
 & 120 & $2{,}000$ & 4.85 & 4.95 & --- & 4.75 & 4.40 & 6.05 & 6.70 & 1.25\\
Heteroscedastic & 60 & 500 & 5.75 & 5.25 & 5.60 & 5.00 & 5.60 & 6.25 & 7.25 & 1.05\\
 & 60 & $2{,}000$ & 4.45 & 4.75 & 4.20 & 5.10 & 5.10 & 6.90 & 7.35 & 0.75\\
 & 120 & 500 & 5.45 & 5.25 & 5.35 & 5.05 & 5.00 & 5.25 & 6.25 & 1.65\\
 & 120 & $2{,}000$ & 5.75 & 5.85 & 5.30 & 4.55 & 5.00 & 6.30 & 7.65 & 1.15\\
\bottomrule
\end{tabular*}
\end{table}

Table~\ref{tab:sim-one} highlights three patterns.
First, LO rejection rates range from $4.45\%$ to $6.55\%$ across the $16$ settings and from $5.00\%$ to $5.55\%$ under the strongly dependent Factor model.
Under heteroscedasticity, LO ($4.45\%$--$5.75\%$) tracks Oracle ($4.20\%$--$5.60\%$) closely. Raw, Quad, and Max also stay close to the nominal level.
Second, HXWP rejects in $2.90\%$--$3.15\%$ of replications under the Factor model, consistent with orders two and above becoming dependent nonnormal factor polynomials while order one remains normal.
Its rejection rate reaches $9.60\%$ in the Beta model at $n=60$ and $d=2{,}000$.
ZWS overrejects in the AR, Beta, and Heteroscedastic models ($6.25\%$--$7.80\%$).
Although a local cancellation masks its Factor distortion near $5\%$, Section~\ref{sec:supp-sim} of the supplementary material shows clear underrejection for both HXWP and ZWS at the $10\%$ level.
Third, Vstats is conservative outside the Factor model ($0.35\%$--$1.65\%$), consistent with the conditional variance inflation of its quadratic component analyzed in Section~\ref{sec:supp-sim}.

To evaluate power adaptivity under heteroscedasticity at the $5\%$ level, we fix $n=100$ and $d=500$ and apply alternating shifts $\theta_j=(-1)^{j-1}a\,\ind\{j\in\mathcal S\}$ in the low-variance block for a dense support $\mathcal S=\{1,\ldots,250\}$ ($a\in[0,0.9]$) and a sparse support $\mathcal S=\{1,2\}$ ($a\in[0,6]$).

\begin{figure}[htbp]
\centering\linespread{1.08}\small
\begingroup\setlength{\unitlength}{1pt}\sffamily\footnotesize
\begin{picture}(456,190)
\color[HTML]{C2491A}\linethickness{1.35pt}\Line(68,19)(83,19)\put(75.5,19){\makebox(0,0){$\scriptstyle\blacksquare$}}\color{black}\put(88,19){\makebox(0,0)[l]{LO}}
\color[HTML]{173C62}\linethickness{1.10pt}\Line(152,19)(167,19)\put(159.5,19){\makebox(0,0){$\scriptstyle\blacktriangledown$}}\color{black}\put(172,19){\makebox(0,0)[l]{Raw}}
\color[HTML]{111111}\linethickness{0.95pt}\Line(236,19)(251,19)\put(243.5,19){\circle{4.4}}\color{black}\put(256,19){\makebox(0,0)[l]{Oracle}}
\color[HTML]{C68600}\linethickness{1.10pt}\Line(330,19)(345,19)\put(337.5,19){\makebox(0,0){$\scriptstyle\triangle$}}\color{black}\put(350,19){\makebox(0,0)[l]{Quad}}
\color[HTML]{007866}\linethickness{1.10pt}\Line(68,7)(83,7)\put(75.5,7){\makebox(0,0){$\scriptstyle\blacktriangle$}}\color{black}\put(88,7){\makebox(0,0)[l]{Max}}
\color[HTML]{6E7781}\linethickness{0.95pt}\Line(152,7)(167,7)\put(159.5,7){\makebox(0,0){$\scriptstyle\diamond$}}\color{black}\put(172,7){\makebox(0,0)[l]{HXWP}}
\color[HTML]{4A7C2C}\linethickness{0.95pt}\Line(236,7)(251,7)\put(243.5,7){\makebox(0,0){$\scriptstyle+$}}\color{black}\put(256,7){\makebox(0,0)[l]{ZWS}}
\color[HTML]{835299}\linethickness{0.95pt}\Line(330,7)(345,7)\put(337.5,7){\makebox(0,0){$\scriptstyle\times$}}\color{black}\put(350,7){\makebox(0,0)[l]{Vstats}}
\put(127,179){\makebox(0,0){\small\bfseries (a) Dense alternative ($|\mathcal S|=250$)}}
\color{black!16}\linethickness{.45pt}
\Line(36,83.5)(218,83.5)\Line(36,111)(218,111)\Line(36,138.5)(218,138.5)\Line(36,166)(218,166)
\color{black!46}\linethickness{.55pt}\Line(36,61.5)(218,61.5)
\color{black!78}\linethickness{.65pt}\Line(36,56)(218,56)\Line(36,56)(36,166)
\put(32,56){\makebox(0,0)[r]{0}}\put(32,83.5){\makebox(0,0)[r]{25}}\put(32,111){\makebox(0,0)[r]{50}}\put(32,138.5){\makebox(0,0)[r]{75}}\put(32,166){\makebox(0,0)[r]{100}}
\color{black}\put(7,111){\makebox(0,0){\rotatebox{90}{Rejection rate (\%)}}}\color{black!78}
\Line(36,56)(36,53.5)\put(36,46){\makebox(0,0){0}}\Line(96.67,56)(96.67,53.5)\put(96.67,46){\makebox(0,0){0.3}}\Line(157.33,56)(157.33,53.5)\put(157.33,46){\makebox(0,0){0.6}}\Line(218,56)(218,53.5)\put(218,46){\makebox(0,0){0.9}}
\color{black}
\put(127,33){\makebox(0,0){Shift $a$}}
\color[HTML]{835299}\linethickness{0.95pt}\polyline(36,57.7)(66.33,57.54)(96.67,57.54)(127,57.54)(157.33,57.54)(187.67,57.54)(218,57.54)
\put(36,57.7){\makebox(0,0){$\scriptstyle\times$}}\put(66.33,57.54){\makebox(0,0){$\scriptstyle\times$}}\put(96.67,57.54){\makebox(0,0){$\scriptstyle\times$}}\put(127,57.54){\makebox(0,0){$\scriptstyle\times$}}\put(157.33,57.54){\makebox(0,0){$\scriptstyle\times$}}\put(187.67,57.54){\makebox(0,0){$\scriptstyle\times$}}\put(218,57.54){\makebox(0,0){$\scriptstyle\times$}}
\color[HTML]{4A7C2C}\linethickness{0.95pt}\polyline(36,63.64)(66.33,64.58)(96.67,64.69)(127,65.35)(157.33,66.12)(187.67,66.45)(218,68.21)
\put(36,63.64){\makebox(0,0){$\scriptstyle+$}}\put(66.33,64.58){\makebox(0,0){$\scriptstyle+$}}\put(96.67,64.69){\makebox(0,0){$\scriptstyle+$}}\put(127,65.35){\makebox(0,0){$\scriptstyle+$}}\put(157.33,66.12){\makebox(0,0){$\scriptstyle+$}}\put(187.67,66.45){\makebox(0,0){$\scriptstyle+$}}\put(218,68.21){\makebox(0,0){$\scriptstyle+$}}
\color[HTML]{6E7781}\linethickness{0.95pt}\polyline(36,62.82)(66.33,64.03)(96.67,64.47)(127,65.24)(157.33,67.44)(187.67,69.42)(218,74.48)
\put(36,62.82){\makebox(0,0){$\scriptstyle\diamond$}}\put(66.33,64.03){\makebox(0,0){$\scriptstyle\diamond$}}\put(96.67,64.47){\makebox(0,0){$\scriptstyle\diamond$}}\put(127,65.24){\makebox(0,0){$\scriptstyle\diamond$}}\put(157.33,67.44){\makebox(0,0){$\scriptstyle\diamond$}}\put(187.67,69.42){\makebox(0,0){$\scriptstyle\diamond$}}\put(218,74.48){\makebox(0,0){$\scriptstyle\diamond$}}
\color[HTML]{173C62}\linethickness{1.10pt}\polyline(36,62.6)(66.33,63.7)(96.67,63.92)(127,64.03)(157.33,64.36)(187.67,65.13)(218,66.23)
\put(36,62.6){\makebox(0,0){$\scriptstyle\blacktriangledown$}}\put(66.33,63.7){\makebox(0,0){$\scriptstyle\blacktriangledown$}}\put(96.67,63.92){\makebox(0,0){$\scriptstyle\blacktriangledown$}}\put(127,64.03){\makebox(0,0){$\scriptstyle\blacktriangledown$}}\put(157.33,64.36){\makebox(0,0){$\scriptstyle\blacktriangledown$}}\put(187.67,65.13){\makebox(0,0){$\scriptstyle\blacktriangledown$}}\put(218,66.23){\makebox(0,0){$\scriptstyle\blacktriangledown$}}
\color[HTML]{C68600}\linethickness{1.10pt}\polyline(36,62.05)(66.33,64.25)(96.67,74.81)(127,105.28)(157.33,149.83)(187.67,164.9)(218,166)
\put(36,62.05){\makebox(0,0){$\scriptstyle\triangle$}}\put(66.33,64.25){\makebox(0,0){$\scriptstyle\triangle$}}\put(96.67,74.81){\makebox(0,0){$\scriptstyle\triangle$}}\put(127,105.28){\makebox(0,0){$\scriptstyle\triangle$}}\put(157.33,149.83){\makebox(0,0){$\scriptstyle\triangle$}}\put(187.67,164.9){\makebox(0,0){$\scriptstyle\triangle$}}\put(218,166){\makebox(0,0){$\scriptstyle\triangle$}}
\color[HTML]{007866}\linethickness{1.10pt}\polyline(36,61.5)(66.33,62.05)(96.67,64.14)(127,66.67)(157.33,70.19)(187.67,78.77)(218,89.44)
\put(36,61.5){\makebox(0,0){$\scriptstyle\blacktriangle$}}\put(66.33,62.05){\makebox(0,0){$\scriptstyle\blacktriangle$}}\put(96.67,64.14){\makebox(0,0){$\scriptstyle\blacktriangle$}}\put(127,66.67){\makebox(0,0){$\scriptstyle\blacktriangle$}}\put(157.33,70.19){\makebox(0,0){$\scriptstyle\blacktriangle$}}\put(187.67,78.77){\makebox(0,0){$\scriptstyle\blacktriangle$}}\put(218,89.44){\makebox(0,0){$\scriptstyle\blacktriangle$}}
\color[HTML]{C2491A}\linethickness{1.35pt}\polyline(36,62.76)(66.33,63.92)(96.67,68.54)(127,85.81)(157.33,126.84)(187.67,161.05)(218,166)
\put(36,62.76){\makebox(0,0){$\scriptstyle\blacksquare$}}\put(66.33,63.92){\makebox(0,0){$\scriptstyle\blacksquare$}}\put(96.67,68.54){\makebox(0,0){$\scriptstyle\blacksquare$}}\put(127,85.81){\makebox(0,0){$\scriptstyle\blacksquare$}}\put(157.33,126.84){\makebox(0,0){$\scriptstyle\blacksquare$}}\put(187.67,161.05){\makebox(0,0){$\scriptstyle\blacksquare$}}\put(218,166){\makebox(0,0){$\scriptstyle\blacksquare$}}
\color[HTML]{111111}\linethickness{0.95pt}\polyline(36,62.88)(66.33,64.47)(96.67,69.42)(127,87.13)(157.33,128.93)(187.67,161.93)(218,166)
\put(36,62.88){\circle{4.4}}\put(66.33,64.47){\circle{4.4}}\put(96.67,69.42){\circle{4.4}}\put(127,87.13){\circle{4.4}}\put(157.33,128.93){\circle{4.4}}\put(187.67,161.93){\circle{4.4}}\put(218,166){\circle{4.4}}
\color{black}
\put(355,179){\makebox(0,0){\small\bfseries (b) Sparse alternative ($|\mathcal S|=2$)}}
\color{black!16}\linethickness{.45pt}
\Line(264,83.5)(446,83.5)\Line(264,111)(446,111)\Line(264,138.5)(446,138.5)\Line(264,166)(446,166)
\color{black!46}\linethickness{.55pt}\Line(264,61.5)(446,61.5)
\color{black!78}\linethickness{.65pt}\Line(264,56)(446,56)\Line(264,56)(264,166)
\Line(264,56)(264,53.5)\put(264,46){\makebox(0,0){0}}\Line(324.67,56)(324.67,53.5)\put(324.67,46){\makebox(0,0){2}}\Line(385.33,56)(385.33,53.5)\put(385.33,46){\makebox(0,0){4}}\Line(446,56)(446,53.5)\put(446,46){\makebox(0,0){6}}
\color{black}
\put(355,33){\makebox(0,0){Shift $a$}}
\color[HTML]{835299}\linethickness{0.95pt}\polyline(264,57.7)(294.33,57.54)(324.67,57.54)(355,57.54)(370.17,57.54)(385.33,57.54)(400.5,57.54)(415.67,57.54)(430.83,57.54)(446,57.54)
\put(264,57.7){\makebox(0,0){$\scriptstyle\times$}}\put(294.33,57.54){\makebox(0,0){$\scriptstyle\times$}}\put(324.67,57.54){\makebox(0,0){$\scriptstyle\times$}}\put(355,57.54){\makebox(0,0){$\scriptstyle\times$}}\put(370.17,57.54){\makebox(0,0){$\scriptstyle\times$}}\put(385.33,57.54){\makebox(0,0){$\scriptstyle\times$}}\put(400.5,57.54){\makebox(0,0){$\scriptstyle\times$}}\put(415.67,57.54){\makebox(0,0){$\scriptstyle\times$}}\put(430.83,57.54){\makebox(0,0){$\scriptstyle\times$}}\put(446,57.54){\makebox(0,0){$\scriptstyle\times$}}
\color[HTML]{4A7C2C}\linethickness{0.95pt}\polyline(264,63.64)(294.33,64.47)(324.67,64.47)(355,64.58)(370.17,64.69)(385.33,65.02)(400.5,65.46)(415.67,65.46)(430.83,65.9)(446,66.56)
\put(264,63.64){\makebox(0,0){$\scriptstyle+$}}\put(294.33,64.47){\makebox(0,0){$\scriptstyle+$}}\put(324.67,64.47){\makebox(0,0){$\scriptstyle+$}}\put(355,64.58){\makebox(0,0){$\scriptstyle+$}}\put(370.17,64.69){\makebox(0,0){$\scriptstyle+$}}\put(385.33,65.02){\makebox(0,0){$\scriptstyle+$}}\put(400.5,65.46){\makebox(0,0){$\scriptstyle+$}}\put(415.67,65.46){\makebox(0,0){$\scriptstyle+$}}\put(430.83,65.9){\makebox(0,0){$\scriptstyle+$}}\put(446,66.56){\makebox(0,0){$\scriptstyle+$}}
\color[HTML]{6E7781}\linethickness{0.95pt}\polyline(264,62.82)(294.33,63.7)(324.67,66.56)(355,81.96)(370.17,99.78)(385.33,124.31)(400.5,146.86)(415.67,158.52)(430.83,164.02)(446,165.89)
\put(264,62.82){\makebox(0,0){$\scriptstyle\diamond$}}\put(294.33,63.7){\makebox(0,0){$\scriptstyle\diamond$}}\put(324.67,66.56){\makebox(0,0){$\scriptstyle\diamond$}}\put(355,81.96){\makebox(0,0){$\scriptstyle\diamond$}}\put(370.17,99.78){\makebox(0,0){$\scriptstyle\diamond$}}\put(385.33,124.31){\makebox(0,0){$\scriptstyle\diamond$}}\put(400.5,146.86){\makebox(0,0){$\scriptstyle\diamond$}}\put(415.67,158.52){\makebox(0,0){$\scriptstyle\diamond$}}\put(430.83,164.02){\makebox(0,0){$\scriptstyle\diamond$}}\put(446,165.89){\makebox(0,0){$\scriptstyle\diamond$}}
\color[HTML]{173C62}\linethickness{1.10pt}\polyline(264,62.6)(294.33,63.7)(324.67,63.81)(355,64.03)(370.17,64.03)(385.33,64.14)(400.5,64.25)(415.67,64.25)(430.83,64.36)(446,64.8)
\put(264,62.6){\makebox(0,0){$\scriptstyle\blacktriangledown$}}\put(294.33,63.7){\makebox(0,0){$\scriptstyle\blacktriangledown$}}\put(324.67,63.81){\makebox(0,0){$\scriptstyle\blacktriangledown$}}\put(355,64.03){\makebox(0,0){$\scriptstyle\blacktriangledown$}}\put(370.17,64.03){\makebox(0,0){$\scriptstyle\blacktriangledown$}}\put(385.33,64.14){\makebox(0,0){$\scriptstyle\blacktriangledown$}}\put(400.5,64.25){\makebox(0,0){$\scriptstyle\blacktriangledown$}}\put(415.67,64.25){\makebox(0,0){$\scriptstyle\blacktriangledown$}}\put(430.83,64.36){\makebox(0,0){$\scriptstyle\blacktriangledown$}}\put(446,64.8){\makebox(0,0){$\scriptstyle\blacktriangledown$}}
\color[HTML]{C68600}\linethickness{1.10pt}\polyline(264,62.05)(294.33,62.16)(324.67,64.36)(355,71.73)(370.17,77.67)(385.33,86.03)(400.5,95.27)(415.67,107.26)(430.83,120.79)(446,133.22)
\put(264,62.05){\makebox(0,0){$\scriptstyle\triangle$}}\put(294.33,62.16){\makebox(0,0){$\scriptstyle\triangle$}}\put(324.67,64.36){\makebox(0,0){$\scriptstyle\triangle$}}\put(355,71.73){\makebox(0,0){$\scriptstyle\triangle$}}\put(370.17,77.67){\makebox(0,0){$\scriptstyle\triangle$}}\put(385.33,86.03){\makebox(0,0){$\scriptstyle\triangle$}}\put(400.5,95.27){\makebox(0,0){$\scriptstyle\triangle$}}\put(415.67,107.26){\makebox(0,0){$\scriptstyle\triangle$}}\put(430.83,120.79){\makebox(0,0){$\scriptstyle\triangle$}}\put(446,133.22){\makebox(0,0){$\scriptstyle\triangle$}}
\color[HTML]{007866}\linethickness{1.10pt}\polyline(264,61.5)(294.33,62.6)(324.67,68.1)(355,97.91)(370.17,122.44)(385.33,143.78)(400.5,158.52)(415.67,164.46)(430.83,166)(446,166)
\put(264,61.5){\makebox(0,0){$\scriptstyle\blacktriangle$}}\put(294.33,62.6){\makebox(0,0){$\scriptstyle\blacktriangle$}}\put(324.67,68.1){\makebox(0,0){$\scriptstyle\blacktriangle$}}\put(355,97.91){\makebox(0,0){$\scriptstyle\blacktriangle$}}\put(370.17,122.44){\makebox(0,0){$\scriptstyle\blacktriangle$}}\put(385.33,143.78){\makebox(0,0){$\scriptstyle\blacktriangle$}}\put(400.5,158.52){\makebox(0,0){$\scriptstyle\blacktriangle$}}\put(415.67,164.46){\makebox(0,0){$\scriptstyle\blacktriangle$}}\put(430.83,166){\makebox(0,0){$\scriptstyle\blacktriangle$}}\put(446,166){\makebox(0,0){$\scriptstyle\blacktriangle$}}
\color[HTML]{C2491A}\linethickness{1.35pt}\polyline(264,62.76)(294.33,63.26)(324.67,67.77)(355,87.35)(370.17,108.47)(385.33,132.01)(400.5,150.93)(415.67,159.95)(430.83,164.57)(446,166)
\put(264,62.76){\makebox(0,0){$\scriptstyle\blacksquare$}}\put(294.33,63.26){\makebox(0,0){$\scriptstyle\blacksquare$}}\put(324.67,67.77){\makebox(0,0){$\scriptstyle\blacksquare$}}\put(355,87.35){\makebox(0,0){$\scriptstyle\blacksquare$}}\put(370.17,108.47){\makebox(0,0){$\scriptstyle\blacksquare$}}\put(385.33,132.01){\makebox(0,0){$\scriptstyle\blacksquare$}}\put(400.5,150.93){\makebox(0,0){$\scriptstyle\blacksquare$}}\put(415.67,159.95){\makebox(0,0){$\scriptstyle\blacksquare$}}\put(430.83,164.57){\makebox(0,0){$\scriptstyle\blacksquare$}}\put(446,166){\makebox(0,0){$\scriptstyle\blacksquare$}}
\color[HTML]{111111}\linethickness{0.95pt}\polyline(264,62.88)(294.33,64.58)(324.67,69.42)(355,91.53)(370.17,114.96)(385.33,138.17)(400.5,154.89)(415.67,162.37)(430.83,165.89)(446,166)
\put(264,62.88){\circle{4.4}}\put(294.33,64.58){\circle{4.4}}\put(324.67,69.42){\circle{4.4}}\put(355,91.53){\circle{4.4}}\put(370.17,114.96){\circle{4.4}}\put(385.33,138.17){\circle{4.4}}\put(400.5,154.89){\circle{4.4}}\put(415.67,162.37){\circle{4.4}}\put(430.83,165.89){\circle{4.4}}\put(446,166){\circle{4.4}}
\color{black}
\end{picture}\endgroup
\caption{One-sample rejection percentages at the $5\%$ level under the Heteroscedastic model with $n=100$ and $d=500$ for alternating low-variance shifts under dense support $\mathcal S=\{1,\ldots,250\}$ in panel~(a) and sparse support $\mathcal S=\{1,2\}$ in panel~(b). Oracle, Quad, and Max use known population standard deviations, and horizontal lines mark $5\%$.}\label{fig:sim-one}
\end{figure}
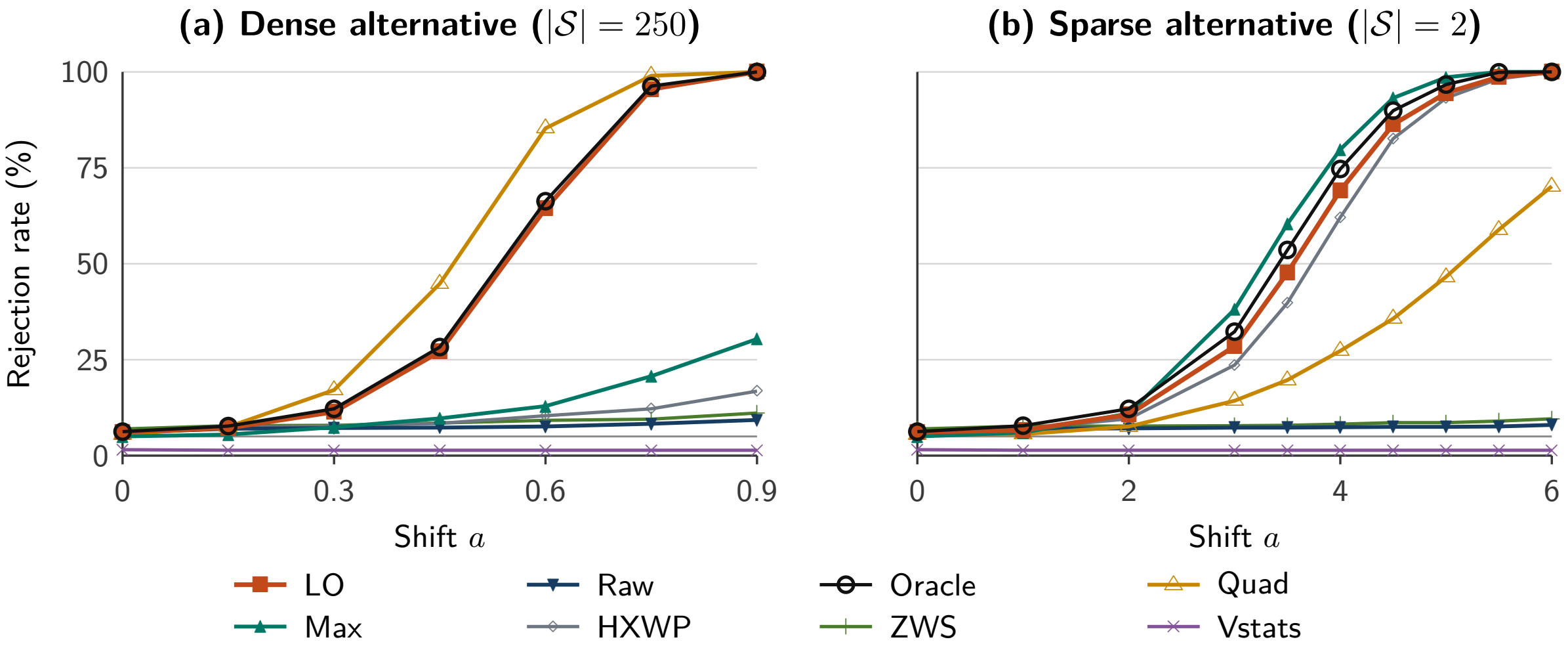

Figure~\ref{fig:sim-one} illustrates how LO adapts across the two sparsity regimes.
Under the dense alternative in panel~(a), LO tracks Oracle closely and both reach empirical power one at $a=0.9$.
LO trails Quad by up to $20.9$ percentage points.
Max lags behind, and the power of Raw, HXWP, ZWS, and Vstats never exceeds $16.8\%$ over the displayed shifts.
Under the sparse alternative in panel~(b), LO again tracks Oracle, stays within $12.7$ percentage points of Max, and exceeds HXWP over most of the sparse-signal range.
Quad rises more slowly than Max, with power of $19.7\%$ versus $60.4\%$ at $a=3.5$. Raw, ZWS, and Vstats remain near their null rejection rates.

\subsection{Two-Sample Calibration and Power}\label{sec:sim-two}

We next examine the two-sample Behrens--Fisher problem.
We test $H_0:\boldsymbol\Delta=\mathbf0$ in $\mathbf X_i=\mathbf1_d+\boldsymbol\Delta+\boldsymbol\varepsilon_i$ ($i=1,\ldots,n_1$) and $\mathbf Y_k=\mathbf1_d+\boldsymbol\eta_k$ ($k=1,\ldots,n_2$) for $(n_1,n_2)\in\{(100,120),(200,250)\}$ and $d\in\{500,2{,}000\}$ under four error models.
\begin{enumerate}
\setlength{\itemsep}{1pt}\setlength{\parskip}{0pt}\setlength{\topsep}{3pt}
\item[\textup{(i)}] In the AR model, $\boldsymbol\varepsilon_i\sim N_d(\mathbf0,\boldsymbol\Sigma_X)$ and $\boldsymbol\eta_k\sim N_d(\mathbf0,\boldsymbol\Sigma_Y)$ with $\Sigma_{X,jl}=0.5^{|j-l|}$ and $\Sigma_{Y,jl}=0.3^{|j-l|}$.
\item[\textup{(ii)}] In the Factor model, $\boldsymbol\varepsilon_i\sim N_d(\mathbf0,\boldsymbol\Sigma_X)$ and $\boldsymbol\eta_k\sim N_d(\mathbf0,\boldsymbol\Sigma_Y)$ with five equal diagonal blocks of size $d/5$, $\boldsymbol\Sigma_X=\diag(\mathbf B_{0.9},\ldots,\mathbf B_{0.9})$, and $\boldsymbol\Sigma_Y=\diag(\mathbf B_{0.8},\ldots,\mathbf B_{0.8})$, where $\mathbf B_\rho=(1-\rho)\mathbf I_{d/5}+\rho\mathbf1_{d/5}\mathbf1_{d/5}^\top$.
\item[\textup{(iii)}] In the Beta model, $\boldsymbol\varepsilon_i$ and $\boldsymbol\eta_k$ have independent standardized $\mathrm{Beta}(1/2,1/2)$ and $\mathrm{Beta}(2,2)$ entries, so $\boldsymbol\Sigma_X=\boldsymbol\Sigma_Y=\mathbf I_d$.
\item[\textup{(iv)}] In the Heteroscedastic model, $\boldsymbol\varepsilon_i\sim N_d(\mathbf0,\boldsymbol\Sigma_X)$ and $\boldsymbol\eta_k\sim N_d(\mathbf0,\boldsymbol\Sigma_Y)$ with $\boldsymbol\Sigma_X=\diag(0.4^2\mathbf1_{d/2},1.8^2\mathbf1_{d/2})$ and $\boldsymbol\Sigma_Y=\diag(0.6^2\mathbf1_{d/2},2.2^2\mathbf1_{d/2})$.
\end{enumerate}

Both LO and Raw apply the cross-sample rule \eqref{m:swap}, where LO keeps its leave-out denominators fixed as in \eqref{m:boot} and Raw omits all scale denominators.
The benchmarks Oracle, Quad, and Max use the population contrast standard deviations $\sigma_j$.
The HXWP test combines two-sided normal $p$-values for the two-sample product statistics of \citet[Section~4.1]{He} with a studentized Gumbel maximum.
Our adaptation of \citet{ZWS} uses one-sided normal upper tails for orders $\{2,4,6\}$. Section~\ref{sec:supp-sim} of the supplementary material details the group-centered variance estimators and combination rules.
Vstats, an unwhitened variant inspired by \citet{KP}, uses the degrees-of-freedom-adjusted Gaussian multiplier $\mathbf W_V^*=\sqrt{n_e}[\{n_1(n_1-1)\}^{-1/2}\sum_{i=1}^{n_1}g_i(\mathbf X_i-\overline{\mathbf X})-\{n_2(n_2-1)\}^{-1/2}\sum_{k=1}^{n_2}g'_k(\mathbf Y_k-\overline{\mathbf Y})]$ with independent standard normal $g_i,g'_k$, distinct from $\mathbf W^*$ in \eqref{m:boot}.
We also include the two-sample quadratic randomization test of \citet{WX}, denoted WX, with the same Rademacher draws.
Table~\ref{tab:sim-two} reports $5\%$ null rejection percentages.

\begin{table}[htbp]
\centering\linespread{1.08}\small\setlength{\tabcolsep}{2.5pt}
\caption{Two-sample null rejection percentages at the $5\%$ level. LO, Raw, and Oracle use $A_6$, while ZWS combines orders $\{2,4,6\}$. Oracle applies our test to population-standardized coordinates and coincides with Raw in the unit-variance models.}\label{tab:sim-two}
\smallskip
\begin{tabular*}{\linewidth}{@{\extracolsep{\fill}}lcr*{9}{r}@{}}
\toprule
Errors & $(n_1,n_2)$ & $d$ & LO & Raw & Oracle & Quad & Max & HXWP & ZWS & WX & Vstats\\
\midrule
AR & $(100,120)$ & 500 & 4.35 & 4.10 & --- & 4.50 & 4.30 & 4.55 & 5.15 & 4.70 & 0.95\\
 & $(100,120)$ & $2{,}000$ & 6.20 & 5.00 & --- & 4.90 & 5.75 & 5.50 & 6.75 & 5.10 & 1.05\\
 & $(200,250)$ & 500 & 5.85 & 5.90 & --- & 6.15 & 4.85 & 5.75 & 6.55 & 6.00 & 2.15\\
 & $(200,250)$ & $2{,}000$ & 6.05 & 6.00 & --- & 5.15 & 5.90 & 6.70 & 6.30 & 5.35 & 1.15\\
Factor & $(100,120)$ & 500 & 3.60 & 3.75 & --- & 4.05 & 5.30 & 3.80 & 3.90 & 4.50 & 4.70\\
 & $(100,120)$ & $2{,}000$ & 4.15 & 3.75 & --- & 5.15 & 5.55 & 3.60 & 4.85 & 5.25 & 4.75\\
 & $(200,250)$ & 500 & 3.80 & 4.00 & --- & 4.75 & 4.95 & 3.70 & 4.15 & 4.70 & 4.65\\
 & $(200,250)$ & $2{,}000$ & 3.80 & 3.55 & --- & 4.40 & 4.70 & 2.85 & 3.70 & 4.45 & 3.95\\
Beta & $(100,120)$ & 500 & 5.05 & 4.70 & --- & 4.95 & 5.25 & 5.65 & 6.50 & 5.45 & 1.55\\
 & $(100,120)$ & $2{,}000$ & 6.35 & 4.90 & --- & 4.70 & 6.90 & 6.05 & 7.10 & 4.70 & 1.30\\
 & $(200,250)$ & 500 & 5.25 & 4.90 & --- & 5.30 & 5.50 & 5.50 & 5.75 & 5.55 & 1.65\\
 & $(200,250)$ & $2{,}000$ & 5.70 & 4.95 & --- & 4.70 & 6.15 & 5.95 & 6.95 & 4.55 & 1.25\\
Heteroscedastic & $(100,120)$ & 500 & 5.95 & 4.95 & 5.10 & 4.95 & 6.20 & 5.75 & 5.85 & 4.60 & 1.75\\
 & $(100,120)$ & $2{,}000$ & 5.60 & 4.10 & 4.40 & 4.55 & 5.15 & 6.50 & 5.70 & 5.05 & 0.90\\
 & $(200,250)$ & 500 & 5.15 & 5.00 & 5.10 & 5.90 & 5.10 & 5.50 & 6.55 & 5.75 & 2.70\\
 & $(200,250)$ & $2{,}000$ & 4.85 & 4.35 & 4.85 & 4.95 & 4.40 & 5.05 & 5.85 & 4.95 & 1.25\\
\bottomrule
\end{tabular*}
\end{table}

Table~\ref{tab:sim-two} mirrors the one-sample findings.
Across the AR, Beta, and Heteroscedastic models, LO rejection rates range from $4.35\%$ to $6.35\%$.
Under heteroscedasticity, LO ($4.85\%$--$5.95\%$) tracks Oracle ($4.40\%$--$5.10\%$) closely.
Raw, Quad, Max, and WX also stay close to $5\%$ across the three models.
In the five-block Factor model, the adaptive tests are conservative at the $5\%$ level, with LO between $3.60\%$ and $4.15\%$.
The $10\%$ table in Section~\ref{sec:supp-sim} of the supplementary material shows a larger downward distortion for HXWP and ZWS than for our cross-sample tests.
ZWS reaches $7.10\%$ in the Beta model, and Vstats rejects in only $0.90\%$--$2.70\%$ of replications outside the Factor model.
Section~\ref{sec:supp-sim} also provides a finite-sample illustration of Proposition~\ref{main:fail}.

Fixing $n_1=100$, $n_2=120$, and $d=500$ in the Heteroscedastic model, we evaluate the same dense and sparse alternating low-variance shifts as in Section~\ref{sec:sim-one}.

\begin{figure}[htbp]
\centering\linespread{1.08}\small
\begingroup\setlength{\unitlength}{1pt}\sffamily\footnotesize
\begin{picture}(456,190)
\color[HTML]{C2491A}\linethickness{1.35pt}\Line(32,19)(47,19)\put(39.5,19){\makebox(0,0){$\scriptstyle\blacksquare$}}\color{black}\put(52,19){\makebox(0,0)[l]{LO}}
\color[HTML]{173C62}\linethickness{1.10pt}\Line(112,19)(127,19)\put(119.5,19){\makebox(0,0){$\scriptstyle\blacktriangledown$}}\color{black}\put(132,19){\makebox(0,0)[l]{Raw}}
\color[HTML]{111111}\linethickness{0.95pt}\Line(192,19)(207,19)\put(199.5,19){\circle{4.4}}\color{black}\put(212,19){\makebox(0,0)[l]{Oracle}}
\color[HTML]{C68600}\linethickness{1.10pt}\Line(280,19)(295,19)\put(287.5,19){\makebox(0,0){$\scriptstyle\triangle$}}\color{black}\put(300,19){\makebox(0,0)[l]{Quad}}
\color[HTML]{007866}\linethickness{1.10pt}\Line(368,19)(383,19)\put(375.5,19){\makebox(0,0){$\scriptstyle\blacktriangle$}}\color{black}\put(388,19){\makebox(0,0)[l]{Max}}
\color[HTML]{6E7781}\linethickness{0.95pt}\Line(68,7)(83,7)\put(75.5,7){\makebox(0,0){$\scriptstyle\diamond$}}\color{black}\put(88,7){\makebox(0,0)[l]{HXWP}}
\color[HTML]{4A7C2C}\linethickness{0.95pt}\Line(152,7)(167,7)\put(159.5,7){\makebox(0,0){$\scriptstyle+$}}\color{black}\put(172,7){\makebox(0,0)[l]{ZWS}}
\color[HTML]{005B96}\linethickness{0.95pt}\Line(236,7)(251,7)\put(243.5,7){\makebox(0,0){$\scriptstyle\star$}}\color{black}\put(256,7){\makebox(0,0)[l]{WX}}
\color[HTML]{835299}\linethickness{0.95pt}\Line(330,7)(345,7)\put(337.5,7){\makebox(0,0){$\scriptstyle\times$}}\color{black}\put(350,7){\makebox(0,0)[l]{Vstats}}
\put(127,179){\makebox(0,0){\small\bfseries (a) Dense alternative ($|\mathcal S|=250$)}}
\color{black!16}\linethickness{.45pt}
\Line(36,83.5)(218,83.5)\Line(36,111)(218,111)\Line(36,138.5)(218,138.5)\Line(36,166)(218,166)
\color{black!46}\linethickness{.55pt}\Line(36,61.5)(218,61.5)
\color{black!78}\linethickness{.65pt}\Line(36,56)(218,56)\Line(36,56)(36,166)
\put(32,56){\makebox(0,0)[r]{0}}\put(32,83.5){\makebox(0,0)[r]{25}}\put(32,111){\makebox(0,0)[r]{50}}\put(32,138.5){\makebox(0,0)[r]{75}}\put(32,166){\makebox(0,0)[r]{100}}
\color{black}\put(7,111){\makebox(0,0){\rotatebox{90}{Rejection rate (\%)}}}\color{black!78}
\Line(36,56)(36,53.5)\put(36,46){\makebox(0,0){0}}\Line(96.67,56)(96.67,53.5)\put(96.67,46){\makebox(0,0){0.3}}\Line(157.33,56)(157.33,53.5)\put(157.33,46){\makebox(0,0){0.6}}\Line(218,56)(218,53.5)\put(218,46){\makebox(0,0){0.9}}
\color{black}
\put(127,33){\makebox(0,0){Shift $a$}}
\color[HTML]{835299}\linethickness{0.95pt}\polyline(36,57.92)(66.33,57.98)(96.67,57.98)(127,57.98)(157.33,57.98)(187.67,58.09)(218,58.31)
\put(36,57.92){\makebox(0,0){$\scriptstyle\times$}}\put(66.33,57.98){\makebox(0,0){$\scriptstyle\times$}}\put(96.67,57.98){\makebox(0,0){$\scriptstyle\times$}}\put(127,57.98){\makebox(0,0){$\scriptstyle\times$}}\put(157.33,57.98){\makebox(0,0){$\scriptstyle\times$}}\put(187.67,58.09){\makebox(0,0){$\scriptstyle\times$}}\put(218,58.31){\makebox(0,0){$\scriptstyle\times$}}
\color[HTML]{4A7C2C}\linethickness{0.95pt}\polyline(36,62.44)(66.33,61.28)(96.67,61.5)(127,61.94)(157.33,62.93)(187.67,63.7)(218,65.02)
\put(36,62.44){\makebox(0,0){$\scriptstyle+$}}\put(66.33,61.28){\makebox(0,0){$\scriptstyle+$}}\put(96.67,61.5){\makebox(0,0){$\scriptstyle+$}}\put(127,61.94){\makebox(0,0){$\scriptstyle+$}}\put(157.33,62.93){\makebox(0,0){$\scriptstyle+$}}\put(187.67,63.7){\makebox(0,0){$\scriptstyle+$}}\put(218,65.02){\makebox(0,0){$\scriptstyle+$}}
\color[HTML]{005B96}\linethickness{0.95pt}\polyline(36,61.06)(66.33,60.18)(96.67,60.51)(127,61.28)(157.33,63.04)(187.67,66.34)(218,70.3)
\put(36,61.06){\makebox(0,0){$\scriptstyle\star$}}\put(66.33,60.18){\makebox(0,0){$\scriptstyle\star$}}\put(96.67,60.51){\makebox(0,0){$\scriptstyle\star$}}\put(127,61.28){\makebox(0,0){$\scriptstyle\star$}}\put(157.33,63.04){\makebox(0,0){$\scriptstyle\star$}}\put(187.67,66.34){\makebox(0,0){$\scriptstyle\star$}}\put(218,70.3){\makebox(0,0){$\scriptstyle\star$}}
\color[HTML]{6E7781}\linethickness{0.95pt}\polyline(36,62.32)(66.33,62.49)(96.67,62.93)(127,63.59)(157.33,65.46)(187.67,67.11)(218,70.85)
\put(36,62.32){\makebox(0,0){$\scriptstyle\diamond$}}\put(66.33,62.49){\makebox(0,0){$\scriptstyle\diamond$}}\put(96.67,62.93){\makebox(0,0){$\scriptstyle\diamond$}}\put(127,63.59){\makebox(0,0){$\scriptstyle\diamond$}}\put(157.33,65.46){\makebox(0,0){$\scriptstyle\diamond$}}\put(187.67,67.11){\makebox(0,0){$\scriptstyle\diamond$}}\put(218,70.85){\makebox(0,0){$\scriptstyle\diamond$}}
\color[HTML]{173C62}\linethickness{1.10pt}\polyline(36,61.44)(66.33,61.17)(96.67,61.39)(127,61.39)(157.33,61.5)(187.67,61.94)(218,62.82)
\put(36,61.44){\makebox(0,0){$\scriptstyle\blacktriangledown$}}\put(66.33,61.17){\makebox(0,0){$\scriptstyle\blacktriangledown$}}\put(96.67,61.39){\makebox(0,0){$\scriptstyle\blacktriangledown$}}\put(127,61.39){\makebox(0,0){$\scriptstyle\blacktriangledown$}}\put(157.33,61.5){\makebox(0,0){$\scriptstyle\blacktriangledown$}}\put(187.67,61.94){\makebox(0,0){$\scriptstyle\blacktriangledown$}}\put(218,62.82){\makebox(0,0){$\scriptstyle\blacktriangledown$}}
\color[HTML]{C68600}\linethickness{1.10pt}\polyline(36,61.44)(66.33,63.59)(96.67,74.92)(127,108.91)(157.33,149.83)(187.67,164.9)(218,166)
\put(36,61.44){\makebox(0,0){$\scriptstyle\triangle$}}\put(66.33,63.59){\makebox(0,0){$\scriptstyle\triangle$}}\put(96.67,74.92){\makebox(0,0){$\scriptstyle\triangle$}}\put(127,108.91){\makebox(0,0){$\scriptstyle\triangle$}}\put(157.33,149.83){\makebox(0,0){$\scriptstyle\triangle$}}\put(187.67,164.9){\makebox(0,0){$\scriptstyle\triangle$}}\put(218,166){\makebox(0,0){$\scriptstyle\triangle$}}
\color[HTML]{007866}\linethickness{1.10pt}\polyline(36,62.82)(66.33,63.81)(96.67,65.79)(127,68.54)(157.33,73.6)(187.67,81.41)(218,93.73)
\put(36,62.82){\makebox(0,0){$\scriptstyle\blacktriangle$}}\put(66.33,63.81){\makebox(0,0){$\scriptstyle\blacktriangle$}}\put(96.67,65.79){\makebox(0,0){$\scriptstyle\blacktriangle$}}\put(127,68.54){\makebox(0,0){$\scriptstyle\blacktriangle$}}\put(157.33,73.6){\makebox(0,0){$\scriptstyle\blacktriangle$}}\put(187.67,81.41){\makebox(0,0){$\scriptstyle\blacktriangle$}}\put(218,93.73){\makebox(0,0){$\scriptstyle\blacktriangle$}}
\color[HTML]{C2491A}\linethickness{1.35pt}\polyline(36,62.55)(66.33,63.15)(96.67,67.55)(127,86.03)(157.33,131.24)(187.67,162.04)(218,165.89)
\put(36,62.55){\makebox(0,0){$\scriptstyle\blacksquare$}}\put(66.33,63.15){\makebox(0,0){$\scriptstyle\blacksquare$}}\put(96.67,67.55){\makebox(0,0){$\scriptstyle\blacksquare$}}\put(127,86.03){\makebox(0,0){$\scriptstyle\blacksquare$}}\put(157.33,131.24){\makebox(0,0){$\scriptstyle\blacksquare$}}\put(187.67,162.04){\makebox(0,0){$\scriptstyle\blacksquare$}}\put(218,165.89){\makebox(0,0){$\scriptstyle\blacksquare$}}
\color[HTML]{111111}\linethickness{0.95pt}\polyline(36,61.61)(66.33,62.27)(96.67,66.67)(127,85.81)(157.33,130.36)(187.67,161.93)(218,165.89)
\put(36,61.61){\circle{4.4}}\put(66.33,62.27){\circle{4.4}}\put(96.67,66.67){\circle{4.4}}\put(127,85.81){\circle{4.4}}\put(157.33,130.36){\circle{4.4}}\put(187.67,161.93){\circle{4.4}}\put(218,165.89){\circle{4.4}}
\color{black}
\put(355,179){\makebox(0,0){\small\bfseries (b) Sparse alternative ($|\mathcal S|=2$)}}
\color{black!16}\linethickness{.45pt}
\Line(264,83.5)(446,83.5)\Line(264,111)(446,111)\Line(264,138.5)(446,138.5)\Line(264,166)(446,166)
\color{black!46}\linethickness{.55pt}\Line(264,61.5)(446,61.5)
\color{black!78}\linethickness{.65pt}\Line(264,56)(446,56)\Line(264,56)(264,166)
\Line(264,56)(264,53.5)\put(264,46){\makebox(0,0){0}}\Line(324.67,56)(324.67,53.5)\put(324.67,46){\makebox(0,0){2}}\Line(385.33,56)(385.33,53.5)\put(385.33,46){\makebox(0,0){4}}\Line(446,56)(446,53.5)\put(446,46){\makebox(0,0){6}}
\color{black}
\put(355,33){\makebox(0,0){Shift $a$}}
\color[HTML]{835299}\linethickness{0.95pt}\polyline(264,57.92)(294.33,57.98)(324.67,57.98)(355,57.98)(370.17,57.98)(385.33,57.98)(400.5,57.98)(415.67,57.98)(430.83,57.98)(446,57.98)
\put(264,57.92){\makebox(0,0){$\scriptstyle\times$}}\put(294.33,57.98){\makebox(0,0){$\scriptstyle\times$}}\put(324.67,57.98){\makebox(0,0){$\scriptstyle\times$}}\put(355,57.98){\makebox(0,0){$\scriptstyle\times$}}\put(370.17,57.98){\makebox(0,0){$\scriptstyle\times$}}\put(385.33,57.98){\makebox(0,0){$\scriptstyle\times$}}\put(400.5,57.98){\makebox(0,0){$\scriptstyle\times$}}\put(415.67,57.98){\makebox(0,0){$\scriptstyle\times$}}\put(430.83,57.98){\makebox(0,0){$\scriptstyle\times$}}\put(446,57.98){\makebox(0,0){$\scriptstyle\times$}}
\color[HTML]{4A7C2C}\linethickness{0.95pt}\polyline(264,62.44)(294.33,61.28)(324.67,61.28)(355,61.61)(370.17,61.72)(385.33,61.72)(400.5,62.16)(415.67,62.82)(430.83,63.04)(446,63.26)
\put(264,62.44){\makebox(0,0){$\scriptstyle+$}}\put(294.33,61.28){\makebox(0,0){$\scriptstyle+$}}\put(324.67,61.28){\makebox(0,0){$\scriptstyle+$}}\put(355,61.61){\makebox(0,0){$\scriptstyle+$}}\put(370.17,61.72){\makebox(0,0){$\scriptstyle+$}}\put(385.33,61.72){\makebox(0,0){$\scriptstyle+$}}\put(400.5,62.16){\makebox(0,0){$\scriptstyle+$}}\put(415.67,62.82){\makebox(0,0){$\scriptstyle+$}}\put(430.83,63.04){\makebox(0,0){$\scriptstyle+$}}\put(446,63.26){\makebox(0,0){$\scriptstyle+$}}
\color[HTML]{005B96}\linethickness{0.95pt}\polyline(264,61.06)(294.33,60.18)(324.67,60.29)(355,60.4)(370.17,60.62)(385.33,60.95)(400.5,61.28)(415.67,61.72)(430.83,61.72)(446,61.94)
\put(264,61.06){\makebox(0,0){$\scriptstyle\star$}}\put(294.33,60.18){\makebox(0,0){$\scriptstyle\star$}}\put(324.67,60.29){\makebox(0,0){$\scriptstyle\star$}}\put(355,60.4){\makebox(0,0){$\scriptstyle\star$}}\put(370.17,60.62){\makebox(0,0){$\scriptstyle\star$}}\put(385.33,60.95){\makebox(0,0){$\scriptstyle\star$}}\put(400.5,61.28){\makebox(0,0){$\scriptstyle\star$}}\put(415.67,61.72){\makebox(0,0){$\scriptstyle\star$}}\put(430.83,61.72){\makebox(0,0){$\scriptstyle\star$}}\put(446,61.94){\makebox(0,0){$\scriptstyle\star$}}
\color[HTML]{6E7781}\linethickness{0.95pt}\polyline(264,62.32)(294.33,62.71)(324.67,64.47)(355,77.56)(370.17,96.26)(385.33,119.36)(400.5,144)(415.67,156.54)(430.83,163.14)(446,165.56)
\put(264,62.32){\makebox(0,0){$\scriptstyle\diamond$}}\put(294.33,62.71){\makebox(0,0){$\scriptstyle\diamond$}}\put(324.67,64.47){\makebox(0,0){$\scriptstyle\diamond$}}\put(355,77.56){\makebox(0,0){$\scriptstyle\diamond$}}\put(370.17,96.26){\makebox(0,0){$\scriptstyle\diamond$}}\put(385.33,119.36){\makebox(0,0){$\scriptstyle\diamond$}}\put(400.5,144){\makebox(0,0){$\scriptstyle\diamond$}}\put(415.67,156.54){\makebox(0,0){$\scriptstyle\diamond$}}\put(430.83,163.14){\makebox(0,0){$\scriptstyle\diamond$}}\put(446,165.56){\makebox(0,0){$\scriptstyle\diamond$}}
\color[HTML]{173C62}\linethickness{1.10pt}\polyline(264,61.44)(294.33,61.17)(324.67,61.28)(355,61.39)(370.17,61.39)(385.33,61.39)(400.5,61.39)(415.67,61.39)(430.83,61.28)(446,61.5)
\put(264,61.44){\makebox(0,0){$\scriptstyle\blacktriangledown$}}\put(294.33,61.17){\makebox(0,0){$\scriptstyle\blacktriangledown$}}\put(324.67,61.28){\makebox(0,0){$\scriptstyle\blacktriangledown$}}\put(355,61.39){\makebox(0,0){$\scriptstyle\blacktriangledown$}}\put(370.17,61.39){\makebox(0,0){$\scriptstyle\blacktriangledown$}}\put(385.33,61.39){\makebox(0,0){$\scriptstyle\blacktriangledown$}}\put(400.5,61.39){\makebox(0,0){$\scriptstyle\blacktriangledown$}}\put(415.67,61.39){\makebox(0,0){$\scriptstyle\blacktriangledown$}}\put(430.83,61.28){\makebox(0,0){$\scriptstyle\blacktriangledown$}}\put(446,61.5){\makebox(0,0){$\scriptstyle\blacktriangledown$}}
\color[HTML]{C68600}\linethickness{1.10pt}\polyline(264,61.44)(294.33,61.83)(324.67,65.13)(355,70.96)(370.17,76.13)(385.33,84.82)(400.5,95.05)(415.67,106.49)(430.83,120.35)(446,133.55)
\put(264,61.44){\makebox(0,0){$\scriptstyle\triangle$}}\put(294.33,61.83){\makebox(0,0){$\scriptstyle\triangle$}}\put(324.67,65.13){\makebox(0,0){$\scriptstyle\triangle$}}\put(355,70.96){\makebox(0,0){$\scriptstyle\triangle$}}\put(370.17,76.13){\makebox(0,0){$\scriptstyle\triangle$}}\put(385.33,84.82){\makebox(0,0){$\scriptstyle\triangle$}}\put(400.5,95.05){\makebox(0,0){$\scriptstyle\triangle$}}\put(415.67,106.49){\makebox(0,0){$\scriptstyle\triangle$}}\put(430.83,120.35){\makebox(0,0){$\scriptstyle\triangle$}}\put(446,133.55){\makebox(0,0){$\scriptstyle\triangle$}}
\color[HTML]{007866}\linethickness{1.10pt}\polyline(264,62.82)(294.33,63.92)(324.67,69.31)(355,96.7)(370.17,122.66)(385.33,144.22)(400.5,157.2)(415.67,163.69)(430.83,165.78)(446,166)
\put(264,62.82){\makebox(0,0){$\scriptstyle\blacktriangle$}}\put(294.33,63.92){\makebox(0,0){$\scriptstyle\blacktriangle$}}\put(324.67,69.31){\makebox(0,0){$\scriptstyle\blacktriangle$}}\put(355,96.7){\makebox(0,0){$\scriptstyle\blacktriangle$}}\put(370.17,122.66){\makebox(0,0){$\scriptstyle\blacktriangle$}}\put(385.33,144.22){\makebox(0,0){$\scriptstyle\blacktriangle$}}\put(400.5,157.2){\makebox(0,0){$\scriptstyle\blacktriangle$}}\put(415.67,163.69){\makebox(0,0){$\scriptstyle\blacktriangle$}}\put(430.83,165.78){\makebox(0,0){$\scriptstyle\blacktriangle$}}\put(446,166){\makebox(0,0){$\scriptstyle\blacktriangle$}}
\color[HTML]{C2491A}\linethickness{1.35pt}\polyline(264,62.55)(294.33,63.37)(324.67,67.11)(355,88.23)(370.17,111.55)(385.33,135.86)(400.5,152.25)(415.67,161.6)(430.83,165.23)(446,165.89)
\put(264,62.55){\makebox(0,0){$\scriptstyle\blacksquare$}}\put(294.33,63.37){\makebox(0,0){$\scriptstyle\blacksquare$}}\put(324.67,67.11){\makebox(0,0){$\scriptstyle\blacksquare$}}\put(355,88.23){\makebox(0,0){$\scriptstyle\blacksquare$}}\put(370.17,111.55){\makebox(0,0){$\scriptstyle\blacksquare$}}\put(385.33,135.86){\makebox(0,0){$\scriptstyle\blacksquare$}}\put(400.5,152.25){\makebox(0,0){$\scriptstyle\blacksquare$}}\put(415.67,161.6){\makebox(0,0){$\scriptstyle\blacksquare$}}\put(430.83,165.23){\makebox(0,0){$\scriptstyle\blacksquare$}}\put(446,165.89){\makebox(0,0){$\scriptstyle\blacksquare$}}
\color[HTML]{111111}\linethickness{0.95pt}\polyline(264,61.61)(294.33,62.16)(324.67,66.67)(355,87.68)(370.17,111.55)(385.33,135.97)(400.5,152.14)(415.67,161.27)(430.83,165.45)(446,165.89)
\put(264,61.61){\circle{4.4}}\put(294.33,62.16){\circle{4.4}}\put(324.67,66.67){\circle{4.4}}\put(355,87.68){\circle{4.4}}\put(370.17,111.55){\circle{4.4}}\put(385.33,135.97){\circle{4.4}}\put(400.5,152.14){\circle{4.4}}\put(415.67,161.27){\circle{4.4}}\put(430.83,165.45){\circle{4.4}}\put(446,165.89){\circle{4.4}}
\color{black}
\end{picture}\endgroup
\caption{Two-sample rejection percentages at the $5\%$ level under the Heteroscedastic model with $n_1=100$, $n_2=120$, and $d=500$ for alternating low-variance shifts under dense support $\mathcal S=\{1,\ldots,250\}$ in panel~(a) and sparse support $\mathcal S=\{1,2\}$ in panel~(b). Oracle, Quad, and Max use known population contrast standard deviations, and horizontal lines mark $5\%$.}\label{fig:sim-two}
\end{figure}
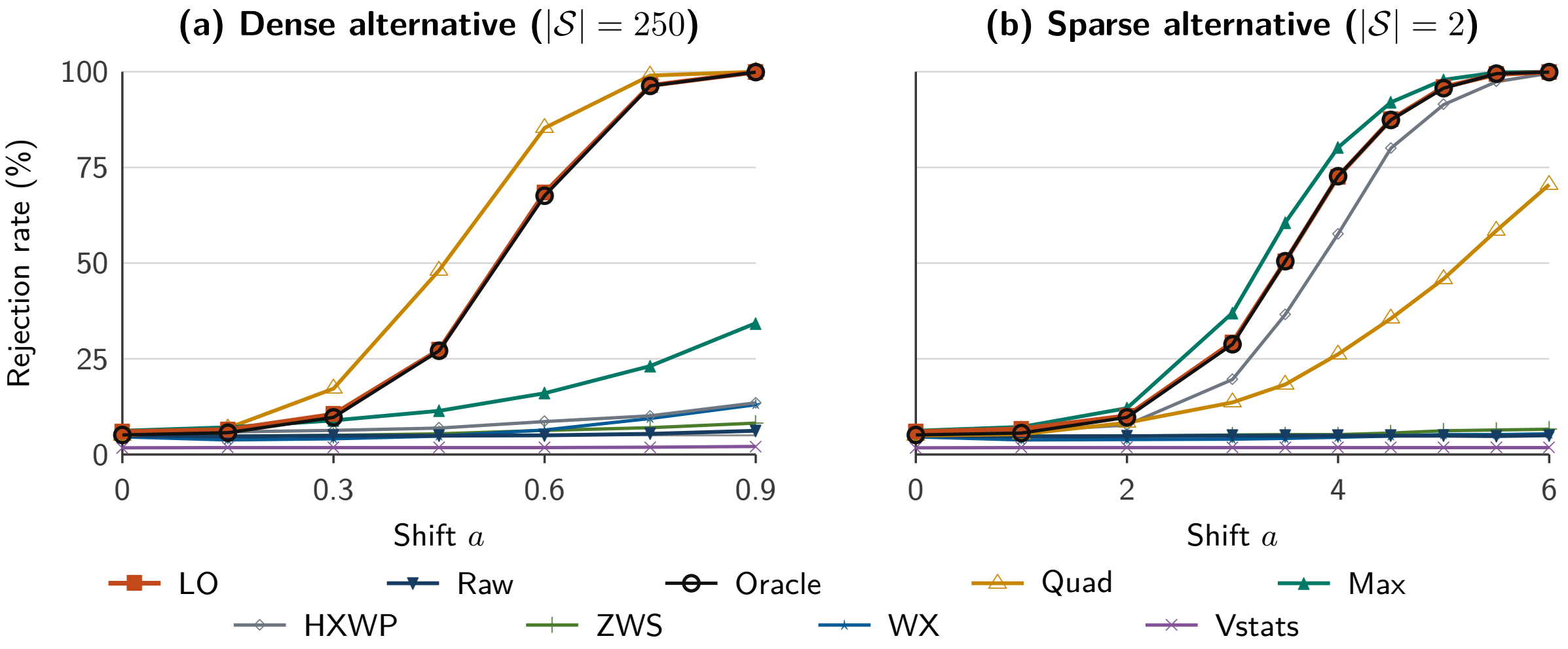

Figure~\ref{fig:sim-two} shows the same pattern of adaptation under unequal covariances.
Across both panels, LO and Oracle differ by at most $1.1$ percentage points.
Under the dense shift in panel~(a), LO trails Quad by up to $20.8$ percentage points. Max lags behind, and Raw, HXWP, ZWS, WX, and Vstats remain below $14\%$.
Under the sparse shift in panel~(b), LO stays within $10.1$ percentage points of Max and exceeds HXWP at all displayed shifts.
At $a=3.5$, Quad and Max attain power of $18.3\%$ and $60.6\%$, respectively. Raw, ZWS, WX, and Vstats remain near their null rejection rates.

\subsection{The Contribution of Individual and Growing Orders}\label{sec:sim-orders}

Following Sections~\ref{sec:power-omit} and~\ref{sec:power-moving}, we examine two one-sample settings using raw scores under independent unit-variance errors at the $5\%$ level.
\begin{enumerate}
\setlength{\itemsep}{1pt}\setlength{\parskip}{0pt}\setlength{\topsep}{3pt}
\item[\textup{(a)}] \emph{Omitting order one}: standard normal errors with $n=120$, $d=10{,}000$, and $\theta_j=a/\sqrt d$ for $a\in[0,4.5]$. We compare $A_6$, $A_6\setminus\{1\}$, $|U_1|$, and $M_0$.
\item[\textup{(b)}] \emph{Raising the upper order $Q$}: sparse-impulse errors $\varepsilon_{ij}=0.1\,Z_{ij}+\sqrt{99}\,I_{ij}\zeta_{ij}$ with $d/n=400$.
\end{enumerate}
In setting~(b), $Z_{ij}\sim N(0,1)$, $I_{ij}\sim\mathrm{Bernoulli}(0.01)$, and Rademacher $\zeta_{ij}$ are independent.
Fixing $d/n=400$ across $(n,d)\in\{(25,10{,}000),(50,20{,}000),(100,40{,}000)\}$, we set $w=\frac{7}{8}(\log d)^{2/3}$, $k=\lfloor\sqrt d\,e^{-w}\rfloor=2$, and alternating shifts $\theta_j=(-1)^{j-1}a\,\ind\{j\le k\}$ with $a=1.5\sqrt w$, and compare $A_Q$ for $Q=1,\ldots,12$.

\begin{figure}[htbp]
\centering\linespread{1.08}\small
\begingroup\setlength{\unitlength}{1pt}\sffamily\footnotesize
\begin{picture}(456,190)
\put(127,179){\makebox(0,0){\small\bfseries (a) Omitting order one ($n=120$, $d=10{,}000$)}}
\color{black!16}\linethickness{.45pt}
\Line(36,83.5)(218,83.5)\Line(36,111)(218,111)\Line(36,138.5)(218,138.5)\Line(36,166)(218,166)
\color{black!46}\linethickness{.55pt}\Line(36,61.5)(218,61.5)
\color{black!78}\linethickness{.65pt}\Line(36,56)(218,56)\Line(36,56)(36,166)
\put(32,56){\makebox(0,0)[r]{0}}\put(32,83.5){\makebox(0,0)[r]{25}}\put(32,111){\makebox(0,0)[r]{50}}\put(32,138.5){\makebox(0,0)[r]{75}}\put(32,166){\makebox(0,0)[r]{100}}
\color{black}\put(7,111){\makebox(0,0){\rotatebox{90}{Rejection rate (\%)}}}\color{black!78}
\Line(36,56)(36,53.5)\put(36,46){\makebox(0,0){0}}\Line(96.67,56)(96.67,53.5)\put(96.67,46){\makebox(0,0){1.5}}\Line(157.33,56)(157.33,53.5)\put(157.33,46){\makebox(0,0){3}}\Line(218,56)(218,53.5)\put(218,46){\makebox(0,0){4.5}}
\color{black}
\put(127,34){\makebox(0,0){Shift $a$}}
\color[HTML]{835299}\linethickness{0.95pt}\polyline(36.0,60.73)(76.44,61.72)(116.89,61.94)(137.11,61.83)(157.33,61.94)(177.56,61.83)(197.78,61.72)(218.0,61.72)
\put(36.0,60.73){\makebox(0,0){$\scriptstyle\times$}}\put(76.44,61.72){\makebox(0,0){$\scriptstyle\times$}}\put(116.89,61.94){\makebox(0,0){$\scriptstyle\times$}}\put(137.11,61.83){\makebox(0,0){$\scriptstyle\times$}}\put(157.33,61.94){\makebox(0,0){$\scriptstyle\times$}}\put(177.56,61.83){\makebox(0,0){$\scriptstyle\times$}}\put(197.78,61.72){\makebox(0,0){$\scriptstyle\times$}}\put(218.0,61.72){\makebox(0,0){$\scriptstyle\times$}}
\color[HTML]{C2491A}\linethickness{1.25pt}\polyline(36.0,62.11)(76.44,63.04)(116.89,63.15)(137.11,63.26)(157.33,63.37)(177.56,63.48)(197.78,63.48)(218.0,63.48)
\put(36.0,62.11){\makebox(0,0){$\scriptstyle\blacksquare$}}\put(76.44,63.04){\makebox(0,0){$\scriptstyle\blacksquare$}}\put(116.89,63.15){\makebox(0,0){$\scriptstyle\blacksquare$}}\put(137.11,63.26){\makebox(0,0){$\scriptstyle\blacksquare$}}\put(157.33,63.37){\makebox(0,0){$\scriptstyle\blacksquare$}}\put(177.56,63.48){\makebox(0,0){$\scriptstyle\blacksquare$}}\put(197.78,63.48){\makebox(0,0){$\scriptstyle\blacksquare$}}\put(218.0,63.48){\makebox(0,0){$\scriptstyle\blacksquare$}}
\color[HTML]{007866}\linethickness{1.05pt}\polyline(36.0,61.5)(76.44,76.79)(116.89,114.41)(137.11,135.2)(157.33,149.83)(177.56,159.18)(197.78,163.36)(218.0,165.56)
\put(36.0,61.5){\makebox(0,0){$\scriptstyle\blacktriangle$}}\put(76.44,76.79){\makebox(0,0){$\scriptstyle\blacktriangle$}}\put(116.89,114.41){\makebox(0,0){$\scriptstyle\blacktriangle$}}\put(137.11,135.2){\makebox(0,0){$\scriptstyle\blacktriangle$}}\put(157.33,149.83){\makebox(0,0){$\scriptstyle\blacktriangle$}}\put(177.56,159.18){\makebox(0,0){$\scriptstyle\blacktriangle$}}\put(197.78,163.36){\makebox(0,0){$\scriptstyle\blacktriangle$}}\put(218.0,165.56){\makebox(0,0){$\scriptstyle\blacktriangle$}}
\color[HTML]{173C62}\linethickness{1.30pt}\polyline(36.0,61.99)(76.44,67.88)(116.89,90.76)(137.11,108.36)(157.33,130.03)(177.56,145.54)(197.78,156.43)(218.0,161.71)
\put(36.0,61.99){\circle*{3.4}}\put(76.44,67.88){\circle*{3.4}}\put(116.89,90.76){\circle*{3.4}}\put(137.11,108.36){\circle*{3.4}}\put(157.33,130.03){\circle*{3.4}}\put(177.56,145.54){\circle*{3.4}}\put(197.78,156.43){\circle*{3.4}}\put(218.0,161.71){\circle*{3.4}}
\color[HTML]{173C62}\linethickness{1.30pt}\Line(44,19)(58,19)\put(51,19){\circle*{3.4}}\color{black}\put(63,19){\makebox(0,0)[l]{$A_6$}}
\color[HTML]{C2491A}\linethickness{1.25pt}\Line(126,19)(140,19)\put(133,19){\makebox(0,0){$\scriptstyle\blacksquare$}}\color{black}\put(145,19){\makebox(0,0)[l]{$A_6\setminus\{1\}$}}
\color[HTML]{007866}\linethickness{1.05pt}\Line(44,7)(58,7)\put(51,7){\makebox(0,0){$\scriptstyle\blacktriangle$}}\color{black}\put(63,7){\makebox(0,0)[l]{$|U_1|$}}
\color[HTML]{835299}\linethickness{0.95pt}\Line(126,7)(140,7)\put(133,7){\makebox(0,0){$\scriptstyle\times$}}\color{black}\put(145,7){\makebox(0,0)[l]{$M_0$}}
\put(355,179){\makebox(0,0){\small\bfseries (b) Raising the upper order $Q$}}
\color{black!16}\linethickness{.45pt}
\Line(264,83.5)(446,83.5)\Line(264,111)(446,111)\Line(264,138.5)(446,138.5)\Line(264,166)(446,166)
\color{black!46}\linethickness{.55pt}\Line(264,61.5)(446,61.5)
\color{black!78}\linethickness{.65pt}\Line(264,56)(446,56)\Line(264,56)(264,166)
\Line(280.55,56)(280.55,53.5)\put(280.55,46){\makebox(0,0){2}}\Line(313.64,56)(313.64,53.5)\put(313.64,46){\makebox(0,0){4}}\Line(346.73,56)(346.73,53.5)\put(346.73,46){\makebox(0,0){6}}\Line(379.82,56)(379.82,53.5)\put(379.82,46){\makebox(0,0){8}}\Line(412.91,56)(412.91,53.5)\put(412.91,46){\makebox(0,0){10}}\Line(446.0,56)(446.0,53.5)\put(446.0,46){\makebox(0,0){12}}
\color{black}
\put(355,34){\makebox(0,0){Upper order $Q$ in $A_Q$}}
\color[HTML]{007866}\linethickness{1.10pt}\polyline(264.0,61.72)(280.55,63.04)(297.09,62.49)(313.64,81.63)(330.18,102.31)(346.73,156.32)(363.27,162.48)(379.82,165.12)(396.36,165.78)(412.91,165.89)(429.45,166.0)(446.0,166.0)
\put(264.0,61.72){\makebox(0,0){$\scriptstyle\blacktriangle$}}\put(280.55,63.04){\makebox(0,0){$\scriptstyle\blacktriangle$}}\put(297.09,62.49){\makebox(0,0){$\scriptstyle\blacktriangle$}}\put(313.64,81.63){\makebox(0,0){$\scriptstyle\blacktriangle$}}\put(330.18,102.31){\makebox(0,0){$\scriptstyle\blacktriangle$}}\put(346.73,156.32){\makebox(0,0){$\scriptstyle\blacktriangle$}}\put(363.27,162.48){\makebox(0,0){$\scriptstyle\blacktriangle$}}\put(379.82,165.12){\makebox(0,0){$\scriptstyle\blacktriangle$}}\put(396.36,165.78){\makebox(0,0){$\scriptstyle\blacktriangle$}}\put(412.91,165.89){\makebox(0,0){$\scriptstyle\blacktriangle$}}\put(429.45,166.0){\makebox(0,0){$\scriptstyle\blacktriangle$}}\put(446.0,166.0){\makebox(0,0){$\scriptstyle\blacktriangle$}}
\color[HTML]{C2491A}\linethickness{1.25pt}\polyline(264.0,62.49)(280.55,63.04)(297.09,62.38)(313.64,63.92)(330.18,69.97)(346.73,103.19)(363.27,131.35)(379.82,156.21)(396.36,163.25)(412.91,165.56)(429.45,165.89)(446.0,166.0)
\put(264.0,62.49){\makebox(0,0){$\scriptstyle\blacksquare$}}\put(280.55,63.04){\makebox(0,0){$\scriptstyle\blacksquare$}}\put(297.09,62.38){\makebox(0,0){$\scriptstyle\blacksquare$}}\put(313.64,63.92){\makebox(0,0){$\scriptstyle\blacksquare$}}\put(330.18,69.97){\makebox(0,0){$\scriptstyle\blacksquare$}}\put(346.73,103.19){\makebox(0,0){$\scriptstyle\blacksquare$}}\put(363.27,131.35){\makebox(0,0){$\scriptstyle\blacksquare$}}\put(379.82,156.21){\makebox(0,0){$\scriptstyle\blacksquare$}}\put(396.36,163.25){\makebox(0,0){$\scriptstyle\blacksquare$}}\put(412.91,165.56){\makebox(0,0){$\scriptstyle\blacksquare$}}\put(429.45,165.89){\makebox(0,0){$\scriptstyle\blacksquare$}}\put(446.0,166.0){\makebox(0,0){$\scriptstyle\blacksquare$}}
\color[HTML]{173C62}\linethickness{1.35pt}\polyline(264.0,62.27)(280.55,61.61)(297.09,61.61)(313.64,62.71)(330.18,62.93)(346.73,66.78)(363.27,77.01)(379.82,104.62)(396.36,137.40)(412.91,151.70)(429.45,162.15)(446.0,163.91)
\put(264.0,62.27){\circle*{3.4}}\put(280.55,61.61){\circle*{3.4}}\put(297.09,61.61){\circle*{3.4}}\put(313.64,62.71){\circle*{3.4}}\put(330.18,62.93){\circle*{3.4}}\put(346.73,66.78){\circle*{3.4}}\put(363.27,77.01){\circle*{3.4}}\put(379.82,104.62){\circle*{3.4}}\put(396.36,137.40){\circle*{3.4}}\put(412.91,151.70){\circle*{3.4}}\put(429.45,162.15){\circle*{3.4}}\put(446.0,163.91){\circle*{3.4}}
\color[HTML]{007866}\linethickness{1.10pt}\Line(250,19)(262,19)\put(256,19){\makebox(0,0){$\scriptstyle\blacktriangle$}}\color{black}\put(265,19){\makebox(0,0)[l]{\scriptsize $n=25,\,d=10{,}000$}}
\color[HTML]{C2491A}\linethickness{1.25pt}\Line(352,19)(364,19)\put(358,19){\makebox(0,0){$\scriptstyle\blacksquare$}}\color{black}\put(367,19){\makebox(0,0)[l]{\scriptsize $n=50,\,d=20{,}000$}}
\color[HTML]{173C62}\linethickness{1.35pt}\Line(292,7)(304,7)\put(298,7){\circle*{3.4}}\color{black}\put(307,7){\makebox(0,0)[l]{\scriptsize $n=100,\,d=40{,}000$}}
\color{black}
\end{picture}\endgroup
\caption{One-sample rejection percentages at the $5\%$ level for raw scores under independent unit-variance errors. Panel~(a) evaluates omitting order one under Gaussian noise with $n=120$ and $d=10{,}000$. Panel~(b) evaluates raising the upper order $Q$ in $A_Q$ under sparse-impulse noise with two active coordinates at each displayed scale and $d/n=400$. Horizontal lines mark $5\%$.}\label{fig:sim-orders}
\end{figure}
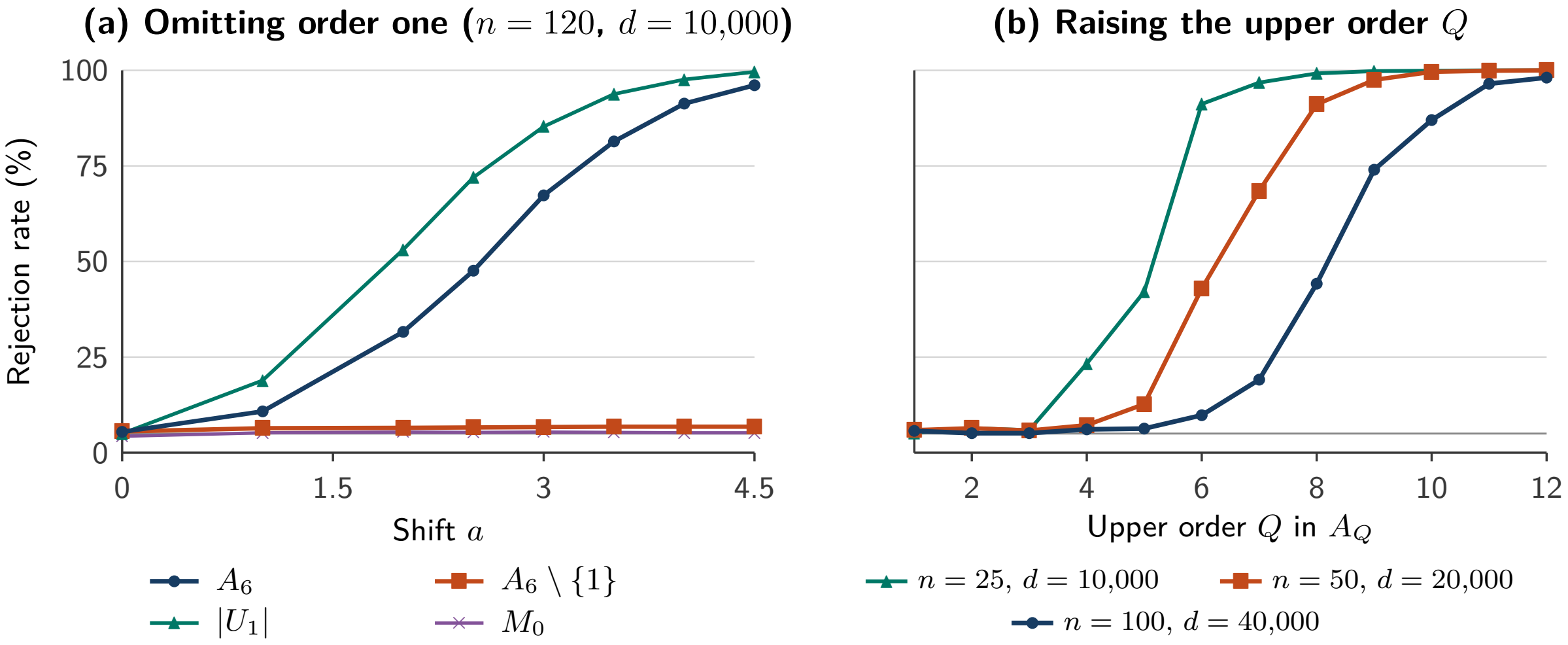

Across all collections in Figure~\ref{fig:sim-orders}, empirical null rejection rates stay close to the nominal $5\%$ level, as reported in Section~\ref{sec:supp-growing} of the supplementary material.
In panel~(a), retaining order one lifts power at $a=2.5$ from $6.6\%$ for $A_6\setminus\{1\}$ to $47.6\%$ for $A_6$ against $72.0\%$ for $|U_1|$, with $A_6$ approaching $|U_1|$ at larger shifts while $A_6\setminus\{1\}$ and $M_0$ stay near $5\%$.
In panel~(b), $A_2$ stays near $5\%$ at all three scales. As $n$ and $d$ grow, the power transition shifts to the right.
Power for $A_6$ falls from $91.2\%$ to $42.9\%$ and then $9.8\%$, while $A_{12}$ attains $100.0\%$, $100.0\%$, and $98.1\%$, respectively.
These finite-sample gains illustrate the benefit of increasing $Q$ under the sparse-impulse design.

\section{APPLICATION TO BREAST CANCER CHEMOTHERAPY RESPONSE}\label{sec:realdata}

Identifying pre-treatment transcriptional pathways associated with neoadjuvant chemotherapy response is a central goal in breast oncology.
We analyze pre-treatment expression profiles from the multicenter taxane-anthracycline study of \citet{Hatzis}, which developed a genomic predictor of chemosensitivity and distant relapse-free survival in predominantly human epidermal growth factor receptor 2-negative breast cancer, using pathologic complete response versus residual disease as our grouping variable.
Pathway-level expression profiles combine strong co-expression dependence, wide cross-gene variance heterogeneity, and unknown signal sparsity across biological processes.

We use the published Affymetrix HG-U133A matrix from \citet{Hatzis} (NCBI Gene Expression Omnibus GSE25066), processed with MAS~5.0, $\log_2$-transformed, and scaled to a reference gene distribution.
We restrict the analysis to immunohistochemistry-confirmed estrogen receptor-negative tumors with recorded pathologic response to reduce confounding by hormone receptor status.
This yields $n_1=68$ pathologic complete responders and $n_2=129$ patients with residual disease.
Of all $197$ patients, $187$ have confirmed human epidermal growth factor receptor 2-negative tumors.
Averaging multiple probes per unambiguous gene symbol produces $12{,}502$ unique genes.
We test all $50$ MSigDB Hallmark pathways \citep{Liberzon} of sizes $d=28$ to $195$ together with their $3{,}977$-gene union.
We compute each gene's sample variance across all $197$ patients. The ratio of the largest to the smallest variance ranges from $12$ to $101$ within pathways and is $124$ across the union.

We apply two-sample LO and Raw on $A_6$ with $B=5{,}000$ shared Rademacher draws and $L_t=3$, alongside HXWP, ZWS, WX, and Vstats as in Section~\ref{sec:sim-two}.
We also report individual LO marginal $p$-values for $|T_1|$, $T_2$, $T_6$, and $M$.
Table~\ref{tab:realdata} reports $p$-values for twelve representative pathways and the $3{,}977$-gene union, together with the total number of rejections at the $5\%$ level across the $50$ individual Hallmark sets.
Section~\ref{sec:supp-real} of the supplementary material shows that $L_t=4$ and $L_t=5$ yield the same $32$ LO rejections as $L_t=3$ at the $5\%$ level.
It also reports deletion-specific variance ranges, empirical odd-order cancellation ratios, and union quantile calibration diagnostics.

\begin{table}[htbp]
\centering\linespread{1.08}\footnotesize\setlength{\tabcolsep}{2.2pt}
\caption{Two-sample pathway $p$-values comparing pathologic complete response with $n_1=68$ against residual disease with $n_2=129$ in estrogen receptor-negative breast cancer from GSE25066 across representative MSigDB Hallmark pathways and their union using $B=5{,}000$ draws. Individual marginal $p$-values of $|T_1|$, $T_2$, $T_6$, and $M$ are from the LO test. Resampling entries below $0.001$ correspond to at most four exceedances among $5{,}000$ draws, HXWP and ZWS use analytic references, and Vstats reports the empirical tail proportion at weights calibrated for $\alpha=0.05$. The bottom row counts rejections at $p\le0.05$ among the $50$ individual Hallmark sets, excluding their union.}\label{tab:realdata}
\smallskip
\begin{tabular*}{\linewidth}{@{\extracolsep{\fill}}lr*{10}{r}@{}}
\toprule
Pathway & $d$ & LO & $|T_1|$ & $T_2$ & $T_6$ & $M$ & Raw & HXWP & ZWS & WX & Vstats\\
\midrule
E2F targets & 183 & 0.001 & 0.002 & 0.002 & ${<}0.001$ & ${<}0.001$ & 0.004 & ${<}0.001$ & ${<}0.001$ & ${<}0.001$ & 0.001\\
MYC targets v1 & 184 & ${<}0.001$ & 0.004 & ${<}0.001$ & ${<}0.001$ & ${<}0.001$ & 0.001 & ${<}0.001$ & ${<}0.001$ & ${<}0.001$ & 0.001\\
G2M checkpoint & 187 & ${<}0.001$ & 0.002 & 0.001 & ${<}0.001$ & ${<}0.001$ & 0.002 & ${<}0.001$ & ${<}0.001$ & ${<}0.001$ & ${<}0.001$\\
Estrogen resp.\ early & 192 & 0.002 & 0.012 & ${<}0.001$ & 0.015 & ${<}0.001$ & ${<}0.001$ & ${<}0.001$ & ${<}0.001$ & ${<}0.001$ & 0.003\\
KRAS signaling up & 194 & 0.001 & 0.091 & 0.063 & 0.004 & ${<}0.001$ & 0.343 & 0.016 & 0.196 & 0.069 & 0.146\\
TNF-$\alpha$ via NF-$\kappa$B & 193 & 0.002 & 0.566 & 0.211 & 0.004 & ${<}0.001$ & 0.007 & ${<}0.001$ & ${<}0.001$ & 0.160 & 0.036\\
Hypoxia & 187 & 0.003 & 0.656 & ${<}0.001$ & 0.974 & 0.038 & 0.006 & ${<}0.001$ & ${<}0.001$ & ${<}0.001$ & 0.004\\
Apical surface & 33 & 0.011 & 0.003 & 0.031 & 0.799 & 0.099 & 0.013 & 0.009 & 0.011 & 0.015 & 0.030\\
p53 pathway & 190 & 0.026 & 0.242 & 0.006 & 0.904 & 0.128 & 0.153 & 0.199 & 0.046 & 0.033 & 0.067\\
Heme metabolism & 189 & 0.023 & 0.476 & 0.048 & 0.388 & 0.024 & 0.654 & 0.323 & 0.648 & 0.314 & 0.319\\
Pancreas beta cells & 40 & 0.557 & 0.176 & 0.585 & 0.156 & 0.674 & 0.490 & 0.901 & 0.700 & 0.499 & 0.511\\
Interferon-$\gamma$ resp. & 174 & 0.984 & 0.635 & 0.447 & 0.632 & 0.580 & 0.976 & 0.998 & 0.802 & 0.658 & 0.709\\
\midrule
All Hallmark union & 3{,}977 & 0.003 & 0.744 & 0.003 & 0.001 & ${<}0.001$ & 0.009 & ${<}0.001$ & ${<}0.001$ & 0.001 & 0.010\\
\midrule
\multicolumn{2}{@{}l}{50 Hallmarks: $p\le0.05$} & 32 & 12 & 39 & 18 & 36 & 31 & 32 & 37 & 37 & 33\\
\bottomrule
\end{tabular*}
\end{table}

The results in Table~\ref{tab:realdata} align with prior breast oncology studies relating pre-treatment gene modules to chemotherapy response across molecular subtypes \citep{Iwamoto,Ignatiadis}.
For the contrast of pathologic complete response minus residual disease, E2F targets, MYC targets v1, and G2M checkpoint exhibit positive signed LO linear scores $T_1$ alongside small $p$-values across all orders and the maximum.
This pattern is qualitatively consistent with the E2F3 proliferation module association reported by \citet{Ignatiadis}.
Conversely, early estrogen response has a negative signed $T_1$ in this cohort, with \textit{CCND1} showing the largest absolute Welch statistic and lower mean expression in responding tumors.
On the separate $3{,}977$-gene Hallmark union, where $d$ exceeds $n_1+n_2$ by more than twentyfold, LO yields $p=0.003$.

Beyond these broadly altered proliferation pathways, the marginal $p$-values reveal complementary detection patterns across biological processes.
In TNF-$\alpha$ signaling via NF-$\kappa$B and KRAS signaling up, \textit{CCND1} and \textit{MMP11}, respectively, have the largest absolute Welch statistics.
For both pathways, the quadratic tests $T_2$ and WX do not reject at $5\%$, whereas $T_6$ and $M$ yield $p<0.005$ and LO yields $p\le0.002$.
Conversely, in hypoxia, p53, and apical surface, $T_6$ does not reject in this cohort while lower-order sums yield small $p$-values.
In particular, omitting $|T_1|$ on apical surface and recalibrating the remaining six scores raises the LO $p$-value from $0.011$ to $0.092$.
Feature scale differences are also consequential.
On KRAS signaling up, heme metabolism, and p53, LO versus Raw $p$-values are $0.001$ versus $0.343$, $0.023$ versus $0.654$, and $0.026$ versus $0.153$, respectively.
Pancreas beta cells and interferon-$\gamma$ response yield large $p$-values across all methods.
Among the $50$ individual Hallmark sets, LO rejects $32$ at $5\%$, compared with $31$ for Raw, $39$ for $T_2$, and $36$ for $M$.
LO calibrates the orders and maximum jointly within each pathway. The counts are unadjusted across pathways.

\section{DISCUSSION}\label{sec:discussion}

We have developed a unified joint multiplier bootstrap for a linear score, general completely degenerate multilinear U-statistics of growing orders, and a coordinatewise maximum under strong dependence and singular covariances.
For high-dimensional mean testing, we address unknown feature scales and, in two samples, an unknown common mean.
Under the scale and odd-order cancellation conditions of Theorem~\ref{main:lo}, leave-out standardization and cross-sample weighting preserve the joint null approximation and asymptotic level.
We give sufficient conditions for consistency and develop exact recursions for raw scores and polynomial-cost approximations with error bounds for leave-out scores.
For raw one-sample tests with unit marginal variances, an individual order can be indispensable, and growing orders can detect signals missed by every fixed-order collection and the maximum.

Several natural extensions merit further investigation.
Generalizing the cross-sample leave-out construction to $K$-group mean comparisons in a manner invariant to group ordering and reference choice is a promising next step.
Other open directions include robust high-dimensional studentization under severe finite-sample skewness, wider admissible order ranges under structured block dependence, and joint multiplier approximations for nonlinear U-statistic kernels.

\section*{SUPPLEMENTARY MATERIAL}
Sections~\ref{discussion}--\ref{sec:comp-details} of the supplementary material provide technical checks and computational recursions. Sections~\ref{sec:proof-thm1}--\ref{sec:proof-thm6} give complete proofs of all theoretical results, and Section~\ref{sec:supp-sim} reports additional simulation and real-data diagnostics.

The GitHub repository \CodeRepository{} contains the replication code, data scripts, and saved numerical results.
The analysis uses breast cancer data from NCBI GEO (GSE25066) \citep{Hatzis} and Hallmark gene sets from MSigDB \citep{Liberzon}.
All other data were simulated.

\section*{DISCLOSURE STATEMENT}
The authors report there are no competing interests to declare.

\pdfbookmark[0]{References}{references-start}
\begingroup
\setlength{\bibsep}{3.4pt}
\small\raggedright
\bibliographystyle{JASA}
\bibliography{references}
\endgroup
\clearpage
\endgroup

\SupplementLayout
\addtocontents{toc}{\protect\setcounter{tocdepth}{1}}
\pdfbookmark[0]{Supplementary Material}{appendix-start}

\thispagestyle{plain}
\begin{center}
{\large Supplementary Material to\par}\medskip
\displaytitle
\medskip {\linespread{1.12}\normalsize\AuthorLine}
\end{center}

\noindent\textbf{Note.} Sections~\ref{discussion}--\ref{sec:onefail} examine moment equivalence and the dimension limit, derive the spectral representation of the quadratic Gaussian reference, give an equivalent simultaneous-cutoff formulation of Algorithm~\ref{alg:calib}, and illustrate the failure of full-sample standardization in one sample.
Section~\ref{sec:comp-details} gives computational recursions, operation counts, and accuracy bounds for truncation and quadrature.
Sections~\ref{sec:proof-thm1}--\ref{sec:proof-thm6} prove the results in Sections~\ref{sec:calib}--\ref{sec:power} of the main article.
Section~\ref{sec:supp-sim} provides additional simulation results and sensitivity checks for Section~\ref{sec:experiments} and diagnostics for the breast cancer pathway analysis in Section~\ref{sec:realdata}.

\medskip\noindent\textbf{Code and data.} Replication files are available in the GitHub repository \CodeRepository.

{\small\tableofcontents}
\clearpage

\section{Checking the Moment-Equivalence Condition}\label{discussion}

\begin{lemma}\label{lem:projection}
Let $\mathbf Y_1,\ldots,\mathbf Y_q$ be independent centered vectors in $\R^d$ with finite second moments.
Suppose that for some $p>2$ and constants $K_i\ge1$,
$\|\mathbf u^\top\mathbf Y_i\|_{L^p}\le K_i\|\mathbf u^\top\mathbf Y_i\|_{L^2}$ for every deterministic $\mathbf u\in\R^d$ and every $i=1,\ldots,q$.
Then for any deterministic multilinear form $F:(\R^d)^q\to\R$,
\[
 \|F(\mathbf Y_1,\ldots,\mathbf Y_q)\|_{L^p}
 \le \left(\prod_{i=1}^q K_i\right)\|F(\mathbf Y_1,\ldots,\mathbf Y_q)\|_{L^2}.
\]
\end{lemma}
\begin{proof}
The claim at $q=1$ is the hypothesis.
For $q\ge2$, write $F(\mathbf Y_1,\ldots,\mathbf Y_q)=\mathbf a^\top\mathbf Y_q$, where $\mathbf a\in\R^d$ depends only on $\mathbf Y_1,\ldots,\mathbf Y_{q-1}$, and put $\mathbf b=\Cov(\mathbf Y_q)^{1/2}\mathbf a$.
Conditional on $\mathbf Y_1,\ldots,\mathbf Y_{q-1}$, the second moment of $F$ equals $\sum_{l=1}^d b_l^2$.
Applying the projection bound for $\mathbf Y_q$ conditionally and then Minkowski's inequality in $L^{p/2}$ (since $p/2>1$) gives
\[
 \|F\|_{L^p}^2
 \le K_q^2\left\|\sum_{l=1}^d b_l^2\right\|_{L^{p/2}}
 \le K_q^2\sum_{l=1}^d\|b_l\|_{L^p}^2 .
\]
Each coordinate $b_l$ is a deterministic multilinear form of $\mathbf Y_1,\ldots,\mathbf Y_{q-1}$.
By induction, the right-hand side is at most
$(\prod_{i=1}^q K_i^2)\sum_{l=1}^d\E b_l^2=(\prod_{i=1}^q K_i^2)\E F^2$.
The proof permits singular covariances and distinct distributions across the individual vectors.
\end{proof}

At $p=4$, the linear projection condition is equivalent to the quadratic-form bound in Assumption~2 of \citet{WX}.
Indeed, if $\mathbf B=\sum_l \mathbf u_l\mathbf u_l^\top$ is positive semidefinite and $\mathbf Y$ satisfies the projection bound with constant $K_0$, then
\[
 \|\mathbf Y^\top\mathbf B\mathbf Y\|_{L^2}
 \le\sum_l\|\mathbf u_l^\top\mathbf Y\|_{L^4}^2
 \le K_0^2\,\E(\mathbf Y^\top\mathbf B\mathbf Y);
\]
taking $\mathbf B=\mathbf u\mathbf u^\top$ gives the converse.

\paragraph{Why bounded coordinates alone do not suffice.}
To see that dropping the moment-equivalence bound of Assumption~\ref{ass:kernel} can invalidate Theorem~\ref{main:joint} even when all coordinates are bounded, consider a one-sample example with $q=2$, $d=n^4$, and independent observations $\mathbf X_1,\ldots,\mathbf X_n\in\{-1,1\}^d$.
Independently for each observation $i$, with probability $1/n$ we set all $d$ coordinates of $\mathbf X_i$ equal to a single Rademacher variable.
Otherwise, we draw the $d$ coordinates as independent Rademacher variables.
Every coordinate is bounded on $[-1,1]$ with mean zero and unit variance.
Thus Assumption~\ref{ass:tail} holds, and the raw and leave-out standardized statistics coincide because $X_{ij}^2\equiv1$.
The covariance matrix and null variance of $U_2$ are
\[
 \boldsymbol\Sigma=(1-1/n)\mathbf I_d+\frac1n\mathbf1\mathbf1^\top,
 \qquad
 D_2=\sum_{j,l=1}^d\Sigma_{jl}^2=d+\frac{d(d-1)}{n^2}\sim\frac{d^2}{n^2},
\]
where $\mathbf1=(1,\ldots,1)^\top\in\R^d$.

Let $E_n$ be the event that at most one observation is of the common-Rademacher type.
Then $\PP(E_n)=(1-1/n)^n+(1-1/n)^{n-1}\to 2/e$.
Conditional on the types of all $n$ observations, whenever $E_n$ occurs, every pairwise inner product $\mathbf X_i^\top\mathbf X_k$ for $i<k$ has mean zero and variance $d$, and distinct pairs remain orthogonal because each observation has conditional mean zero.
Consequently, on $E_n$ the conditional variance of $U_2/\sqrt{D_2}$ equals $d/D_2\to0$.
By Chebyshev's inequality, for every fixed $\varepsilon>0$,
\[
 \liminf_{n\to\infty}\PP\!\left(\frac{|U_2|}{\sqrt{D_2}}\le\varepsilon\right)\ge\frac2e .
\]
On the Gaussian side, the largest eigenvalue of $\boldsymbol\Sigma$ is $\lambda_1=1+(d-1)/n$, which satisfies $\lambda_1^2/D_2\to1$ because $d=n^4$.
By Proposition~\ref{prop:chisq} in Section~\ref{sec:chisq}, $U_2^{\mathbf g}/\sqrt{D_2}$ converges in distribution to $(\zeta_1^2-1)/\sqrt2$ with $\zeta_1\sim N(0,1)$, which is continuous and has no atom at zero.
Taking $\varepsilon$ sufficiently small therefore shows that $\db(\La(\mathbf U),\La(\mathbf U^{\mathbf g}))$ fails to vanish.
In this construction, the moment ratio in (\ref{m:kernel}) is at least $d n^{-2/p}/\sqrt{D_2}\sim n^{1-2/p}\to\infty$ for any $p>2$, because both observations in a fixed pair are of the common-Rademacher type with probability $n^{-2}$.
Hence Assumption~\ref{ass:kernel} cannot be omitted even when all coordinates are bounded.

\section{A Dimension Limit Under the Moment-Equivalence Condition}\label{jb:edge}

The linear comparison in Proposition~2.1 of \citet{SSrect} suggests testing the dimension condition near $(\log d)^3\log n\asymp n$.
We adapt the block construction in Appendix~F of \citet{CCKKrect} to check the moment-equivalence condition, the absolute maximum, and the conditional multiplier laws in Theorem~\ref{main:joint}.

\begin{proposition}\label{jb:lower}
There exist iid centrally symmetric observations satisfying Assumptions~\ref{ass:tail} and~\ref{ass:kernel} of the main article for the coordinate-product forms at all included orders, with $p=4$ and $(\log d)^3\log n\sim8n$, for which both rectangle comparisons in Theorem~\ref{main:joint} fail.
For Gaussian multipliers the conditional law also fails to approximate the sampling law.
\end{proposition}
\begin{proof}
Put $L=\log n$, $h_0=(n/L)^{1/3}$, $m=\lfloor e^{h_0}\rfloor$, $d=m^2$, $c=e^{-16}$, and $p_n=ch_0/n$.
For $1\le j,k\le m$, take
\[
 X_{i,jk}=G_{ij}+\sqrt L\,B_{ijk}\epsilon_{ijk},
\]
where all $G_{ij}$ are standard normal, $B_{ijk}$ are Bernoulli with success probability $p_n$, and $\epsilon_{ijk}$ are Rademacher, all mutually independent.
The marginal variance is $1+Lp_n$ and $p_n e^{2L/B_0^2}=o(1)$ for sufficiently large fixed $B_0$.
The inequality $(a+b)^2\le2a^2+2b^2$ gives the marginal exponential bound of Assumption~\ref{ass:tail}.
For each $q$, the independent centered block sums $Y_j=\sum_{k=1}^m\prod_{i=1}^q X_{i,jk}$ satisfy $\|Y_j\|_{L^4}\le C^q m$ by independence across observations.
Expanding the fourth moment gives $\|\sum_{j=1}^m Y_j\|_{L^4}\le C_0^q m^{3/2}$.
All within-block covariances are at least one and all others vanish, so $D_q\ge m^3$, verifying Assumption~\ref{ass:kernel} at $p=4$.

Choose $x$ by $m\{1-\Phi(x)\}=1$ and put $F(a)=\exp\{-2\exp(\sqrt2\,a)\}$.
For $Z_j=n^{-1/2}\sum_{i=1}^n G_{ij}$, Mills' ratio gives
$\PP(\max_j |Z_j|\le x-a/\sqrt{h_0})\to F(a)$ for fixed $a$.
The matched Gaussian sums have the form $Z_j+\sqrt{Lp_n}\,Z'_{jk}$ with independent additional standard normals.
With probability tending to one all $|Z'_{jk}|$ are at most $3\sqrt{h_0}$.
Since $Lp_n=c/h_0^2$, the lower limit of the Gaussian acceptance probability at $x$ is at least $F(3\sqrt c)$.

For one coordinate, the probability of exactly $\lceil a h_0\rceil$ positive activations and no other activations is
\[
 \binom n{\lceil a h_0\rceil}(p_n/2)^{\lceil a h_0\rceil}
 (1-p_n)^{n-\lceil a h_0\rceil}
 =\exp[-h_0\{a\log(2a/c)-a+c+o(1)\}]
\]
by Stirling's formula. For $a=0.05$ the exponent coefficient is below one.
The $m$ independent opportunities within each block therefore give both a positive and a negative displacement of magnitude at least $0.05/\sqrt{h_0}$ in every block with probability tending to one.
Indeed, the failure probability per sign and block is at most $\exp\{-\exp(c' h_0)\}$ for some $c'>0$.
Hence $\limsup\PP(M_0\le x)\le F(0.05)<F(3\sqrt c)$.
Central symmetry gives the same unconditional bound for Rademacher resampling.

We next bound the sampling acceptance probability from below.
The activation count at a coordinate exceeds $a h_0$ with probability at most $\exp[-h_0\{a\log(a/c)-a+c\}]$ for $a>c$ by the binomial exponential bound.
The exponent coefficient exceeds two at $a=0.20$ and one at $a=0.09$.
Thus all displacements are at most $0.20/\sqrt{h_0}$ in magnitude with probability tending to one.
In any given block the chance of exceeding $0.09/\sqrt{h_0}$ tends to zero.
When all displacements satisfy the first bound, only blocks with $|Z_j|>x-0.20/\sqrt{h_0}$ can cause the maximum to exceed the threshold.
Their expected number remains bounded independently of the activation counts.
Consequently $\liminf\PP(M_0\le x)\ge F(0.09)$.

Finally, consider standard normal multipliers and condition on their realization.
With probability tending to one at least $\lfloor n/500\rfloor$ of them have magnitude at least three, and $s_\xi^2=n^{-1}\sum_{i=1}^n\xi_i^2$ satisfies $h_0|s_\xi-1|=o_{\PP}(1)$.
Restrict all $\lceil0.04 h_0\rceil$ activations to a specified set of $\lfloor n/500\rfloor$ such indices, requiring the signs to agree with the multipliers or all to disagree.
For either sign the probability calculation above now has coefficient
$0.04\log(1000\cdot0.04/c)-0.04+c<1$.
Thus both displacements of magnitude at least $0.12/\sqrt{h_0}$ occur in every block with probability tending to one.
Conditional on the multipliers, the common Gaussian terms are independent $N(0,s_\xi^2)$ and independent of the activations.
Since $x\sim\sqrt{2h_0}$, the change of scale is negligible in Mills' ratio.
It follows that $\limsup \E\PP^*(M_0^*\le x)\le F(0.12)<F(0.09)$.

Convergence of the conditional rectangle distance in probability would imply convergence of the averaged probabilities by boundedness.
Restricting the rectangle to the maximum coordinate and leaving all finite-order coordinates unrestricted proves the claims.
\end{proof}

Thus no dimension condition of the form $(\log d)^3 a_n=o(n)$ with $a_n=o(\log n)$ suffices for the general multilinear class.
Whether the factor $(\log\log n)^2$ in (\ref{m:general}) can be removed for the full range of orders remains open.
A difference of two coordinates in the same block has an $L^p$-to-$L^2$ norm ratio of order $p_n^{1/p-1/2}$ for $p>2$.
Thus the example does not establish the same lower bound under the linear projection condition of Theorem~\ref{main:lo}.

\section{Spectral Representation of the Quadratic Gaussian Reference}\label{sec:chisq}

\begin{proposition}\label{prop:chisq}
Let $\mathbf g_1,\ldots,\mathbf g_n$ be independent $N_d(\mathbf0,\boldsymbol\Sigma)$ vectors with $\boldsymbol\Sigma\ne\mathbf0$, and let $\lambda_1,\ldots,\lambda_d\ge0$ be the eigenvalues of $\boldsymbol\Sigma$.
For the inner-product form $\cA_2(\mathbf x,\mathbf y)=\mathbf x^\top\mathbf y$, let
\[
 U_2^{\mathbf g}=\binom n2^{-1/2}\sum_{1\le i<k\le n}\mathbf g_i^\top\mathbf g_k,
 \qquad
 D_2=\sum_{j,l=1}^d\Sigma_{jl}^2=\sum_{j=1}^d\lambda_j^2,
 \qquad
 \mathbf G=n^{-1/2}\sum_{i=1}^n\mathbf g_i .
\]
Define the centered quadratic form
\[
 H_2=\frac{\mathbf G^\top\mathbf G-\tr(\boldsymbol\Sigma)}{\sqrt{2D_2}}.
\]
Then $H_2$ has the exact representation
\[
 H_2\stackrel{d}{=}\frac{\sum_{j=1}^d\lambda_j(\zeta_j^2-1)}{\sqrt{2\sum_{j=1}^d\lambda_j^2}},
\]
where $\zeta_1,\ldots,\zeta_d$ are independent standard normal variables, and uniformly over all $d\ge1$ and all nonzero covariance matrices $\boldsymbol\Sigma$,
\[
 \E\!\left\{\left(\frac{U_2^{\mathbf g}}{\sqrt{D_2}}-H_2\right)^2\right\}
 =2\!\left(1-\sqrt{1-\frac1n}\right)\le\frac2n .
\]
In particular, $U_2^{\mathbf g}/\sqrt{D_2}-H_2\xrightarrow{\PP}0$ as $n\to\infty$.
\end{proposition}
\begin{proof}
Write the spectral decomposition $\boldsymbol\Sigma=\mathbf Q\diag(\lambda_1,\ldots,\lambda_d)\mathbf Q^\top$ with $\mathbf Q$ orthogonal.
Because $\mathbf G\sim N_d(\mathbf0,\boldsymbol\Sigma)$, the rotated vector $\mathbf Q^\top\mathbf G$ has independent $N(0,\lambda_j)$ coordinates, which we may represent as $\sqrt{\lambda_j}\,\zeta_j$ for independent standard normal variables $\zeta_1,\ldots,\zeta_d$.
Hence $\mathbf G^\top\mathbf G=\sum_{j=1}^d\lambda_j\zeta_j^2$ and $\tr(\boldsymbol\Sigma)=\sum_{j=1}^d\lambda_j$, giving the stated representation of $H_2$.

Next, expanding $\mathbf G^\top\mathbf G=n^{-1}\sum_{i=1}^n\sum_{k=1}^n\mathbf g_i^\top\mathbf g_k$ into off-diagonal and diagonal parts yields
\[
 H_2
 =\frac{1}{n\sqrt{2D_2}}\sum_{i\ne k}\mathbf g_i^\top\mathbf g_k
  +\frac{1}{n\sqrt{2D_2}}\sum_{i=1}^n\bigl(\|\mathbf g_i\|_2^2-\tr(\boldsymbol\Sigma)\bigr)
 =\sqrt{\frac{n-1}{n}}\,\frac{U_2^{\mathbf g}}{\sqrt{D_2}}+R_n,
\]
where $R_n=(n\sqrt{2D_2})^{-1}\sum_{i=1}^n(\|\mathbf g_i\|_2^2-\tr(\boldsymbol\Sigma))$.
For every pair $i\ne k$ and every index $m$, at least one of $i,k$ differs from $m$, so independence and centering imply $\E\{(\mathbf g_i^\top\mathbf g_k)(\|\mathbf g_m\|_2^2-\tr(\boldsymbol\Sigma))\}=0$.
Thus $U_2^{\mathbf g}$ and $R_n$ are uncorrelated.
Moreover, $\E\{(U_2^{\mathbf g})^2\}=D_2$ and $\var(\|\mathbf g_i\|_2^2)=2\tr(\boldsymbol\Sigma^2)=2D_2$, so $\E(R_n^2)=n(2D_2)/(2n^2D_2)=1/n$.
Therefore,
\[
 \E\!\left\{\left(\frac{U_2^{\mathbf g}}{\sqrt{D_2}}-H_2\right)^2\right\}
 =\left(1-\sqrt{\frac{n-1}{n}}\right)^2+\frac1n
 =2\!\left(1-\sqrt{1-\frac1n}\right)\le\frac2n .
\]
Convergence in probability follows from Chebyshev's inequality.
\end{proof}

When all coordinates coincide with unit variance ($\boldsymbol\Sigma=\mathbf1\mathbf1^\top$), we have $\mathbf g_i=g_i\mathbf1$ with $g_i\stackrel{\mathrm{iid}}{\sim}N(0,1)$, $\overline g=n^{-1/2}\sum_{i=1}^n g_i$, and $M_0^{\mathbf g}=|\overline g|$.
Because $\mathbf g_i^\top\mathbf g_k=d\,g_ig_k$ and $\sum_{i=1}^n g_i^2-\overline g^2$ is independent of $\overline g$ with mean $n-1$,
\[
 \E\!\left(\frac{U_2^{\mathbf g}}{d}\,\Big|\,M_0^{\mathbf g}\right)
 =\frac{1}{\sqrt{2n(n-1)}}\E\!\left(n\overline g^2-\sum_{i=1}^n g_i^2\,\Big|\,|\overline g|\right)
 =\sqrt{\frac{n-1}{2n}}\bigl\{(M_0^{\mathbf g})^2-1\bigr\},
\]
confirming the finite-sample identity stated in Section~\ref{sec:theory} of the main article.

\section{Equivalent Simultaneous-Cutoff Formulation and Sorting Implementation}\label{sec:equiv}

This section formalizes the simultaneous marginal-cutoff formulation of Algorithm~\ref{alg:calib} from Section~\ref{sec:onesample} of the main article, proves that the two decision rules agree identically (including ties), and describes the $O(sB\log B)$ sorting implementation.

List the $s=|\Q|+1$ orders as $q_1<\cdots<q_{s-1}$ together with $q_s=\infty$, and index the corresponding coordinates of $\mathbf S=(S_{q_1},\ldots,S_{q_s})$ by position $l\in\{1,\ldots,s\}$ (taking absolute values whenever $q_l$ is odd and placing the maximum last). Within this section and Lemma~\ref{s:lem-level}, abbreviate $S_{q_l}$ and $S_{q_l}^{*(b)}$ by $S_l$ and $S_l^{*(b)}$ ($b=1,\ldots,B$).
For each $l\in\{1,\ldots,s\}$, sort the $B$ bootstrap values in descending order,
\[
 S_{l,[1]}^*\ge S_{l,[2]}^*\ge\cdots\ge S_{l,[B]}^*,
\]
counting ties separately.
For any grid level $u=1-j/B$ with $j\in\{0,1,\ldots,B-1\}$, the empirical $u$-quantile of coordinate $l$ across the $B$ draws is the $(j+1)$st largest bootstrap value, $c_l(j)=S_{l,[j+1]}^*$.
Write $J_B=\lfloor B\alpha\rfloor$.
Since $\alpha\in(0,1)$, we have $0\le J_B\le B-1$ and $\lceil B(1-\alpha)\rceil/B=1-J_B/B$.

\begin{suppalgbox}{Simultaneous Marginal-Cutoff Calibration}\label{alg:cutoff}
\noindent\textbf{Input:} Observed score vector $\mathbf S=(S_1,\ldots,S_s)$, $B$ conditionally independent joint bootstrap draws $\mathbf S^{*(1)},\ldots,\mathbf S^{*(B)}$ generated with shared multipliers, and nominal level $\alpha\in(0,1)$.
\begin{enumerate}
\setlength{\itemsep}{2pt}\setlength{\parskip}{0pt}
\item \emph{Marginal empirical quantiles.} For each coordinate $l\in\{1,\ldots,s\}$, sort the $B$ bootstrap values in descending order as $S_{l,[1]}^*\ge\cdots\ge S_{l,[B]}^*$, and set $c_l(j)=S_{l,[j+1]}^*$ for $j=0,1,\ldots,J_B$, where $J_B=\lfloor B\alpha\rfloor$.
\item \emph{Common quantile level.} Starting from $u=\lceil B(1-\alpha)\rceil/B$ (that is, $j=J_B$) and raising $u$ in steps of $1/B$ (decreasing $j$ toward $0$), find the smallest admissible level $\widehat u=1-\widehat j/B$, where
\begin{equation}\label{s:rule}
 \widehat j=\max\left\{0\le j\le J_B:
 \frac1B\sum_{b=1}^B\ind\bigl\{S_l^{*(b)}\le c_l(j)\ \text{for all }l=1,\ldots,s\bigr\}
 \ge 1-\alpha\right\}.
\end{equation}
\item \emph{Decision.} Reject $H_0$ if $S_l>c_l(\widehat j)$ for at least one $l\in\{1,\ldots,s\}$.
\end{enumerate}
\noindent\textbf{Output:} Common quantile level $\widehat u$, marginal cutoffs $(c_l(\widehat j))_{l=1}^s$, and test decision.
\end{suppalgbox}

Note that $j=0$ is always admissible in \eqref{s:rule}, because $c_l(0)=\max_{1\le b\le B}S_l^{*(b)}$ yields joint empirical coverage $1\ge1-\alpha$.
Hence $\widehat j$ is always well defined.

\begin{proposition}\label{prop:equiv}
For any observed vector $\mathbf S\in\R^s$, any $B\ge1$ bootstrap vectors $\mathbf S^{*(1)},\ldots,\mathbf S^{*(B)}\in\R^s$ (with arbitrary ties), and any $\alpha\in(0,1)$, Algorithm~\ref{alg:cutoff} produces the exact same rejection decision as Algorithm~\ref{alg:calib} of the main article.
Moreover, both the joint $p$-value $\widehat p_{\mathrm{joint}}$ of Algorithm~\ref{alg:calib} and the simultaneous cutoffs $(c_l(\widehat j))_{l=1}^s$ of Algorithm~\ref{alg:cutoff} can be computed in $O(sB\log B)$ operations and $O(sB)$ auxiliary storage.
\end{proposition}
\begin{proof}
For each $l\in\{1,\ldots,s\}$ and $x\in\R$, let
\[
 N_l(x)=\sum_{b=1}^B\ind\{S_l^{*(b)}\ge x\},
\]
so that $\widehat p_l(x)=N_l(x)/B$ in Algorithm~\ref{alg:calib}.
Define the integer-valued minimum tail counts
\[
 r_b=\min_{1\le l\le s}N_l\bigl(S_l^{*(b)}\bigr)\quad(b=1,\ldots,B),
 \qquad
 r_{\mathrm{obs}}=\min_{1\le l\le s}N_l(S_l),
\]
so that $P_{\min}(\mathbf S^{*(b)})=r_b/B$ and $P_{\min}(\mathbf S)=r_{\mathrm{obs}}/B$.
Because $\widehat p_{\mathrm{joint}}=B^{-1}\sum_{b=1}^B\ind\{r_b\le r_{\mathrm{obs}}\}$ is an integer multiple of $1/B$, Algorithm~\ref{alg:calib} rejects $H_0$ if and only if
\begin{equation}\label{s:alg1-rej}
 \sum_{b=1}^B\ind\{r_b\le r_{\mathrm{obs}}\}\le J_B .
\end{equation}

We first verify that for every coordinate $l\in\{1,\ldots,s\}$, every $x\in\R$, and every integer $0\le j\le B-1$,
\begin{equation}\label{s:count-cut}
 N_l(x)\le j \quad\Longleftrightarrow\quad x>c_l(j)=S_{l,[j+1]}^* .
\end{equation}
Indeed, if $x>S_{l,[j+1]}^*$, then at most the $j$ entries $S_{l,[1]}^*,\ldots,S_{l,[j]}^*$ can satisfy $S_l^{*(b)}\ge x$, so $N_l(x)\le j$.
Conversely, if $x\le S_{l,[j+1]}^*$, then all $j+1$ entries $S_{l,[1]}^*,\ldots,S_{l,[j+1]}^*$ satisfy $S_l^{*(b)}\ge S_{l,[j+1]}^*\ge x$, so $N_l(x)\ge j+1$.
Taking the minimum over $l=1,\ldots,s$ in \eqref{s:count-cut} yields, for any vector $\mathbf x=(x_1,\ldots,x_s)\in\R^s$ and any $0\le j\le B-1$,
\begin{equation}\label{s:vec-cut}
 \min_{1\le l\le s}N_l(x_l)\le j
 \quad\Longleftrightarrow\quad
 \exists\,l\in\{1,\ldots,s\}\text{ such that } x_l>c_l(j).
\end{equation}
In particular, the coverage condition in \eqref{s:rule} is equivalent to $\sum_{b=1}^B\ind\{\exists\,l:\ S_l^{*(b)}>c_l(j)\}\le J_B$, and hence by \eqref{s:vec-cut},
\begin{equation}\label{s:rule-r}
 \widehat j=\max\left\{0\le j\le J_B:\ \sum_{b=1}^B\ind\{r_b\le j\}\le J_B\right\}.
\end{equation}

Let $r_{(1)}\le r_{(2)}\le\cdots\le r_{(B)}$ be the nondecreasing order statistics of $r_1,\ldots,r_B$.
Because each draw $b$ satisfies $S_l^{*(b)}\ge S_l^{*(b)}$ for every $l$, we have $r_b\ge1$ for all $b$.
Since $0\le J_B\le B-1$, the order statistic $r_{(J_B+1)}$ is well defined and satisfies $1\le r_{(J_B+1)}\le B$.
Set $j_*=r_{(J_B+1)}-1\in\{0,1,\ldots,B-1\}$.
For any integer $k\ge0$, at most $J_B$ of the values $r_1,\ldots,r_B$ are at or below $k$ if and only if $k<r_{(J_B+1)}$.
If $k\ge r_{(J_B+1)}$, then all $J_B+1$ values $r_{(1)},\ldots,r_{(J_B+1)}$ are at or below $k$, regardless of ties.
Thus,
\begin{equation}\label{s:k-equiv}
 \sum_{b=1}^B\ind\{r_b\le k\}\le J_B
 \quad\Longleftrightarrow\quad
 k\le j_* .
\end{equation}
Setting $k=r_{\mathrm{obs}}$ in \eqref{s:alg1-rej} and \eqref{s:k-equiv}, and then applying \eqref{s:vec-cut} at $j=j_*$, shows that Algorithm~\ref{alg:calib} rejects $H_0$ if and only if $r_{\mathrm{obs}}\le j_*$, or equivalently, if and only if $S_l>c_l(j_*)$ for at least one $l\in\{1,\ldots,s\}$.
Meanwhile, combining \eqref{s:rule-r} with \eqref{s:k-equiv} yields
\[
 \widehat j=\max\{0\le j\le J_B:\ j\le j_*\}=\min\{J_B,j_*\}.
\]

It remains to verify that $c_l(\widehat j)=c_l(j_*)$ for every $l\in\{1,\ldots,s\}$.
If $j_*\le J_B$, then $\widehat j=j_*$ and the identity is immediate.
Suppose instead that $j_*>J_B$, so $\widehat j=J_B<j_*$ and therefore $c_l(J_B)=S_{l,[J_B+1]}^*\ge S_{l,[j_*+1]}^*=c_l(j_*)$.
If strict inequality $c_l(J_B)>c_l(j_*)$ held for some $l$, then all $J_B+1$ bootstrap draws corresponding to the top $J_B+1$ positions in coordinate $l$ would satisfy $S_l^{*(b)}\ge S_{l,[J_B+1]}^*>c_l(j_*)$.
By \eqref{s:vec-cut}, each such draw would satisfy $r_b\le j_*$, giving $\sum_{b=1}^B\ind\{r_b\le j_*\}\ge J_B+1$ and contradicting \eqref{s:k-equiv} at $k=j_*$.
Hence $c_l(\widehat j)=c_l(j_*)$ for every $l\in\{1,\ldots,s\}$ in all cases.
Consequently, Algorithm~\ref{alg:calib} rejects $H_0$ if and only if $S_l>c_l(\widehat j)$ for some $l$, proving exact equivalence with Algorithm~\ref{alg:cutoff}.

For the complexity bound, sort each of the $s$ columns $(S_l^{*(b)})_{b=1}^B$ in descending order while retaining draw indices, taking $O(sB\log B)$ operations in total.
Within each sorted column $l$, a single linear pass assigns every entry its tail count $N_l(S_l^{*(b)})$ (assigning all entries in a tied block the last index of that block), and one binary search (or linear scan) yields $N_l(S_l)$, in $O(sB)$ time altogether.
Taking coordinatewise minima gives $r_1,\ldots,r_B$ and $r_{\mathrm{obs}}$ in $O(sB)$ operations, from which $\widehat p_{\mathrm{joint}}$ follows in $O(B)$ time.
Sorting $(r_b)_{b=1}^B$ in $O(B\log B)$ time (or using linear-time selection) yields $r_{(J_B+1)}$, $\widehat j=\min\{J_B,r_{(J_B+1)}-1\}$, and the simultaneous cutoffs $c_l(\widehat j)=S_{l,[\widehat j+1]}^*$.
The overall cost is $O(sB\log B)$ operations using $O(sB)$ auxiliary storage.
\end{proof}

\section{Failure of Full-Sample Standardization in One Sample}\label{sec:onefail}

This section provides a self-contained one-sample counterpart to Proposition~\ref{main:fail}(c) of the main article, showing that plugging in the full-sample second moment about the null mean can drive the null rejection probability to one even with independent, bounded features and uniformly consistent variance estimates.

\begin{proposition}\label{prop:onefail}
In the one-sample case of Section~\ref{sec:lo-one} with $\boldsymbol\mu_0=\mathbf0$, let $X_{ij}$ for $1\le i\le n$ and $1\le j\le d$ be independent across both $i$ and $j$, with
\[
 \PP(X_{ij}=\sqrt2)=\frac13,
 \qquad
 \PP\!\left(X_{ij}=-\frac{1}{\sqrt2}\right)=\frac23,
\]
so that $H_0:\boldsymbol\mu=\mathbf0$ holds with $\E X_{ij}=0$ and $\var(X_{ij})=1$.
Let $V_j=n^{-1}\sum_{i=1}^n X_{ij}^2$, and define the full-sample standardized quadratic score and its multiplier bootstrap counterpart using iid Rademacher or standard normal multipliers $\xi_1,\ldots,\xi_n$ by
\[
 T_{2,\mathrm{F}}=\binom n2^{-1/2}\sum_{1\le i<l\le n}\sum_{j=1}^d\frac{X_{ij}X_{lj}}{V_j},
 \qquad
 T_{2,\mathrm{F}}^*=\binom n2^{-1/2}\sum_{1\le i<l\le n}\sum_{j=1}^d\frac{\xi_i\xi_l X_{ij}X_{lj}}{V_j}.
\]
Suppose $d/n^2\to\infty$ with $\log d=o(n)$, fix a nominal level $\alpha\in(0,1)$ and a finite order set $\Q$ containing $2$, and let $B\to\infty$.
Then $\max_{1\le j\le d}|V_j-1|\xrightarrow{\PP}0$, yet any joint test in Algorithm~\ref{alg:calib} that uses $T_{2,\mathrm{F}}$ and $T_{2,\mathrm{F}}^*$ at order two rejects $H_0$ with probability tending to $1$.
By contrast, under the same distribution with $\{\log(2dn)\}^3\log n\,(\log\log n)^2=o(n)$, the leave-out standardized test of Section~\ref{sec:lo-one} rejects with probability $\alpha+o(1)$.
\end{proposition}
\begin{proof}
Direct calculation gives $\E X_{ij}=0$, $\E X_{ij}^2=1$, and third moment $\mu_3=\E X_{ij}^3=1/\sqrt2$.
Moreover, $X_{ij}^2\in\{1/2,2\}$ almost surely, so $1/2\le V_j\le 2$ deterministically for every $j$.
By Hoeffding's inequality and a union bound over $j=1,\ldots,d$, $\max_{1\le j\le d}|V_j-1|=O_{\PP}(\sqrt{\log d/n})\xrightarrow{\PP}0$ because $\log d=o(n)$.

Fix a single feature $j$, suppress the index $j$, and set
\[
 A=\binom n2^{-1/2}\sum_{1\le i<l\le n}X_iX_l,
 \qquad
 H=V-1=\frac1n\sum_{i=1}^n(X_i^2-1).
\]
Then $\E A=0$ and $\E A^2=1$.
For any $1\le i<l\le n$ and any $1\le m\le n$, at least one of $i,l$ differs from $m$, so independence and $\E X_i=0$ yield $\E\{X_iX_l(X_m^2-1)\}=0$.
Summing over all indices gives $\E(AH)=0$.
Similarly, in the expansion
\[
 \E(AH^2)=\binom n2^{-1/2}\frac{1}{n^2}
 \sum_{1\le i<l\le n}\sum_{m_1=1}^n\sum_{m_2=1}^n
 \E\bigl\{X_iX_l(X_{m_1}^2-1)(X_{m_2}^2-1)\bigr\},
\]
a summand can be nonzero only when $\{m_1,m_2\}=\{i,l\}$, which occurs for two ordered pairs $(m_1,m_2)$ per unordered pair $i<l$.
Each such term contributes $[\E\{X_1(X_1^2-1)\}]^2=\mu_3^2=1/2$, so
\[
 \E(AH^2)=\binom n2^{-1/2}\frac{1}{n^2}\binom n2\cdot 2\mu_3^2
 =\frac{\sqrt{n(n-1)/2}}{n^2}
 =\frac{1}{\sqrt2\,n}+O(n^{-2}).
\]
Using the identity $1/V=1-H+H^2-H^3/V$ together with $V\ge1/2$, Cauchy--Schwarz gives
\[
 \left|\E\!\left(\frac{AH^3}{V}\right)\right|
 \le 2(\E A^2)^{1/2}(\E H^6)^{1/2}=O(n^{-3/2}),
\]
because $H$ is the average of $n$ iid bounded mean-zero variables and hence $\E H^6=O(n^{-3})$.
Combining these terms yields
\[
 \E\!\left(\frac{A}{V}\right)=\frac{1}{\sqrt2\,n}+O(n^{-3/2}).
\]
Since $T_{2,\mathrm{F}}=\sum_{j=1}^d A_j/V_j$ is a sum of $d$ iid variables with $\var(A_j/V_j)\le\E(A_j^2/V_j^2)\le4\E A_j^2=4$, Chebyshev's inequality gives
\[
 \frac{T_{2,\mathrm{F}}}{d/n}
 =\frac{n}{d}\sum_{j=1}^d\frac{A_j}{V_j}
 =\frac{1}{\sqrt2}+O_{\PP}\!\left(\frac{n}{\sqrt d}+n^{-1/2}\right)
 \xrightarrow{\PP}\frac{1}{\sqrt2}
\]
as $d/n^2\to\infty$.

Turning to the bootstrap score $T_{2,\mathrm{F}}^*$, conditional on the data the multiplier products $\xi_i\xi_l$ for $1\le i<l\le n$ are pairwise uncorrelated with mean zero and variance one under either multiplier law.
Averaging over both the multipliers and the data gives
\[
 \E\!\left\{(T_{2,\mathrm{F}}^*)^2\right\}
 =\binom n2^{-1}\sum_{1\le i<l\le n}\E\!\left\{\left(\sum_{j=1}^d\frac{X_{ij}X_{lj}}{V_j}\right)^2\right\}
 =d\,\E(Z_1^2)+d(d-1)(\E Z_1)^2,
\]
where $Z_j=X_{1j}X_{2j}/V_j$ are iid across $j=1,\ldots,d$.
Because $|Z_1|\le 2/(1/2)=4$, we have $\E(Z_1^2)\le16$.
By exchangeability across observation pairs,
\[
 \E Z_1=\binom n2^{-1/2}\E\!\left(\frac{A_1}{V_1}\right)
 =\frac{1}{n^2}+O(n^{-5/2}),
\]
and hence
\[
 \E\!\left\{(T_{2,\mathrm{F}}^*)^2\right\}=O\!\left(d+\frac{d^2}{n^4}\right).
\]

Applying the general counting bound \eqref{s:pow-count} from Section~\ref{s:level} to the quadratic score with $x=d/(4n)$ yields, for fixed $s=|\Q|+1$ and $\alpha\in(0,1)$,
\[
 \PP(\text{no rejection})
 \le\PP(T_{2,\mathrm{F}}\le x)+\frac{s}{\alpha x^2}\E\bigl\{(T_{2,\mathrm{F}}^*)^2\bigr\}
 =o(1)+O(n^2/d+n^{-2})=o(1),
\]
since $T_{2,\mathrm{F}}/(d/n)\xrightarrow{\PP}1/\sqrt2>1/4$, so the joint test rejects $H_0$ with probability tending to $1$.
Finally, because the entries $X_{ij}$ are independent, mean-zero, and bounded with unit variance, the vector $\mathbf X_1$ satisfies Assumptions~\ref{ass:tail} and~\ref{ass:kappa} together with the linear projection condition (\ref{ass:errors}) at $p=4$.
Theorem~\ref{main:lo}(a) of the main article therefore guarantees that the leave-out standardized test rejects with probability $\alpha+o(1)$.
\end{proof}

\section{Computational Recursions and Operation Counts}\label{sec:comp-details}

This section presents the elementary symmetric recursions, the scale-normalized one-sample quadrature rule with zero-denominator handling, the two-sample generating-polynomial recursions underlying the operation counts in Table~\ref{tab:comp} of Section~\ref{sec:comp} of the main article, and truncation and quadrature accuracy bounds.
The $O(sB\log B)$ cost of the calibration step in Algorithm~\ref{alg:calib} is established separately in Proposition~\ref{prop:equiv} of Section~\ref{sec:equiv}.

\subsection{One-Sample Elementary Symmetric Recursion and Gamma Quadrature}\label{s:comp-quad}

Fix a feature $j$ in the one-sample setting and write $x_i=\widetilde X_{ij}$ for $i=1,\ldots,n$.
For raw scores, the sum of products over all $q$-subsets is the elementary symmetric polynomial $e_q(x)$, the coefficient of $z^q$ in $\prod_{i=1}^n(1+zx_i)$.
Initializing $e_0=1$ and $e_1=\cdots=e_Q=0$ and iterating the descending update
\[
 e_a\ \leftarrow\ e_a+x_i e_{a-1},
 \qquad a=\min(i,Q),\ldots,1,
\]
for $i=1,\ldots,n$ evaluates all raw orders up to $Q$ in a single pass of $O(nQ)$ operations per feature, because working downwards keeps $x_i$ from entering any product twice.
Replacing $x_i$ by $\xi_i x_i$ evaluates one raw bootstrap draw at the same $O(dnQ)$ total cost across all $d$ features.

For leave-out standardized scores, let $r_j=\sum_{i=1}^n\ind\{x_i\ne0\}$ denote the number of nonzero entries for feature $j$.
For any subset $I\subseteq\{1,\ldots,n\}$ of size $q$, the retained variance $V_{I,j}=(n-q)^{-1}\sum_{i\notin I}x_i^2$ vanishes if and only if $I$ contains every nonzero entry of feature $j$.
Consequently, when $q\ge r_j$, every $q$-subset either contains a zero entry, making $\prod_{i\in I}x_i=0$, or contains every nonzero entry, making $V_{I,j}=0$.
Under the zero-denominator convention of Section~\ref{sec:lo-one}, feature $j$ therefore contributes identically zero to both $T_q$ and $T_q^*$ whenever $q\ge r_j$.

When $q<r_j$, every subset $I$ of size $q$ has $V_{I,j}>0$, and in particular $nV_j=\sum_{i=1}^n x_i^2>0$.
Defining the normalized observations $u_i=x_i/\sqrt{nV_j}$, we have $\sum_{i=1}^n u_i^2=1$ and
\[
 V_{I,j}=\frac{nV_j}{n-q}\!\left(1-\sum_{i\in I}u_i^2\right),
 \qquad
 \frac{\prod_{i\in I}(\xi_i x_i)}{V_{I,j}^{q/2}}
 =(n-q)^{q/2}\,\frac{\prod_{i\in I}(\xi_i u_i)}{(1-\sum_{i\in I}u_i^2)^{q/2}}.
\]
Because $1-\sum_{i\in I}u_i^2>0$, the Gamma identity $a^{-q/2}=\Gamma(q/2)^{-1}\int_0^\infty t^{q/2-1}e^{-ta}\,dt$ applies with $a=1-\sum_{i\in I}u_i^2$, yielding
\[
 \sum_{|I|=q}\frac{\prod_{i\in I}(\xi_i x_i)}{V_{I,j}^{q/2}}
 =\frac{(n-q)^{q/2}}{\Gamma(q/2)}
  \int_0^\infty e^{-t}t^{q/2-1}\,
  e_q\Bigl(\bigl(\xi_i u_i e^{tu_i^2}\bigr)_{i=1}^n\Bigr)\,dt,
\]
where $\xi_i=1$ for all $i$ recovers the observed score and $e_q$ is the degree-$q$ elementary symmetric polynomial.
Replacing the integral by a quadrature rule on $L_g$ nodes $t_1,\ldots,t_{L_g}>0$ that are shared across all orders $q\in\Q$, with order-specific weights, requires one descending elementary symmetric pass of $O(nQ)$ operations at each node for each feature.
Summing across $d$ features and $L_g$ nodes evaluates all orders up to $Q$ in $O(L_gdnQ)$ operations for the observed scores and per bootstrap draw.

\subsection{Two-Sample Raw Observed and Cross-Sample Bootstrap Recursions}

Fix a feature $j$ in the two-sample setting and write $x_i=X_{ij}$ for $1\le i\le n_1$ and $y_k=Y_{kj}$ for $1\le k\le n_2$, with $n_+=n_1+n_2$.

\paragraph{Observed scores.}
Expanding $\prod_{r=1}^q(x_{i_r}-y_{k_r})$ over all $2^q$ choices of whether position $r$ takes $x_{i_r}$ or $-y_{k_r}$ yields, for each subset of $a$ positions taking $x$ and $q-a$ positions taking $-y$,
\[
 \sum_{I,J}\prod_{r=1}^q(x_{i_r}-y_{k_r})
 =\sum_{a=0}^q(-1)^{q-a}\binom qa
  \bigl\{a!\,(n_1-a)_{q-a}\,e_a(x)\bigr\}
  \bigl\{(q-a)!\,(n_2-q+a)_a\,e_{q-a}(y)\bigr\}.
\]
Indeed, fixing which $a$ positions receive $x$ values, choosing the ordered distinct $a$-tuple of $x$ indices gives $a!\,e_a(x)$, and filling the remaining $q-a$ unused first-sample indices gives $(n_1-a)_{q-a}$ choices, with the analogous count in the second sample.
Dividing by $(n_1)_q(n_2)_q$ and using $a!(n_1-a)_{q-a}/(n_1)_q=\binom{n_1}{a}^{-1}$ gives the exact two-sample raw identity
\[
 \frac{1}{(n_1)_q(n_2)_q}\sum_{I,J}\prod_{r=1}^q(x_{i_r}-y_{k_r})
 =\sum_{a=0}^q(-1)^{q-a}\binom qa
  \frac{e_a(x)}{\binom{n_1}{a}}\frac{e_{q-a}(y)}{\binom{n_2}{q-a}},
\]
with $e_0(x)=e_0(y)=1$.
Computing $e_a(x)$ and $e_a(y)$ for $a\le Q$ takes $O(n_+Q)$ operations per feature, and combining the $q+1$ terms across $q=1,\ldots,Q$ takes $O(Q^2)$ operations, for a total cost of $O(d(n_+Q+Q^2))$.

\paragraph{Cross-sample bootstrap draws.}
For each $i=1,\ldots,n_1$ and $k=1,\ldots,n_2$, define the four-dimensional vectors
\[
 \mathbf a_i=(\xi_i^X x_i,-\xi_i^X,x_i,1)^\top,
 \qquad
 \mathbf b_k=(1,y_k,\xi_k^Y,-\xi_k^Y y_k)^\top,
\]
so that $\mathbf a_i^\top\mathbf b_k=(\xi_i^X+\xi_k^Y)(x_i-y_k)$.
For a four-dimensional multi-index $\mathbf h=(h_1,h_2,h_3,h_4)$ with nonnegative integer entries and $|\mathbf h|=h_1+h_2+h_3+h_4$, let $C_X(\mathbf h)$ denote the coefficient of $\mathbf z^{\mathbf h}=z_1^{h_1}z_2^{h_2}z_3^{h_3}z_4^{h_4}$ in $\prod_{i=1}^{n_1}(1+\mathbf z^\top\mathbf a_i)$, and let $C_Y(\mathbf h)$ denote the coefficient of $\mathbf z^{\mathbf h}$ in $\prod_{k=1}^{n_2}(1+\mathbf z^\top\mathbf b_k)$.
Expanding $\prod_{r=1}^q(\mathbf a_{i_r}^\top\mathbf b_{k_r})=\sum_{m_1,\ldots,m_q=1}^4\prod_{r=1}^q a_{i_r,m_r}b_{k_r,m_r}$ and grouping label sequences $(m_1,\ldots,m_q)$ by their count vector $\mathbf h$ gives
\begin{equation}\label{s:cross-rec}
 \sum_{I,J}\prod_{r=1}^q\bigl\{(\xi_{i_r}^X+\xi_{k_r}^Y)(x_{i_r}-y_{k_r})\bigr\}
 =q!\sum_{|\mathbf h|=q}\left(\prod_{m=1}^4 h_m!\right)C_X(\mathbf h)C_Y(\mathbf h).
\end{equation}
Here there are $q!/\prod_{m=1}^4 h_m!$ label sequences with counts $\mathbf h$, and for each fixed sequence the sum over ordered $q$-tuples $I$ yields $(\prod_{m=1}^4 h_m!)C_X(\mathbf h)$, while the sum over ordered $q$-tuples $J$ yields $(\prod_{m=1}^4 h_m!)C_Y(\mathbf h)$.

Because the fourth entry of $\mathbf a_i$ equals $1$ for every $i$, any choice of disjoint index subsets of sizes $(h_1,h_2,h_3)$ leaves $n_1-(h_1+h_2+h_3)$ remaining observations from which to choose $h_4$ indices, each contributing a factor of $1$.
Hence
\[
 C_X(h_1,h_2,h_3,h_4)
 =\binom{n_1-h_1-h_2-h_3}{h_4}\widetilde C_X(h_1,h_2,h_3),
\]
where $\widetilde C_X(h_1,h_2,h_3)$ is the coefficient of $z_1^{h_1}z_2^{h_2}z_3^{h_3}$ in $\prod_{i=1}^{n_1}(1+z_1\xi_i^X x_i-z_2\xi_i^X+z_3 x_i)$.
Symmetrically, the constant first entry of $\mathbf b_k$ gives
\[
 C_Y(h_1,h_2,h_3,h_4)
 =\binom{n_2-h_2-h_3-h_4}{h_1}\widetilde C_Y(h_2,h_3,h_4),
\]
where $\widetilde C_Y(h_2,h_3,h_4)$ is extracted from $\prod_{k=1}^{n_2}(1+z_2 y_k+z_3\xi_k^Y-z_4\xi_k^Y y_k)$.
Updating each three-variable generating polynomial truncated to total degree at most $Q$ maintains $\binom{Q+3}{3}=O(Q^3)$ coefficients per observation, and combining \eqref{s:cross-rec} across all $q\le Q$ requires $O(Q^4)$ additions per feature.
Since $Q\le n_m\le n_+$, the total cost across all $d$ features is $O(dn_+Q^3)$ operations per bootstrap draw.

\subsection{Two-Sample Leave-Out Taylor Series Recursion}\label{s:comp-taylor}

Continue with a fixed feature $j$ having $V_j>0$.
Let $w_i^X=x_i-\overline x$ for $1\le i\le n_1$ and $\widehat\sigma_X^2=\widehat\sigma_{X,j}^2(\varnothing)=(n_1-1)^{-1}\sum_{i=1}^{n_1}(w_i^X)^2$.
For any deletion set $I\subseteq\{1,\ldots,n_1\}$ of size $q$ with $u_1=n_1-q\ge2$, define the deleted sum and deleted excess sum of squares
\[
 U_X(I)=\sum_{i\in I}w_i^X,
 \qquad
 H_X(I)=\sum_{i\in I}\bigl\{(w_i^X)^2-\widehat\sigma_X^2\bigr\}.
\]
Because $\sum_{i\notin I}w_i^X=-U_X(I)$, the retained mean satisfies $\overline x_{-I}-\overline x=-U_X(I)/u_1$, and therefore
\begin{align*}
 (u_1-1)\widehat\sigma_{X,j}^2(I)
 &=\sum_{i\notin I}(x_i-\overline x_{-I})^2
  =\sum_{i\notin I}(w_i^X)^2-\frac{U_X(I)^2}{u_1}\\
 &=(n_1-1)\widehat\sigma_X^2-\sum_{i\in I}(w_i^X)^2-\frac{U_X(I)^2}{u_1}
  =(u_1-1)\widehat\sigma_X^2-H_X(I)-\frac{U_X(I)^2}{u_1}.
\end{align*}
Dividing by $u_1-1$ yields the exact increment
\[
 \widehat\sigma_{X,j}^2(I)-\widehat\sigma_X^2
 =-\frac{H_X(I)+U_X(I)^2/u_1}{u_1-1},
\]
with the analogous identity in the second sample defining $U_Y(J)$, $H_Y(J)$, and $u_2=n_2-q$.
Consequently, the relative variance change $\delta=\{V_j(I,J)-V_j\}/V_j$ decomposes additively as $\delta=\delta_X(I)+\delta_Y(J)$, where
\[
 \delta_X(I)=-\frac{n_e}{n_1V_j}\,\frac{H_X(I)+U_X(I)^2/u_1}{u_1-1},
 \qquad
 \delta_Y(J)=-\frac{n_e}{n_2V_j}\,\frac{H_Y(J)+U_Y(J)^2/u_2}{u_2-1}.
\]
Substituting the degree-$L_t$ Taylor series
\[
 V_j(I,J)^{-q/2}\ \approx\
 V_j^{-q/2}\sum_{l=0}^{L_t}\binom{-q/2}{l}\delta^l
\]
and expanding $\delta^l=\sum_{m=0}^l\binom lm\delta_X(I)^m\delta_Y(J)^{l-m}$ therefore separates the two samples into weighted sums of monomials $U_X(I)^a H_X(I)^c$ and $U_Y(J)^a H_Y(J)^c$ with $a+2c\le 2L_t$.

To accumulate all required monomials in a single pass through each sample, augment the generating polynomials of \eqref{s:cross-rec} with two formal variables $(t,y)$:
\[
 \mathcal P_X(\mathbf z,t,y)
 =\prod_{i=1}^{n_1}\Bigl[1+(\mathbf z^\top\mathbf a_i)
   \exp\bigl\{t w_i^X+y\bigl((w_i^X)^2-\widehat\sigma_X^2\bigr)\bigr\}\Bigr],
\]
truncated to $|\mathbf h|\le Q$ and $a+2c\le 2L_t$, and define $\mathcal P_Y(\mathbf z,t,y)$ analogously with $\mathbf b_k$, $w_k^Y$, and $\widehat\sigma_Y^2$.
Setting $\xi_i^X=1$ and $\xi_k^Y=0$ recovers the observed leave-out scores, because $(\xi_i^X+\xi_k^Y)(x_i-y_k)=x_i-y_k$.
When a subset $I$ of size $q$ is selected from $\mathcal P_X$, multiplying its exponential factors produces $\exp\{tU_X(I)+yH_X(I)\}$, so multiplying the coefficient of $\mathbf z^{\mathbf h}t^ay^c$ by $a!c!$ inserts $U_X(I)^a H_X(I)^c$ directly into the label-count sum $C_X(\mathbf h)$.
Converting these moments to powers $\delta_X^m$ ($0\le m\le L_t$) for each $\mathbf h$ with $|\mathbf h|=q$ and combining them with the second-sample powers $\delta_Y^{l-m}$ via \eqref{s:cross-rec} and the binomial expansion of $\delta^l$ yields the degree-$L_t$ Taylor approximation for all orders $q=1,\ldots,Q$ simultaneously.

For the arithmetic complexity, the truncated polynomial $\mathcal P_X$ stores $O(Q^4)$ multi-indices $\mathbf h$ and $O(L_t^2)$ pairs $(a,c)$ satisfying $a+2c\le 2L_t$, giving $O(Q^4L_t^2)$ working memory per feature.
Because $\exp\{t w_i^X+y((w_i^X)^2-\widehat\sigma_X^2)\}=\exp(t w_i^X)\exp\{y((w_i^X)^2-\widehat\sigma_X^2)\}$ factors across $t$ and $y$, incorporating one observation updates each multi-index via two successive univariate convolutions in $t$ and $y$, costing $O(L_t^3)$ operations per multi-index and hence $O(Q^4L_t^3)$ operations per observation.
The post-pass moment conversion and binomial combination fit within the same bound, yielding $O(dn_+Q^4L_t^3)$ operations across all $d$ features for the observed scores or one bootstrap draw.

\subsection{Truncation and Quadrature Accuracy Bounds}\label{s:comp-acc}

Theorem~\ref{main:lo} of the main article applies to the exact leave-out statistics (\ref{m:one})--(\ref{m:boot}).
Outside the high-probability scaling event $\mathcal E_{\mathrm{sc}}$ of Section~\ref{s:scales}, individual deletion sets can produce $|\delta|\ge1$, where the Taylor series around $V_j$ is not guaranteed to converge absolutely (and diverges whenever $|\delta|>1$).
In particular, the exact statistic assigns zero weight to any pair $(I,J)$ with $V_j(I,J)=0$ by the convention of Section~\ref{sec:lo-one}, whereas the truncated polynomial below assigns zero weight when $V_j=0$ and evaluates the degree-$L_t$ polynomial whenever $V_j>0$, even if a particular subset has $V_j(I,J)=0$ and hence $\delta=-1$.
On $\mathcal E_{\mathrm{sc}}$, all $V_j$ and $V_j(I,J)$ are strictly positive and uniformly bounded away from zero.
In the accompanying GPU implementation, the two-sample Taylor kernel assumes strictly positive full-sample contrast variances $V_j>0$ for every feature (and stops otherwise), while the one-sample leave-out kernel targets $Q\le6$ with Rademacher multipliers.
The following proposition and corollary give sufficient growing parameters $L_t$ and $L_g$ under which the two-sample Taylor recursion and one-sample Gamma quadrature preserve Theorem~\ref{main:lo} in exact arithmetic.

\begin{proposition}\label{prop:trunc-acc}
Under the assumptions of Theorem~\ref{main:lo}(b) of the main article, with no additional restriction on the sample-size ratio $n_1/n_2$, set
\[
 L_t=\left\lceil\frac{4\{\log(2d)+Q\log n_+\}}{\log n_m}\right\rceil.
\]
For each feature with $V_j>0$, replace $V_j(I,J)^{-q/2}$ in the finite-order scores (\ref{m:two}) and their cross-sample bootstrap (\ref{m:boot}) by the degree-$L_t$ Taylor polynomial $V_j^{-q/2}\sum_{l=0}^{L_t}\binom{-q/2}{l}\delta^l$, assign zero weight whenever $V_j=0$, and retain the original Welch maximum $M$ and its bootstrap $M^*$.
Then, in exact arithmetic, both the null approximation and level assertion of Theorem~\ref{main:lo}(b) and its power consistency conclusion under (\ref{m:lo-snr}) continue to hold, at an arithmetic cost of $O(dn_+Q^4L_t^3)$ operations and $O(Q^4L_t^2)$ working memory per feature for the observed scores or one bootstrap draw.
\end{proposition}
\begin{proof}
Let $N=n_m$, $\ell=\log(2dN)$, and $\ell_+=\log(2dn_+)$.
Consider the scaling event $\mathcal E_{\mathrm{sc}}$ of Section~\ref{s:scales}, extended to include $\max_{i,k}(|\xi_i^X|+|\xi_k^Y|)\le C\sqrt{\log n_+}$ for Gaussian multipliers so that the complement still has unconditional probability $O(N^{-6})$.
On this event, comparing $V_j(I,J)$ to the full empirical variance $V_j$ cancels the sampling error of $V_j$.
Using the groupwise deletion bound $CQ\ell_g/n_g$ and $\ell_g/n_g\le\ell/N$ from Section~\ref{s:scales} gives $\max_{I,J,j}|\delta|\le CQ\ell/N=o(N^{-2/3}\log N)$ without restricting $n_1/n_2$.
Since $\bigl|\binom{-q/2}{l}\bigr|\le 2^{l+\lceil q/2\rceil}$ and $L_t\ge 4Q$, the omitted Taylor remainder $\sum_{l>L_t}\binom{-q/2}{l}\delta^l$ is bounded uniformly in magnitude by $N^{-5L_t/8}\le (2d)^{-5/2}n_+^{-5Q/2}$ for all large $N$.

On $\mathcal E_{\mathrm{sc}}$, the sub-Gaussian tail assumption in each group and $\min_j\sigma_j\ge c_0$ imply that every centered error divided by $\sigma_j$ in group $g$ is at most $C\sqrt{\ell_g}\le C\sqrt{\ell_+}$, while $\min_j V_j/\sigma_j^2\ge1/2$ and $n_e\le N\le n_+$.
Thus every standardized difference multiplied by $\sqrt{n_e}$ and its multiplier is bounded by
\[
 C\sqrt{N\ell_+\log n_+}
 \le C\sqrt{n_+\ell_+\log n_+}
 =o(n_+^{5/6})
 \le n_+^{5/6}
\]
eventually, because $\log d=o(N^{1/3})=o(n_+^{1/3})$ and $\log n_+=o(n_+^{1/3})$ hold automatically for every sample-size ratio.
Absorbing $\sqrt{n_e}$ into each factor leaves deterministic coefficient $1/\sqrt{q!}\le1$, while Assumption~\ref{ass:kappa} gives $D_q\ge d/C_0$ for every $q\in\Q$.
Summing over $d$ features and dividing by $\sqrt{D_q}$, the maximum normalized truncation error across all $q\in\Q$ for either the observed score or a single bootstrap draw is at most
\[
 C\sqrt{d}\,n_+^{5Q/6}(2d)^{-5/2}n_+^{-5Q/2}
 \le Cd^{-2}n_+^{-5Q/3}
 =o(N^{-1})
 =o(h),
\]
where $h$ is the finite-order smoothing width of Section~\ref{s:smooth}.
Bracketing each finite coordinate by $o(h)$ on $\mathcal E_{\mathrm{sc}}$ preserves both the joint rectangle comparison (\ref{m:box}) and the summable marginal bound \eqref{s:marg}.
For the conditional bootstrap law, Markov's inequality applied to the unconditional exception probability $O(N^{-6})$ shows that the conditional exception probability is at most $N^{-3}=o(L^{-2})$ on an event of probability $1-O(N^{-3})$.
Hence Theorem~\ref{main:lo}(b) under $H_0$ and its asymptotic level by Lemma~\ref{s:lem-level} remain valid.

Under location shifts satisfying (\ref{m:lo-snr}), Case~1 ($t\ge4\sqrt\ell$) of Section~\ref{s:lo-power} uses only the unchanged maximum $(M,M^*)$.
In Case~2 ($t<4\sqrt\ell$), deleted variances are translation invariant and every standardized difference multiplied by $\sqrt{n_e}$ changes by at most $C\sqrt\ell$, so the $n_+^{5/6}$ single-factor bound and the $o(N^{-1})$ normalized error bound remain valid on the high-probability event, preserving the consistency argument at $x=|m_q|/2$.
The operation and memory bounds follow directly from Section~\ref{s:comp-taylor}.
\end{proof}

\begin{corollary}\label{cor:quad-acc}
Under the assumptions of Theorem~\ref{main:lo}(a) of the main article, set
\[
 T=16\bigl\{\log(2d)+(Q+1)\log n\bigr\},
 \qquad
 m=\lceil 8T\rceil,
 \qquad
 L_g=m+\lceil Q/2\rceil.
\]
For each feature with $q<r_j$, substitute $t=z^2$ in the scale-normalized Gamma integral of Section~\ref{s:comp-quad}, truncate the integral to $z\in[0,\sqrt T]$, and evaluate the resulting integral using the $L_g$-point Gauss--Legendre quadrature rule on $[0,\sqrt T]$ shared across all $q\in\Q$, keeping the zero-denominator convention for $q\ge r_j$ and retaining the original maximum $(M,M^*)$.
Then, in exact arithmetic, both the null approximation and level assertion of Theorem~\ref{main:lo}(a) and its consistency conclusion under (\ref{m:lo-snr}) continue to hold, at an arithmetic cost of $O(L_gdnQ)$ operations for the observed scores or one bootstrap draw.
\end{corollary}
\begin{proof}
Work under $H_0$ or under location shifts with $t=\mx{\boldsymbol\theta}<4\sqrt\ell$, and extend the high-probability scaling event $\mathcal E_{\mathrm{sc}}$ of Section~\ref{s:scales} to include $\max_i|\xi_i|\le C\sqrt{\log n}$ for Gaussian multipliers, still with complement probability $O(n^{-6})$.
On this event, every normalized entry satisfies $u_i^2\le C\ell/n$, so every retained variance fraction $a=1-\sum_{i\in I}u_i^2$ lies in $[1/2,1]$ for large $n$ and $q<r_j$ holds automatically.
For the normalized kernel $a^{-q/2}=\Gamma(q/2)^{-1}\int_0^\infty t^{q/2-1}e^{-at}\,dt$, because $a\ge1/2$ implies $e^{-at}\le e^{-T/4}e^{-t/4}$ for $t>T$, the truncation tail over $t>T$ is at most $2^q e^{-T/4}$.
On $z\in[0,\sqrt T]$, replacing $e^{-az^2}$ by its degree-$(m-1)$ Taylor polynomial in $z^2$ incurs uniform error at most $T^m/m!\le(e/8)^m$.
After multiplying by $2z^{q-1}/\Gamma(q/2)$, the polynomial part has degree at most $2(m-1)+Q-1\le 2L_g-1$ and is integrated identically by the $L_g$-point Gauss--Legendre rule on $[0,\sqrt T]$.
By positivity of the Gauss--Legendre weights and exactness of the quadrature rule on $2z^{q-1}$ over $[0,\sqrt T]$ (whose integral is $2T^{q/2}/q$), the combined integral-and-quadrature remainder on $[0,\sqrt T]$ is at most $4T^{q/2}(e/8)^m/\{q\Gamma(q/2)\}$.
With $T=16\{\log(2d)+(Q+1)\log n\}$ and $m=\lceil 8T\rceil$, summing the tail and quadrature errors bounds the uniform kernel error $\epsilon_n=\max_{|I|=q,j}\bigl|\widehat w_{I,j}-a_{I,j}^{-q/2}\bigr|$ by $o(d^{-2}n^{-Q})$ across all $q\in\Q$.

For either the observed score (with $\xi_i=1$) or one bootstrap draw, Cauchy--Schwarz over $|I|=q$, the elementary bound $\sum_{|I|=q}\prod_{i\in I}u_i^2\le(\sum_{i=1}^n u_i^2)^q/q!=1/q!$, and $D_q\ge d/C_0$ from Assumption~\ref{ass:kappa} yield on $\mathcal E_{\mathrm{sc}}$
\[
 \frac{|\widehat T_q-T_q|}{\sqrt{D_q}}
 \le\frac{d}{\sqrt{D_q}}\,\epsilon_n\,\frac{(n-q)^{q/2}}{\sqrt{\binom nq}}
    \left(\max_{1\le i\le n}|\xi_i|\right)^q\left(\frac{\binom nq}{q!}\right)^{1/2}
 \le C\sqrt{d}\,\epsilon_n\,\frac{(Cn\log n)^{q/2}}{\sqrt{q!}}
 =o(h),
\]
uniformly over $q\in\Q$, and identically for $\widehat T_q^*-T_q^*$.
Under $H_0$, bracketing by $o(h)$ and applying Markov's inequality to the unconditional exception probability $O(n^{-6})$ preserve (\ref{m:box}), \eqref{s:marg}, and asymptotic level by Lemma~\ref{s:lem-level}.
Under (\ref{m:lo-snr}), Case~1 ($t\ge4\sqrt\ell$) uses only the unchanged maximum $(M,M^*)$, while Case~2 ($t<4\sqrt\ell$) retains $a\in[1/2,1]$ on $\mathcal E_{\mathrm{sc}}$ and completes consistency at $x=|m_q|/2$.
\end{proof}

In finite-sample practice, the theoretical rules in Proposition~\ref{prop:trunc-acc} and Corollary~\ref{cor:quad-acc} are conservative worst-case bounds, and Corollary~\ref{cor:quad-acc} analyzes the direct growing Gauss--Legendre rule on $[0,\sqrt T]$ rather than a fixed rational-map grid.
Our GPU code implements fixed practical configurations ($L_t\le5$ in two samples, and a feature-adaptive rational map of Gauss--Legendre nodes with $(L_g,T)=(24,22)$ or $(40,38)$ in one sample).
Section~\ref{sec:supp-sim} compares selected approximation settings in double precision and reports the resulting changes in joint $p$-values and decisions; these checks do not bound the error relative to exact leave-out evaluation or assess the mixed-precision simulation kernels.

\section{Proof of Theorem~\texorpdfstring{\ref{main:joint}}{1}}\label{sec:proof-thm1}

We prove the one-sample joint Gaussian and multiplier bootstrap approximation in Theorem~\ref{main:joint} together with the weighted multi-group extension needed for the oracle layer of Theorem~\ref{main:lo}.
Throughout Sections~\ref{sec:proof-thm1}--\ref{sec:proof-thm6}, $C,C',c>0$ denote positive constants that may depend only on the fixed model parameters ($B_0,p,K_0,c_0,C_0$, and the fixed number of groups $G_0\in\{1,2\}$), together with any section-specific fixed parameters declared explicitly in later sections (such as $q_0$ or $\alpha$), and may change from line to line.

\subsection{Multilinear representation and the contribution of one observation}\label{s:rows}

Let $\tZ_1,\ldots,\tZ_{n_+}$ be independent centered vectors in $\R^d$ partitioned into $G_0\in\{1,2\}$ groups of sizes $n_g\ge N=\min_{1\le g\le G_0}n_g$ with $n_+=\sum_{g=1}^{G_0}n_g$, identically distributed within each group.
Write $g(i)\in\{1,\ldots,G_0\}$ for the group of observation $i$, and put
\[
 z_i=\frac{\tZ_i}{\sqrt{n_{g(i)}}},
 \qquad S_i=\Cov(z_i),
 \qquad \tS=\sum_{i=1}^{n_+} S_i,
 \qquad \tsig_j^2=\tS_{jj}.
\]
Assume that $\min_{1\le j\le d}\tsig_j\ge1$ and $\max_{1\le i\le n_+,\,1\le j\le d}\E\exp(\tZ_{ij}^2/B_0^2)\le2$ for a fixed $B_0<\infty$.
For each $q\in\Q$, let $\cA_q:(\R^d)^q\to\R$ be a deterministic symmetric $q$-linear form (also identifying $\cA_q$ with its symmetric coefficient tensor), and let $\mathbf G,\mathbf G_1,\ldots,\mathbf G_q$ be independent $N_d(\mathbf0,\tS)$ vectors.
With the Euclidean tensor inner product, set
\[
 D_q=\E\{\cA_q(\mathbf G_1,\ldots,\mathbf G_q)^2\}
    =\langle\cA_q,\tS^{\otimes q}\cA_q\rangle>0 .
\]
Assume the moment-equivalence condition that for fixed $p>2$ and $K_0\ge1$,
\begin{equation}\label{s:kernel}
 \|\cA_q(\tZ_I)\|_{L^p}\le K_0^q\|\cA_q(\tZ_I)\|_{L^2}
\end{equation}
for every $q\in\Q$ and every subset $I$ of size $q$.
Set $\ell=\log(2dN)$, $p_4=\min(p,4)$, $\gamma=1/2-1/p_4=\min\{1/2-1/p,1/4\}$, and $K=\max\{2,\sqrt{p_4-1}\,K_0\|Z_0\|_{L^{p_4}}\}$ for $Z_0\sim N(0,1)$, and assume
\begin{equation}\label{s:growth}
 \ell^3\log N\,(\log\log N)^2=o(N),
 \qquad
 Q\le\frac{2\gamma}{3}\frac{\log N}{\log\log N}\quad\text{eventually}.
\end{equation}

For each subset $I$ of size $q$, let $c_I$ be a deterministic coefficient satisfying $|c_I-1|\le Cq^2/N$, and define the reference-variance-normalized scores
\begin{equation}\label{s:poly}
 P_q=\frac{U_q}{\sqrt{D_q}}=\sqrt{\frac{q!}{D_q}}\sum_{|I|=q}c_I\cA_q(z_I),
 \qquad
 P=(P_q)_{q\in\Q},
 \qquad
 W_0=\sum_{i=1}^{n_+} z_i .
\end{equation}
For iid Rademacher or standard normal multipliers $\xi_1,\ldots,\xi_{n_+}$ independent of the data, let $P^*$ and $W_0^*$ be obtained by replacing each $z_i$ with $\xi_i z_i$ in \eqref{s:poly}.
To form a Gaussian Hermite reference with no explicit row-summation dependence on $N$ (while $\tS$, $\cA_q$, and $\Q$ may still vary with $N$), put $\mathcal E(x,t;S)=\exp(t^\top x-t^\top St/2)$ and define
\begin{equation}\label{s:target}
 H_q=\frac{\langle\cA_q,\nabla_t^{\otimes q}\mathcal E(\mathbf G,t;\tS)|_{t=0}\rangle}{\sqrt{q!D_q}},
 \qquad H_\infty=\mx{\mathbf G},
 \qquad \mathbf H=((H_q)_{q\in\Q},H_\infty).
\end{equation}
For the coordinate-product form $\cA_q(\mathbf x_1,\ldots,\mathbf x_q)=\sum_{j=1}^d x_{1j}\cdots x_{qj}$, this reduces to
\[
 D_q=\sum_{j,l=1}^d\tS_{jl}^q,
 \qquad
 H_q=\frac{1}{\sqrt{D_q}}\sum_{j=1}^d\tsig_j^q h_q(G_j/\tsig_j),
 \qquad
 h_q(x)=\frac{\He_q(x)}{\sqrt{q!}},
\]
where $\He_q$ is the probabilists' Hermite polynomial of degree $q$.
Differentiating the identity $\E\{\mathcal E(\mathbf G,t;\tS)\mathcal E(\mathbf G,u;\tS)\}=\exp(t^\top\tS u)$ at $t=u=0$ yields $\E(H_qH_r)=\ind\{q=r\}$ without requiring $\tS$ to be invertible.
Setting $\mathcal V=(P,\mx{W_0})$ and $\mathcal V^*=(P^*,\mx{W_0^*})$, we prove
\begin{equation}\label{s:oracle-goal}
 \db(\La(\mathcal V),\La(\mathbf H))\to0,
 \qquad
 \db(\La^*(\mathcal V^*),\La(\mathbf H))\xrightarrow{\PP}0,
\end{equation}
and then transfer both bounds to the Gaussian-sample reference $\mathbf U^{\mathbf g}$ (and $\mathbf T^{\mathbf g}$ in Theorem~\ref{main:lo}).

In one sample ($G_0=1$, $n_+=n_1=N$), taking $\tZ_i=\mathbf X_i$ and $c_I=\sqrt{N^q/(N)_q}$ recovers (\ref{m:poly}) of the main article with $c_I-1=O(q^2/N)$.
In two samples ($G_0=2$, $n_1,n_2\ge N=\min(n_1,n_2)$), expanding the matching average for the coordinate-product form gives \eqref{s:poly} with $c_I=\prod_{g=1}^2 n_g^{r_g(I)}/(n_g)_{r_g(I)}=1+O(q^2/N)$ under $Q^2/N=o(1)$, where $r_g(I)$ is the number of indices of $I$ in group $g$.
Moreover, setting $\mathbf S=\diag(\sigma_1,\ldots,\sigma_d)$, $A_g=(n_e/n_g)\mathbf S^{-1}\boldsymbol\Sigma_g\mathbf S^{-1}$ (so $A_1+A_2=\mathbf R$), and $H_{ab}=\mathbf1_d^\top(A_1^{\circ a}\circ A_2^{\circ b})\mathbf1_d\ge0$ (by the Schur product theorem, with zeroth entrywise power equal to $\mathbf1_d\mathbf1_d^\top$), orthogonality of distinct observation subsets gives $D_q=\sum_{a+b=q}\binom qa H_{ab}$ and $\var(T_q^{\mathbf g})=\sum_{a+b=q}\binom qa\{n_1^a/(n_1)_a\}\{n_2^b/(n_2)_b\}H_{ab}$; hence, whenever $D_q>0$,
\[
 1\le\frac{\var(T_q^{\mathbf g})}{D_q}
 \le\frac{n_m^q}{(n_m)_q}
 \le\exp\!\left\{\frac{q(q-1)}{2(n_m-q+1)}\right\}
 =1+O\!\left(\frac{q^2}{n_m}\right)
\]
uniformly over $q\in\Q$ under $Q^2/n_m=o(1)$.
We reserve $S_I=\mathop{\circ}_{i\in I}S_i$ for the entrywise product in coordinate-product applications.

\begin{lemma}\label{s:mass}
For independent Gaussian vectors with the same individual covariances $S_i$, coupled to $\mathbf G$ by summation $\mathbf G=\sum_{i=1}^{n_+} z_i$, we have $\E\{(P_q-H_q)^2\}\le Cq^2/N$ for every $q\in\Q$.
Moreover, for any hybrid sample combining original observations, multiplier-weighted observations, and independent Gaussian vectors with matching covariances, let $a_i$ collect all terms of $P$ involving observation $i$ in group $g$.
With $J=K^Q\sqrt Q$,
\begin{equation}\label{s:inc}
 \|\mx{a_i}\|_{L^{p_4}}\le\frac{CJ}{\sqrt{n_g}}.
\end{equation}
This increment bound also holds when any subset of input vectors is set to zero.
\end{lemma}
\begin{proof}
Assign each ordered tuple $(i_1,\ldots,i_q)\in\{1,\ldots,n_+\}^q$ the nonnegative mass
\[
 m(i_1,\ldots,i_q)=D_q^{-1}\langle\cA_q,(S_{i_1}\otimes\cdots\otimes S_{i_q})\cA_q\rangle .
\]
Because $\sum_{i=1}^{n_+} S_i=\tS$, summing $m(i_1,\ldots,i_q)$ over all tuples yields $1$.
Given the remaining $q-1$ indices, each of the $n_g$ identical covariances in group $g$ carries the same conditional mass, which is at most $1/n_g$.
Consequently, the total mass of tuples with at least one repeated index is at most $\binom q2/N$, and the total mass of tuples containing a specified index $i$ in group $g$ is at most $q/n_g$.

For independent Gaussian vectors $z_1,\ldots,z_{n_+}$ with $\sum_i z_i=\mathbf G$, we have $\mathcal E(\mathbf G,t;\tS)=\prod_{i=1}^{n_+}\mathcal E(z_i,t;S_i)$.
Expanding $\nabla_t^{\otimes q}\mathcal E(\mathbf G,t;\tS)|_{t=0}$ by the product rule, terms with distinct multiplicity patterns across indices are orthogonal by the generating identity applied independently to each $z_i$.
Each $q$-subset $I$ of distinct indices contributes $q!$ identical terms before normalization, yielding \eqref{s:poly} with $c_I=1$ and variance equal to the mass of distinct tuples.
Since $\E H_q^2=1$,
\[
 \E\{(P_q-H_q)^2\}
 =\sum_{\text{repeated}}m(i_1,\ldots,i_q)
  +\sum_{\text{distinct}}m(i_1,\ldots,i_q)(c_I-1)^2
 \le\frac{Cq^2}{N}.
\]

Next, for any sum of arrays $B_I$ centered separately in each argument indexed by $I$ with $|I|=a$, induction on the number of observations yields
\[
 \Bigl\|\sum_I B_I\Bigr\|_{L^{p_4}}^2\le (p_4-1)^a\sum_I\|B_I\|_{L^{p_4}}^2.
\]
Indeed, splitting the sum as $U+V$ where $V$ collects terms involving the last observation, the function $t\mapsto\|U+tV\|_{L^{p_4}}^2$ has derivative zero at $t=0$ by centering and second derivative at most $2(p_4-1)\|V\|_{L^{p_4}}^2$ by H\"older's inequality (regularizing by a small positive constant if needed).
Conditioning on the last observation and applying Minkowski's inequality in $L^{p_4/2}$ completes the induction.

Conditional on the remaining arguments, a multilinear form is linear in the argument being replaced.
Replacing an original vector by a matching Gaussian vector or multiplying it by an independent multiplier preserves its conditional second moment and increases its conditional $L^{p_4}$ norm by at most $\|Z_0\|_{L^{p_4}}$.
Applying this argument to each argument of $\cA_q$ together with \eqref{s:kernel} yields $\|\cA_q(z_I)\|_{L^{p_4}}\le (K_0\|Z_0\|_{L^{p_4}})^q\|\cA_q(z_I)\|_{L^2}$ in any hybrid sample.
For terms of order $q$ containing observation $i$ in group $g$, the sum of squared $L^2$ norms (including $c_I$) is at most $Cq/n_g$ by the tuple mass bound.
Applying the moment inequality above and summing $p_4$th powers over $q\in\Q$ gives
\[
 \E(\mx{a_i}^{p_4})
 \le\sum_{q\in\Q}\E|a_{iq}|^{p_4}
 \le\frac{C}{n_g^{p_4/2}}\sum_{q\in\Q}K^{p_4 q}q^{p_4/2}
 \le\frac{CJ^{p_4}}{n_g^{p_4/2}},
\]
proving \eqref{s:inc}.
\end{proof}

\subsection{Boundary probabilities and smoothing}\label{s:smooth}

We first control anticoncentration for Gaussian polynomials using the variance of the top-degree Hermite component, which yields a sharper degree factor than the general inequality of \citet{CW} in the form of Lemma~2 of \citet{Kane}.
Let $P$ be a degree-$q$ ($q\ge1$) polynomial of a standard Gaussian vector $Z$, and let $\sigma^2>0$ be the variance of its degree-$q$ Hermite component.
Uniformly in $x\in\R$ and $w>0$, we claim
\begin{equation}\label{s:top}
 \PP(|P(Z)-x|\le w)\le C\sqrt q\,(w/\sigma)^{1/q}.
\end{equation}
To prove \eqref{s:top}, first consider any nonzero scalar polynomial $f$ of degree at most $j$ and independent standard Gaussian vectors $Z,Z'$.
By the Gaussian rotation of \citet{KaneRot}, $(Z_\theta,\dot Z_\theta)$ with $Z_\theta=Z\cos\theta+Z'\sin\theta$ has the same law as $(Z,Z')$.
Given $(Z,Z')$, the real trigonometric polynomial $g(\theta)=f(Z_\theta)$ is almost surely nonzero.
Writing $g(\theta)=e^{-ij\theta}B(e^{i\theta})$ with $B$ of degree $m\le2j$ and roots $r_\nu e^{i\theta_\nu}$, put $b_\nu=\min(r_\nu,r_\nu^{-1})e^{-i\theta_\nu}$ ($b_\nu=0$ for a zero root).
Off the roots, logarithmic differentiation gives $2g'(\theta)/g(\theta)=\operatorname{Im}U(e^{i\theta})$, where $U(z)=\sum_{\nu=1}^m(1+b_\nu z)/(1-b_\nu z)$ has nonnegative real part on the open unit disk.
For $a>0$, $\operatorname{Re}\{U/(a+U)\}\ge0$ on the disk and $\ge1/2$ wherever $|U|\ge a$.
The mean value property and Fatou's lemma give $\PP_\theta(|U(e^{i\theta})|\ge a)\le 2m/(a+m)$ for uniform $\theta$.
Taking $a=2t$ yields $\PP\{|\nabla f(Z)^\top Z'|>t|f(Z)|\}\le Cj/t$ for all $t>0$.

Now write $R_k=\|\nabla^{k+1}(P-x)\|/\|\nabla^k(P-x)\|$ ($0\le k<q$) using the Euclidean tensor norm.
Contracting $\nabla^k(P-x)$ against an independent tensor of iid standard normals gives a scalar polynomial $f$ whose conditional second moment given $Z$ equals $\|\nabla^k(P-x)\|^2$, while $\nabla f(Z)^\top Z'$ has conditional second moment $\|\nabla^{k+1}(P-x)\|^2$ and fourth moment at most $9\|\nabla^{k+1}(P-x)\|^4$.
By Paley--Zygmund and the Gaussian tail bound, $|\nabla f(Z)^\top Z'|\ge\tfrac12\|\nabla^{k+1}(P-x)\|$ and $|f(Z)|\le3\|\nabla^k(P-x)\|$ hold simultaneously with probability bounded below by a universal constant.
Applying the scalar claim conditionally on the contracting tensor gives $\PP(R_k>t)\le C(q-k)/t$.
Integrating over any event $E$ of probability $b>0$ yields $\E(\log^+R_k\mid E)\le1+\log\{C(q-k)/b\}$.
By Hermite isometry, $\|\nabla^q P\|=\sqrt{q!}\,\sigma$, so on $E=\{|P(Z)-x|\le w\}$ we have $\log(\sqrt{q!}\,\sigma/w)\le\sum_{k=0}^{q-1}\log^+R_k$.
Taking conditional expectations yields $b\le C(q!)^{1/(2q)}(w/\sigma)^{1/q}\le C'\sqrt q\,(w/\sigma)^{1/q}$, proving \eqref{s:top}.

Introduce the smoothing parameters
\begin{equation}\label{s:width}
 \begin{gathered}
 L=\log N,\quad r=\log(2s),\quad A_N=\frac{\ell^3 L\log^2(2Q)}{N},\quad
 J=K^Q\sqrt Q,\quad h=JN^{-\gamma}L^8,\\
 u=\max\{A_N^{1/8},L^{-1}\},\quad v=\frac{u}{\sqrt\ell},\quad
 \lambda=\frac{\ell}{v},\quad
 \omega_q(h)=\sup_x\PP(|H_q-x|\le8h),\quad
 \Omega=\sum_{q\in\Q}\omega_q(h).
 \end{gathered}
\end{equation}
Under \eqref{s:growth}, we have $A_N\to0$, $h,u\to0$, $\ell\le N^{1/3}$ eventually, and $\lambda\sqrt{L/N}=o(1)$.
Applying \eqref{s:top} with $\sigma=1$ and setting $Q_{\max}=(2\gamma/3)L/\log L$, since $N^{-\gamma}L^8<1$ eventually makes $q\mapsto q^{3/2}(N^{-\gamma}L^8)^{1/q}$ increasing and $(K^Q\sqrt Q)^{1/Q}=O(1)$, we obtain
\[
 \Omega\le CQ^{3/2}h^{1/Q}\le C'Q_{\max}^{3/2}(N^{-\gamma}L^8)^{1/Q_{\max}}
 =C'\left(\frac{2\gamma}{3\log L}\right)^{3/2}\exp\!\left(\frac{12(\log L)^2}{\gamma L}\right)
 =O\bigl((\log L)^{-3/2}\bigr).
\]
By Nazarov's inequality \citep{Nazarov} applied to $(\mathbf G,-\mathbf G)$, $\sup_x\PP(|H_\infty-x|\le8v)\le Cu$ (uniformly under deterministic translations of $\mathbf G$).
All marginals of $\mathbf H$ are continuous.

Fix a nonincreasing $C^4$ function $g:\R\to[0,1]$ with $g(t)=1$ for $t\le0$ and $g(t)=0$ for $t\ge1$, and set $L_a(y)=a^{-1}\log\sum_j e^{ay_j}$ for $a>0$.
For any rectangle in $\R^s$, let $y$ list the signed face violations of its finite coordinates (such as $P_q-b_q$ for an upper face), and define
\[
 F^\pm=g\bigl(L_{r/h}(y)/h\mp1\bigr),
 \qquad
 P_x^\pm=g\bigl((L_\lambda(W_0,-W_0)-x)/v\mp1\bigr),
\]
with $P_{\max}^\pm=P_b^\pm(1-P_a^\mp)$ for a maximum interval with endpoints $a,b$ (omitting missing faces and setting $F^\pm=1$ if no finite face is present).
Then $F^-P_{\max}^-$ and $F^+P_{\max}^+$ bracket the rectangle indicator with boundary widths $2h$ and $2v$.
Writing $F$ for either finite factor, subscripts $0$ and $1$ for evaluation before and after inserting observation $i$, and $F_q=\partial F/\partial P_q$, differentiation along the increment $a_i$ of Lemma~\ref{s:mass} gives
\begin{equation}\label{s:der}
 |F^{(j)}|\le Cr^{j-1}(\mx{a_i}/h)^j\quad(1\le j\le4),
 \qquad
 \sum_{q\in\Q}|F_q|\le\frac Ch .
\end{equation}
For each finite face $z=\pm P_q-b$, set $w(z)=\ind\{z\le 2h\}\min\{1,e^{r(z/h+1)}\}$.
On the support of derivatives of $g$, the soft maximum lies in $[-h,2h]$, so each face weight is at most $w(z)$, $\int w(z)\dd z\le Ch$, $|F_q|\le(C/h)\sum_{z\text{ for }q}w(z)$, and
\begin{equation}\label{s:faces}
 |F_0^{(j)}|\le Cr^{j-1}h^{-j}\sum_{\text{faces}}w(z)|a_{iq}|^j,
 \qquad j=1,2,3.
\end{equation}

\subsection{Localizing the finite-order Taylor terms}\label{s:local}

We compare either the original or multiplier-weighted observations with independent Gaussian vectors of matching covariances (all expectations below average over any multipliers).
For an insertion in group $g$ of size $m=n_g$, write the unscaled input as $C_g w_i$, where $C_g$ has full column rank, $C_gC_g^\top$ is the group covariance, and $w_i$ has identity covariance on that subspace (a rank-zero group contributes nothing).
Holding all other inputs fixed, write
\[
 a_{iq}=U_{iq}^\top w_i,
 \qquad c_{iq}=\|U_{iq}\|_2=(\E_i|a_{iq}|^2)^{1/2},
 \qquad d_{iq}=(\E_i|a_{iq}|^{p_4})^{1/p_4},
\]
where $\E_i$ integrates only the inserted vector.
By \eqref{s:inc}, $\|d_{iq}\|_{L^{p_4}}\le CJ/\sqrt m$.

Suppose a set $G$ of $l=|G|\ge1$ earlier positions in group $g$ are already Gaussian in the finite vector, and let $Z=l^{-1/2}\sum_{\nu\in G}w_\nu$ be their standardized latent sum.
Write $P_{q,-i}$ for $P_q$ with the inserted row $i$ set to zero, and let $U_{\nu q}^{(-i)}$ denote its gradient with respect to $w_\nu$.
Conditioning on the orthogonal Gaussian residuals and remaining inputs, differentiating in $Z$ averages the $l$ individual latent gradients as $\nabla_Z P_{q,-i}=l^{-1/2}\sum_{\nu\in G}U_{\nu q}^{(-i)}$.
For any previous index $\nu\in G$, terms containing both $i$ and $\nu$ have squared $L^2$ norm at most $Cq(q-1)/m^2$, while exchanging $i$ and $\nu$ in the remaining terms alters $c_I$ by at most $Cq^2/N$ on mass at most $q/m$.
Averaging over $\nu\in G$ yields
\begin{equation}\label{s:swapgrad}
 \bigl\|\,\|U_{iq}-l^{-1/2}\nabla_Z P_{q,-i}\|_2\,\bigr\|_{L^2}
 \le C\!\left(\frac qm+\frac{q^{5/2}}{N\sqrt m}\right).
\end{equation}
We claim that for $a\in\{1,2,3\}$ and $0\le\theta\le1$ with $\theta/2+(a-\theta)/p_4\le1$, every face associated with order $q$ satisfies
\begin{equation}\label{s:curve}
 \E\bigl\{w(z)c_{iq}^\theta d_{iq}^{a-\theta}\bigr\}
 \le CQ^3m^{-a/2}h^\theta J^{a-\theta}\bigl\{1+(l/m)^{-\theta/2}\bigr\}.
\end{equation}
For $\theta=0$ this follows from \eqref{s:inc}.
For $\theta>0$, the discrepancy in \eqref{s:swapgrad} contributes at most $C(q/m+q^{5/2}/(N\sqrt m))^\theta(J/\sqrt m)^{a-\theta}$ by H\"older's inequality, which fits \eqref{s:curve} since $h\ge N^{-1/4}$.
For the gradient term, take an independent copy $Z'$ of $Z$, note that $\E_{Z'}|\nabla_Z z^\top Z'|^\theta=\E|N(0,1)|^\theta\|\nabla_Z z\|_2^\theta$ given the remaining inputs, and rotate $(Z,Z')$ as in Section~\ref{s:smooth} so that $z'(0)=\nabla_Z z^\top Z'$.
Along the circle, $z(\phi)$ is a trigonometric polynomial of degree at most $q$, so every level has at most $2q$ preimages unless $z(\phi)$ is constant (where $z'(\phi)=0$).
Hence $\int_0^{2\pi}w(z(\phi))|z'(\phi)|\dd\phi\le Cqh$, and concavity gives angular average at most $C(qh)^\theta$ with $|z'|^\theta$.
Bounding $d_{iq}(\phi)$ by its supremum over $\phi$: each trigonometric polynomial $a_{iq}(\phi)$ of degree at most $q$ has derivative bounded by $Cq^2\sup_\phi|a_{iq}(\phi)|$, so $|a_{iq}(\phi)|$ stays above half its supremum on an arc of length at least $c/q^2$, yielding $\E\sup_\phi d_{iq}(\phi)^{p_4}\le Cq^2\E d_{iq}^{p_4}\le Cq^2(J/\sqrt m)^{p_4}$.
Combining with $l^{-\theta/2}$ gives \eqref{s:curve}.

Let $R_{F,j}$ be the Taylor remainder of $F$ after degree $j$.
Setting $\theta=2(p_4-3)_+/(p_4-2)$, summing over all insertions gives
\begin{equation}\label{s:finitecost}
 \sum_{i=1}^{n_+}\E|R_{F,2}|
 \le CN^{1-p_4/2}(r^{3/4}J/h)^{p_4}
     +Cr^2Q^4N^{-1/2}(J/h)^{3-\theta}\ind\{p_4>3\}
 =o(L^{-4}).
\end{equation}
Indeed, for $p_4\le3$, Taylor's formula and boundedness of $F$ give $|R_{F,2}|\le Cx^{p_4}$ with $x=r^{3/4}\mx{a_i}/h$.
For $p_4>3$, the same bound controls $R_{F,3}$, while the cubic term is bounded via \eqref{s:faces}, conditional interpolation $\E_i|a_{iq}|^3\le c_{iq}^\theta d_{iq}^{3-\theta}$, and \eqref{s:curve} (with the first position per group costing at most $Cr^2(J/h)^3m^{-3/2}$), using $\gamma(3-\theta)=1/2$ and $Q=O(L)$.
The same argument applies to two finite vectors sharing inputs at some positions and using independent copies at others (replacing $r$ by $\log(4s)$).

\subsection{Heat comparison for the initial Gaussian replacements}\label{s:heat}

Following the implicit entropy correction of \citet{HCrect}, let $S$ be the sum over any deterministic subset of positions of the signed inputs $(\tZ_i,-\tZ_i)/\sqrt{n_{g(i)}}$ (with or without multipliers) with a zero coordinate adjoined, and let $G_S$ be a centered Gaussian vector with matching covariance.
We prove that uniformly over deterministic translations $x$,
\begin{equation}\label{s:heatbound}
 \sup_x\bigl|\E L_\lambda(x+S)-\E L_\lambda(x+G_S)\bigr|
 \le C\ell\sqrt{L/N}.
\end{equation}
Clip each unweighted coordinate in group $g$ at $\pm C_1\sqrt{\log n_g}$ and recenter.
By the sub-Gaussian tail, for large $C_1$ and small $c>0$, the truncation remainder $R$ satisfies $\E\exp(c|\xi R|)\le1+Cn_g^{-5}$ and $\E R^2\le Cn_g^{-5}$.
Coupling the truncated and untruncated Gaussian sums through the joint covariance of $(X',R)$, the expected maximum-norm truncation error in both $S$ and $G_S$ is $O(\ell/\sqrt N)$, which fits \eqref{s:heatbound} because $L_\lambda$ is $1$-Lipschitz in $\mx{\cdot}$.

Write the clipped sum as $\sum_i Y_i$ with $Y_i=\xi_i X'_i$, $\mx{X'_i}\le\delta=C\sqrt{L/N}$ (so $\lambda\delta=o(1)$), $\boldsymbol\Gamma_i=\E(Y_iY_i^\top)$, and $\boldsymbol\Gamma=\sum_i\boldsymbol\Gamma_i$.
For $G_{\boldsymbol\Gamma}\sim N(\mathbf0,\boldsymbol\Gamma)$, put $f_t(y)=\E L_\lambda(y+\sqrt t\,G_{\boldsymbol\Gamma})$, $p=\nabla f_t$, $H=\nabla^2 f_t$, $D=\diag(p)$, and $I_y(z)=z^\top HD^{-1}Hz$.
By Pr\'ekopa's theorem \citep[Theorem~3.3]{SWlog}, every $p_j$ is log-concave, and soft-max differentiation gives $0\preceq H\preceq\lambda D$ and $\|D^{-1}H\|_{\infty\to\infty}\le2\lambda$.
Setting $r_j=D^2p_j[w,w]$, log-concavity of $p_j$ gives $r_j\le(Hw)_j^2/p_j$, which with $\sum_j r_j=0$ yields $\sum_j|r_j|\le 2I_y(w)$ and hence $|D^3f_t[z,w,w]|\le2\mx z\,I_y(w)$.
Polarizing this bilinear form and using $I_y(D^{-1}Hw)\le\lambda^2 I_y(w)$ with $|\partial_z p_j|\le2\lambda\mx z\,p_j$ yields $|\partial_z I_y(w)|\le6\lambda\mx z\,I_y(w)$.
For $|a|\lambda\le1/4$, solve $y=x-a\log p(t,y)$ by contraction and set $V_a(t,x)=f_t(y)$.
Putting $T=\partial_x y=(I+aD^{-1}H)^{-1}$, we have $\|T\|_{\infty\to\infty}\le2$, $p^\top T=p^\top$, $\partial_a V_a=-\sum_j p_j\log p_j$, $\nabla_x V_a=p$, $\nabla_x^2 V_a=HT$, and $\partial_t V_a=\tfrac12\tr(\boldsymbol\Gamma H)$, whence
\[
 \partial_t V_a-\tfrac12\tr(\boldsymbol\Gamma\nabla_x^2 V_a)
 =\frac a2\tr(\boldsymbol\Gamma HD^{-1}HT).
\]
Setting $\mathcal B_y=D^{-1/2}HD^{-1/2}$ gives $0\preceq\mathcal B_y\preceq\lambda I$ and hence $\mathcal B_y^2(I+a\mathcal B_y)^{-1}\succeq\tfrac45\mathcal B_y^2$ (since $|a|\lambda\le1/4$), yielding $\tr(\boldsymbol\Gamma HD^{-1}HT)\ge\tfrac12\tr(\boldsymbol\Gamma HD^{-1}H)$ without requiring $\boldsymbol\Gamma$ to be invertible.
For the third derivative, with all derivatives of $f_t$ evaluated at $y=y(t,x)$, a direction $z$ in $x$ gives $\partial_z D=\diag(HTz)$, $\partial_z H=D^3f_t[Tz,\cdot,\cdot]$, and $I-aHTD^{-1}=T^\top$; differentiating $HT$ via $\partial_z T=-aT\partial_z(D^{-1}H)T$ yields
\[
 D_x^3 V_a[z,w,w]
 =D^3 f_t[Tz,Tw,Tw]+a\sum_j\frac{(HTz)_j(HTw)_j^2}{p_j^2}.
\]
The first term is at most $2\mx{Tz}\,I_y(Tw)$, while $|(HTz)_j|\le 4\lambda p_j\mx z$ bounds the second by $4|a|\lambda\mx z\,I_y(Tw)$, and $I_y(Tw)=\|(I+a\mathcal B_y)^{-1}\mathcal B_y D^{1/2}w\|_2^2\le(4/3)^2 I_y(w)$, proving $|D_x^3 V_a[z,w,w]|\le C\mx z\,I_y(w)$.
Set $x_t=x+\sqrt{1-t}\sum_i Y_i$ and $x_{t,-i}=x_t-\sqrt{1-t}\,Y_i$.
Differentiating $\E V_a(t,x_t)$ in $t$ yields $\E\partial_t V_a(t,x_t)-\frac{1}{2\sqrt{1-t}}\sum_i\E\{\nabla_x V_a(t,x_t)^\top Y_i\}$.
Expanding $\nabla_x V_a(t,x_t)$ around $x_{t,-i}$ along $x_{t,-i}(r)=x_{t,-i}+r\sqrt{1-t}\,Y_i$ ($r\in[0,1]$) gives a linear term $(1-t)^{1/2}Y_i^\top\nabla_x^2 V_a(t,x_{t,-i})Y_i$ whose expectation equals $(1-t)^{1/2}\E\tr\{\boldsymbol\Gamma_i\nabla_x^2 V_a(t,x_{t,-i})\}$, plus a cubic integral remainder bounded by $C\sqrt{1-t}\,\mx{Y_i}\,I_{y(r)}(Y_i)$.
Because $|\partial_z I_y(w)|\le 6\lambda\mx z\,I_y(w)$, $\|T\|_{\infty\to\infty}\le2$, and $\mx{Y_i}\le\delta|\xi_i|$, Gronwall's inequality along the path shows that $I_{y(r)}(w)$ changes by at most a factor $\exp(C\lambda\delta|\xi_i|)$ between $x_{t,-i}$ and $x_t$.
Conditioning on $x_{t,-i}$, using $\E\{|\xi_i|^3\exp(C\lambda\delta|\xi_i|)\}=O(1)$ and $\E\exp(-C\lambda\delta|\xi_i|)\ge c>0$ (both for Rademacher and standard Gaussian multipliers since $\lambda\delta=o(1)$), and shifting $\tr\{\boldsymbol\Gamma_i\nabla_x^2 V_a(t,x_{t,-i})\}$ back to $x_t$ via the same path bound controls the total remainder by $C\delta\,\E\tr\{\boldsymbol\Gamma\mathcal I(x_t)\}$, where $\mathcal I(x)=HD^{-1}H$ at $y(t,x)$.
Choosing $a=\pm C_2\delta$ for large $C_2$ forces $\frac{\dd}{\dd t}\E V_a(t,x_t)$ to have definite signs.
Integrating over $t\in[0,1]$ and using $|\partial_a V_a|\le\log(2d+1)$ proves \eqref{s:heatbound}.

\subsection{Coupling the initial observations}\label{s:start}

Set $\rho=u^2/(2Q)^4$ and $b_g=\lceil\rho n_g\rceil$.
In the finite scores only, replace the first $b_g$ positions of each group by independent Gaussian copies with matching covariances, denoting the result by $\widetilde P$.
We claim that uniformly over finite boxes $\mathcal B$,
\begin{equation}\label{s:copies}
 \PP\bigl\{\ind_{\mathcal B}(P)\ne\ind_{\mathcal B}(\widetilde P)\bigr\}=o(1).
\end{equation}
Indeed, this probability equals $\PP(P\in\mathcal B)+\PP(\widetilde P\in\mathcal B)-2\PP(P\in\mathcal B,\widetilde P\in\mathcal B)$.
Applying the paired finite comparison of Section~\ref{s:local} and Lemma~\ref{s:mass} reduces to two coupled Gaussian sums whose within-group cross-covariance is $1-b_g/n_g$ times their common covariance, at total cost $O(\Omega)+o(1)$.
Rotating one group sum at a time toward an independent copy through angle $\arccos(1-b_g/n_g)\le C\sqrt\rho$ while conditioning on the other group keeps each score a degree-$q$ polynomial in the active group.
Its level sets are crossed at most $2q$ times per period, costing at most $C\sqrt\rho\sum_{q\in\Q}q=o(1)$ by \citet{KaneRot}.

For the unconditional comparison, let $y=(W_0,-W_0)$ (allowing deterministic translations) and define
\[
 \Psi_x(y)=\lambda^{-1}\log\left(1+\sum_{j=1}^{2d}e^{\lambda(y_j-x)}\right),
 \qquad
 D_x(y)=\frac{\Psi_x(y)-\Psi_{x+v}(y)}{v}.
\]
Then $D_x\in[0,1]$ satisfies the two-sided bracket
\[
 D_{x+2v}(y)-Ce^{-\ell}\le\ind\bigl\{\max_j y_j>x\bigr\}\le D_{x-2v}(y)+Ce^{-\ell},
\]
so comparing smooth expectations $\E(FD_x)$ for upper and lower brackets across half-lines (with intervals following by subtraction) transfers to rectangle probabilities at the Gaussian endpoint at boundary cost $O(\Omega+u)$ without assuming anti-concentration of the input sample.
At the endpoints with independent copies in the finite vector, conditioning on the copies and all positions outside the initial $b_g$ fixes $F$.
Replacing the initial $b_g$ positions in $y$ by Gaussian vectors costs at most $C\ell\sqrt{L/N}/v=o(1)$ by \eqref{s:heatbound}.

\subsection{Differentiating weights shared with the finite scores}\label{s:tilt}

For an insertion in group $g$ of size $m=n_g$ after $l\ge0$ replacements beyond the initial $b_g$, put $\tau_0=b_g/m$, $\tau_1=l/m$, and $\tau=\tau_0+\tau_1$.
Augment $C_g$ by $-C_g$ and a zero row to form $B_g$.
With $Z_0$ and $Z_1$ denoting the standardized sums of the initial $b_g$ and subsequent $l$ standard Gaussian inputs (with the $Z_1$ term omitted and $Z=Z_0$ when $l=0$), the deleted signed sum satisfies $y=y_0+B_g(\sqrt{\tau_0}Z_0+\sqrt{\tau_1}Z_1)=y_0+\sqrt\tau\,B_gZ$, where $Z$ is the standardized aggregate and $\nabla=\sqrt{\tau_0/\tau}\nabla_{Z_0}+\sqrt{\tau_1/\tau}\nabla_{Z_1}$.
Because the finite scores use independent copies at the initial positions, $F,\nabla F,U_{iq}$ are independent of $Z_0$.

For any smooth log-concave partition $p_j(Z)>0$ ($\sum_{j=1}^{J_{\mathrm{part}}} p_j=1$) depending on $Z$ through $y$, with $b=\log(eJ_{\mathrm{part}})$ and deterministic symmetric matrices $A_1,\ldots,A_{J_{\mathrm{part}}}$ satisfying $\|A_j\|_{\mathrm{op}}\le1$ (or symmetric matrices satisfying $\|A_j\|_{\mathrm{op}}\le1$ almost surely and measurable with respect to a $\sigma$-field that contains all inputs outside $(Z_0,Z_1)$ and is independent of $(Z_0,Z_1)$), we claim
\begin{align}
 \left|\sum_j\E F\tr(A_j\nabla^2p_j)\right|
 &\le C\bigl(b+\sqrt b\,Q^{3/2}\tau^{1/4}h^{-1/2}+Q^2\sqrt{b\tau/\tau_0}\bigr),\label{s:weighted}\\
 \left|\sum_j\E\nabla p_j^\top A_j\sum_q F_qU_{iq}\right|
 &\le C\sqrt{b\tau/\tau_0}\,\E\sum_q|F_q|c_{iq}.\label{s:mixed}
\end{align}
For \eqref{s:mixed}, holding $Z_1$ and all other inputs fixed, integration by parts in $Z_0$ using $\nabla p_j=\sqrt{\tau/\tau_0}\nabla_{Z_0}p_j$ gives $|\sum_j\E\nabla p_j^\top A_jV|\le\sqrt{\tau/\tau_0}\,\E\max_j|Z_0^\top A_jV|\le C\sqrt{b\tau/\tau_0}\,\E\|V\|_2$.
Moreover,
\begin{equation}\label{s:grad}
 \E\|\nabla F\|_2\le CQ^2,
 \qquad
 \E\|\nabla F\|_2^2\le\frac{CQ^2\tau}{h^2},
\end{equation}
where the first bound follows from \eqref{s:faces} and the rotation integral in Section~\ref{s:local}, and the second from $\E\|\nabla P_q\|_2^2\le Cq\tau$ and \eqref{s:der}.

For \eqref{s:weighted}, integrating by parts in $Z$ gives
\[
 \sum_j\E F\tr(A_j\nabla^2p_j)=\sum_j\E FZ^\top A_j\nabla p_j-\sum_j\E\nabla F^\top A_j\nabla p_j .
\]
The second term is bounded by $CQ^2\sqrt{b\tau/\tau_0}$ via \eqref{s:mixed} and \eqref{s:grad}.
For the first term, writing each symmetric contraction $A_j$ via the spectral integral $A_j=\int_0^1\{\ind_{[t,\infty)}(A_j)-\ind_{(-\infty,-t]}(A_j)\}\,\dd t$ with a common $t\in[0,1]$ across all $j$ reduces the problem to arbitrary families of orthogonal projections $\Pi_j$ at the cost of a factor of at most $2$, without incurring any rank factor.
Fixing residual inputs and setting $a_j=\E_\phi p_j$ and $\dd\nu_j=p_j\dd\phi/a_j$ under standard Gaussian measure $\phi$, condition on $Y_j=(I-\Pi_j)Z$.
Put $V=\Pi_j Z$, $z=\Pi_j\nabla\log p_j$, $\mu=\mu_j(Y_j)=\E_{\nu_j}(V\mid Y_j)=\E_{\nu_j}(z\mid Y_j)$, and $D_{\mathrm{def}}=\operatorname{rank}\Pi_j-\tr\Cov_{\nu_j}(V\mid Y_j)$.
Given $Y_j=y$, the conditional density on $\operatorname{ran}\Pi_j$ is proportional to $p_j(y+v)e^{-\|v\|_2^2/2}$, whose log-concavity implies $\Cov_{\nu_j}(V\mid Y_j)\preceq\Pi_j$ (by differentiating $\log\int p_j(y+v+u)\phi_{\Pi_j}(u)\,\dd u$ twice at $0$); hence $D_{\mathrm{def}}\ge0$ and $\E_{\nu_j}[|\mu^\top(V-\mu)|\mid Y_j]\le\|\mu\|_2$.
Log-concavity gives $(V-V')^\top(z-z')\le0$ for an independent copy $(V',z')$ under $\nu_j(\cdot\mid Y_j)$.
Taking conditional expectations over $(V',z')$ shows that $(V-\mu)^\top(z-\mu)$ has positive part bounded in expectation by $D_{\mathrm{def}}$ and exact expectation $-D_{\mathrm{def}}$, whence $\E_{\nu_j}(|(V-\mu)^\top(z-\mu)|\mid Y_j)\le 3D_{\mathrm{def}}$.
Conditional integration by parts yields
\[
 \E_{\nu_j}(FV^\top z\mid Y_j)
 =\E_{\nu_j}\bigl[F\{(V-\mu)^\top(z-\mu)+2\mu^\top(V-\mu)+\|\mu\|_2^2\}-\mu^\top\nabla F\mid Y_j\bigr].
\]
Writing $r_j(Y_j)=\E_\phi(p_j\mid Y_j)$, Jensen's inequality gives $\|\mu\|_2^2\le2\log(1/r_j(Y_j))$.
Because $a_j\dd\nu_j=p_j\dd\phi$, the mixture tail satisfies $\sum_j a_j\nu_j\{\log(1/r_j(Y_j))>t\}=\sum_j\E_\phi[r_j(Y_j)\ind\{r_j(Y_j)<e^{-t}\}]\le\min(1,J_{\mathrm{part}}e^{-t})$ for all $t>0$; integrating against $2t\,\dd t$ yields $\sum_j a_j\E_{\nu_j}\|\mu\|_2^4\le Cb^2$ (and similarly $\sum_j a_j\E_{\nu_j}\|\mu\|_2^2\le Cb$, so $\sum_j a_j\E_{\nu_j}|\mu^\top(V-\mu)|\le\sum_j a_j\E_{\nu_j}\|\mu\|_2\le C\sqrt b$).
Moreover, setting $C_j=\Cov_{\nu_j}(Z)$, log-concavity of $p_j$ implies $C_j\preceq I$ (by differentiating $\log\int p_j(x+u)\phi(u)\dd u$ twice in $x$), and the law of total covariance yields
\[
 \E_{\nu_j}D_{\mathrm{def}}
 =\tr\{\Pi_j(I-C_j)\}+\tr\Cov_{\nu_j}(\mu_j(Y_j)).
\]
Because $\sum_j p_j=1$, summing the first term with weights $a_j$ over $j$ gives at most $\sum_j a_j\tr(I-C_j)=\sum_j a_j\|\E_{\nu_j}Z\|_2^2\le2\log J_{\mathrm{part}}\le 2b$, while the second term sums with weights $a_j$ to at most $\sum_j a_j\E_{\nu_j}\|\mu_j(Y_j)\|_2^2\le Cb$, giving $\sum_j a_j\E_{\nu_j}D_{\mathrm{def}}\le Cb$ independently of $\operatorname{rank}\Pi_j$.
H\"older's inequality bounds the first term by $C(b+\sqrt b\,\|\,\|\nabla F\|_2\,\|_{L^{4/3}})$, and interpolating \eqref{s:grad} proves \eqref{s:weighted}.

\subsection{The joint replacement}\label{s:replacement}

Writing $D=D_x$ and matching first and second moments at each remaining insertion $i$, the exact Taylor remainder for $FD$ is
\begin{equation}\label{s:split}
 D_1R_{F,2}+\tfrac12 F_0''(D_1-D_0)+F_0'R_{D,1}+F_0R_{D,2}.
\end{equation}
The first term is $o(L^{-4})$ by \eqref{s:finitecost}.
Let $Z_i=\xi X=B_gw_i$ be the unscaled signed insertion (with $w_i=\xi\widetilde w_i$ already carrying the multiplier and a zero coordinate adjoined), let $\partial_i$ denote the directional derivative along $Z_i$, and write $\pi_a$ for the soft-max weights of $\Psi_x$.
Jensen's inequality gives $\pi_a(y+z)\le\pi_a(y)\sum_c\pi_c(y)\exp\{\lambda(z_a-z_c)\}$, so for $|z_a|\le|Z_{ia}|/\sqrt m$ and fixed $b'\ge1$, $\{\E_i|\partial_i^j\Psi_x(y+z)|^{b'}\}^{1/b'}\le C_{b'}\lambda^{j-1}$ ($1\le j\le3$).
For $\tfrac12 F_0''(D_1-D_0)$, H\"older's inequality gives $\E_i\{|a_{iq}|^2|D_1-D_0|\}\le Cc_{iq}d_{iq}/(v\sqrt m)$.
Applying \eqref{s:faces} and \eqref{s:curve} ($a=2,\theta=1$) sums to $CrQ^4J/(hv\sqrt N)+Cr(J/h)^2/(vN^{3/2})=o(1)$.

For $F_0'R_{D,1}$ and $F_0R_{D,2}$, clip each coordinate of $X$ at the group-specific threshold $\pm T_m$ ($T_m=C_1\sqrt{\log m}$, where $m=n_g$) to form $\bar X$ in the displacement and in the outer factor of $\partial_i^j\Psi_x=\sum_a Z_{ia}\partial_i^{j-1}\pi_a$ ($j=2,3$), while retaining the unclipped inner vector $w_i$ inside the covariance contraction.
Both clipping errors are controlled without a union bound over all $d$ coordinates: writing $\Delta_j(t)$ for the $j$th-order directional derivative error ($j=2,3$) produced by replacing $X$ with $\bar X$ in the outer factor and displacement while keeping the inner unclipped direction $w_i$, replacing $X_a$ by $\bar X_a$ in the outer factor multiplies $\pi_a(y+z)$ by $\xi(X_a-\bar X_a)$, while interpolating the argument between $y+t\xi X/\sqrt m$ and $y+t\xi\bar X/\sqrt m$ introduces step factor $\lambda/\sqrt m$ times $\xi(X_c-\bar X_c)$.
Shifting $\pi_a(y+z)$ to $\pi_a(y)$ via the Jensen factor above, applying H\"older's inequality together with the coordinatewise sub-Gaussian tail $\PP(|X_a|>T_m)\le 2m^{-cC_1^2}$ and uniform exponential moments of $\xi X_c$ at scale $\lambda/\sqrt m=o(1)$, and summing over $a$ via $\sum_a\pi_a(y)=1$ yields, for every fixed $A>0$ and sufficiently large $C_1$,
\[
 \sup_{0\le t\le1}\bigl(\E_i|\Delta_j(t)|^2\bigr)^{1/2}\le C_A\lambda^{j-1}m^{-A}
 \qquad(j=2,3),
\]
independently of $d$.
Summing over all $m$ insertions in group $g$ using \eqref{s:der} and \eqref{s:inc} gives total clipping error at most $C_A m^{-A-1/2}v^{-1}(\lambda J/h+\lambda^2)=o(1)$ for arbitrary sample-size ratios since $m\ge N$, $J/h=N^\gamma/L^8$, and $v^{-1},\lambda$ grow at most polynomially in $N$.
Putting $\delta_m=\lambda T_m/\sqrt m\le C_1\lambda\sqrt{L/N}=o(1)$ and $e_a=\exp(t\lambda\xi\bar X_a/\sqrt m-\delta_m|\xi|)$, we have $0\le1-e_a\le r_\xi=1-\exp(-2\delta_m|\xi|)<1$, and the geometric series expands
\[
 \pi_a(y+t\xi\bar X/\sqrt m)
 =\sum_{k\ge0}\sum_{a_1,\ldots,a_k}c_{a,a_1,\ldots,a_k}\,
  \pi_a(y)\prod_{\nu=1}^k\pi_{a_\nu}(y),
 \qquad
 c_{a,a_1,\ldots,a_k}=e_a\prod_{\nu=1}^k(1-e_{a_\nu}).
\]
At each $k$, the products of $k+1$ soft-max weights form a log-concave partition with $J_k=(2d+1)^{k+1}$ labels and $\log(eJ_k)\le C(k+1)\ell$.
For a fixed insertion, any directional derivative of order $j\le2$ of a level-$k$ product is bounded in absolute value by that product times $C_j\{(k+1)\lambda\mx{Z_i}\}^j$, while for every fixed integer $b\ge0$,
\[
 \sum_{k\ge0}(k+1)^b\E(|\xi|^3r_\xi^k)
 \le C_b\E\bigl\{|\xi|^3\exp(2(b+1)\delta_m|\xi|)\bigr\}=O_b(1),
\]
using $\sum_{k\ge0}(k+1)^b r^k\le C_b(1-r)^{-b-1}$ (and analogously for any fixed nonnegative power of $|\xi|$).
This justifies termwise differentiation and integration for each finite dimension.
Integrating over the inserted row $i$ yields deterministic symmetric matrices $A_{a,a_1,\ldots,a_k}$ satisfying $\|\E_i\{\xi\bar X_a c_{a,a_1,\ldots,a_k}w_iw_i^\top\}\|_{\mathrm{op}}\le T_m\,\E(|\xi|^3r_\xi^k)$, which we normalize by $T_m\,\E(|\xi|^3r_\xi^k)$ (skipping zero terms) before invoking \eqref{s:weighted}--\eqref{s:mixed}.
Because $\partial_i=\tau^{-1/2}w_i^\top\nabla$ on functions of $y$, we integrate next over the previously replaced Gaussian rows $(Z_0,Z_1)$ holding all remaining inputs fixed, then average over the remaining inputs before applying the unconditional gradient estimates \eqref{s:grad}.
Summing over $k\ge0$ bounds each insertion's contribution to $F_0'R_{D,1}$ by $CT_m\sqrt\ell\,\E\sum_q|F_q|c_{iq}/(mv\sqrt{\tau_0})$ via \eqref{s:mixed} and to $F_0R_{D,2}$ by $CT_m(vm^{3/2})^{-1}\{\ell/\tau+\sqrt\ell\,Q^{3/2}/(h^{1/2}\tau^{3/4})+Q^2\sqrt\ell/\sqrt{\tau_0\tau}\}$ via \eqref{s:weighted}.
For $F_0'R_{D,1}$, \eqref{s:faces} and \eqref{s:curve} ($a=\theta=1$) bound $\E\sum_q|F_q|c_{iq}$ by $CQ^4(1+\sqrt{m/l})/\sqrt m$ for $l\ge1$ and \eqref{s:der}, \eqref{s:inc} by $CJ/(h\sqrt m)$ at $l=0$, giving total cost $C\sqrt{L\ell}\{Q^4+J/(Nh)\}/(v\sqrt{N\rho})+o(1)=o(1)$ after using $T_m/\sqrt m\le C_1\sqrt{L/N}$.
For $F_0R_{D,2}$, averaging over $l=0,\ldots,m-b_g-1$ with $\tau=(b_g+l)/m$ and $b_g=\lceil\rho m\rceil$ uses $m^{-1}\sum\tau^{-1}\le C\log(e/\rho)$ and $m^{-1}\sum\tau^{-\beta}\le C_\beta$ ($\beta\in\{1/2,3/4\}$) together with $\tau_0\ge\rho$ and $T_m/\sqrt m\le C_1\sqrt{L/N}$ to yield
\[
 C\frac{\sqrt L}{v\sqrt N}\bigl\{\ell\log(e/\rho)+\sqrt\ell\,Q^{3/2}h^{-1/2}+\sqrt{\ell/\rho}\,Q^2\bigr\}+o(1)=o(1),
\]
since $\log(e/\rho)\le C\{\log(2Q)+\log(1/u)\}$ makes the first term $O(\sqrt{A_N}\{1+\log(1/u)\}/u)=o(1)$ and the remaining terms $O(N^{-1/24}L^3+N^{-1/6}L^7)=o(1)$.
Restoring the finite scores via \eqref{s:copies}, transferring from the upper and lower smooth brackets to rectangle indicators, and applying Lemma~\ref{s:mass} at the Gaussian endpoint (at boundary cost $O(\Omega+u)$) establishes both the sampling comparison $\db(\La(\mathcal V),\La(\mathbf H))\to0$ and the unconditional comparison for $\mathcal V^*$.
Note also that when no finite scores are present ($F\equiv1$), \eqref{s:heatbound} directly yields the maximum-only comparison uniformly over deterministic translations of $W_0$.

\subsection{Conditional comparison and completion of Theorem~\texorpdfstring{\ref{main:joint}}{1}}\label{s:conditional}

For the conditional multiplier law, work with the smooth brackets $f=FP_{\max}=F(P)\varphi(\Lambda(Y))$ of Section~\ref{s:smooth}, where $\Lambda=L_\lambda$ acts on the signed multiplier sum $Y$ and $|\varphi^{(j)}|\le C/v^j$ ($j=1,2$).
Let $B_f=\E_\xi[f]$ and let $B_{f,-i}$ set observation $i$ to zero.
Writing $Y=Y_{-i}+w_i'$ with $w_i'=\xi_i(\tZ_i,-\tZ_i)/\sqrt{n_{g(i)}}$, put $d_i=\pi(Y_{-i})^\top w_i'$, $R_i=\Lambda(Y)-\Lambda(Y_{-i})-d_i$, and $b_i=\E_\xi[\pi(Y)^\top w_i']$, where $\pi=\nabla\Lambda$.
By convexity, $0\le\E_\xi R_i\le b_i$, and Taylor expansion in $(a_i,d_i)$ using \eqref{s:der} yields, simultaneously for all brackets $f$,
\[
 |B_f-B_{f,-i}|\le c_i
 =\min\left\{1,C\E_\xi\left(\frac{r\mx{a_i}^2}{h^2}+\frac{d_i^2}{v^2}\right)+\frac{Cb_i}{v}\right\}.
\]
To bound $\sum_{i=1}^{n_+}\E b_i^2$, split each signed unweighted entry of $(\tZ_i,-\tZ_i)$ in group $g$ at threshold $T=C_1\sqrt{\log n_g}$ into a bounded part $X'_{ij}$ ($|X'_{ij}|\le T$) and a tail remainder $R_{ij}$, writing $b_i=b_{i,\mathrm{bd}}+b_{i,\mathrm{tl}}$ accordingly.
For the bounded part in group $g$, holding the data fixed, any deterministic unit vector $\mathbf u\in\R^{n_g}$ ($\|\mathbf u\|_2=1$) satisfies
\[
 |\mathbf u^\top\mathbf b_{g,\mathrm{bd}}|
 =\left|n_g^{-1/2}\E_\xi\sum_{j=1}^{2d}\pi_j(Y)\sum_{i\in g}u_i\xi_i X'_{ij}\right|
 \le n_g^{-1/2}\E_\xi\max_{1\le j\le 2d}\left|\sum_{i\in g}u_i\xi_i X'_{ij}\right|
 \le CT\sqrt{\frac{\log(2d)}{n_g}},
\]
where the first inequality uses $\pi_j(Y)\ge0$ with $\sum_{j=1}^{2d}\pi_j(Y)=1$ inside $\E_\xi$, and the second uses that each $\sum_{i\in g}u_i\xi_i X'_{ij}$ is conditionally sub-Gaussian with variance proxy at most $T^2$ given the data.
Taking the supremum over $\|\mathbf u\|_2=1$ and squaring yields $\sum_{i\in g}b_{i,\mathrm{bd}}^2\le CT^2\log(2d)/n_g\le C\ell\log n_g/n_g$ deterministically.
For the tail part, applying Jensen's inequality to move the square inside $\E_\xi$ and bounding the convex combination over $\pi_j(Y)$ by $\max_{1\le j\le 2d}$ yields
\[
 \sum_{i\in g}\E b_{i,\mathrm{tl}}^2
 \le n_g^{-1}\E\Bigl(\max_{i\in g}\xi_i^2\Bigr)\cdot\E\Bigl(\max_{1\le j\le 2d}\sum_{i\in g}R_{ij}^2\Bigr)
 =O\!\left(\frac{\ell\log n_g}{n_g}\right),
\]
where the second expectation is bounded via coordinatewise exponential moments of $R_{ij}^2$ and the log-sum-exp inequality.
Summing over groups gives $\sum_{i=1}^{n_+}\E b_i^2\le C\ell L/N$, while $\E d_i^4\le C/n_{g(i)}^2$.
With $\min(1,x)^2\le x^{p_4/2}$ and \eqref{s:inc},
\begin{equation}\label{s:envelope}
 \sum_{i=1}^{n_+}\E c_i^2
 \le C\left\{N^{1-p_4/2}(\sqrt r\,J/h)^{p_4}+\frac{\ell^2}{Nu^4}+\frac{\ell^2L}{Nu^2}\right\}.
\end{equation}
For any collection of $m_0$ deterministic brackets, let $\mathcal F_i$ be the $\sigma$-field generated by the first $i$ observations and let $\Delta_i\in\R^{m_0}$ be the vector of Doob martingale differences $\E(B_f\mid\mathcal F_i)-\E(B_f\mid\mathcal F_{i-1})$.
Because $|B_f-B_{f,-i}|\le c_i$, we have $\mx{\Delta_i}\le\E(c_i\mid\mathcal F_i)+\E(c_i\mid\mathcal F_{i-1})$.
Setting $p_*=\max(2,\log(2m_0))$, the function $x\mapsto\frac12\|x\|_{p_*}^2$ is $(p_*-1)$-smooth in $\|\cdot\|_{p_*}$.
Because $\E(\Delta_i\mid\mathcal F_{i-1})=\mathbf0$, iterating the second-order smoothness bound along the filtration yields
\begin{equation}\label{s:doob}
 \E\max_f|B_f-\E B_f|^2
 \le\E\left\|\sum_{i=1}^{n_+}\Delta_i\right\|_{p_*}^2
 \le(p_*-1)m_0^{2/p_*}\sum_{i=1}^{n_+}\E\mx{\Delta_i}^2
 \le C\log(2m_0)\sum_{i=1}^{n_+}\E c_i^2.
\end{equation}
Placing a probability mesh of step $1/\lceil 2Ns\rceil$ on each marginal of $\mathbf H$ gives $\log(2m_0)\le Cs\log(2Ns)=O(L^2)$.
Multiplying \eqref{s:envelope} by $L^2$ gives $Z_N=\max_f|B_f-\E B_f|=o_{\PP}(1)$ since $L^2(\sqrt r/L^8)^{p_4}+N^{-1/3}L^6=o(1)$.
Rounding the $2s$ faces of any rectangle inward and outward to the nearest mesh points changes its reference probability by at most $2s/\lceil2Ns\rceil\le N^{-1}$, and sandwiching the mesh indicators by their upper and lower smooth brackets yields
\[
 \db(\La^*(\mathcal V^*),\La(\mathbf H))
 \le Z_N+\varepsilon_N+C(\Omega+u)+O(N^{-1})=o_{\PP}(1),
\]
where $\varepsilon_N=o(1)$ is the unconditional rectangle error for $\mathcal V^*$, establishing \eqref{s:oracle-goal}.

\paragraph{Marginal error bound for finite orders.}
Applying the finite-only comparison and \eqref{s:doob} to the union of the one-dimensional meshes gives $\log(2m_0)=O(L)$ and retains only the first term of \eqref{s:envelope}, yielding $CL(\sqrt r/L^8)^{p_4}=o(L^{-4})$.
Together with \eqref{s:finitecost} and Lemma~\ref{s:mass}, with probability tending to one, simultaneously over all $q\in\Q$, the oracle conditional Kolmogorov errors relative to $H_q$ satisfy
\begin{equation}\label{s:marg}
 \sup_x\bigl|\PP^*(P_q^*\le x)-\PP(H_q\le x)\bigr|\le C\omega_q(h)+CL^{-2},
\end{equation}
and the same bound holds whenever a coupling adds a displacement of at most $h$ outside an event of conditional probability at most $L^{-2}$.
In particular, $\sum_{q\in\Q}\{\omega_q(h)+L^{-2}\}=o(1)$.

\paragraph{Completion of Theorem~\ref{main:joint}.}
In the one-sample case ($G_0=1$, $n_+=n$, $\tZ_i=\mathbf X_i$, $c_I=\sqrt{n^q/(n)_q}$), rescaling each finite coordinate by $\sqrt{D_q}$ preserves rectangle distance.
Applying Lemma~\ref{s:mass} and Chebyshev's inequality at width $h$ to independent $\mathbf g_1,\ldots,\mathbf g_n\sim N_d(\mathbf0,\boldsymbol\Sigma)$ gives $\db(\La(\mathbf U^{\mathbf g}),\La(\widetilde{\mathbf H}))\le C\Omega+CQ^3/(nh^2)=o(1)$, where $\widetilde{\mathbf H}=((\sqrt{D_q}H_q)_{q\in\Q},H_\infty)$.
By the triangle inequality with \eqref{s:oracle-goal}, both claims in (\ref{m:core}) follow.
\qed

\section{Asymptotic Level of Algorithm~\texorpdfstring{\ref{alg:calib}}{1} and Proof of Proposition~\texorpdfstring{\ref{main:onesamp}}{2}}\label{sec:proof-prop2}

\subsection{Asymptotic level under data-dependent cutoffs}\label{s:level}

We first establish a general calibration lemma that converts joint rectangle approximations into asymptotic level $\alpha$ for Algorithm~\ref{alg:calib}, including two-sided odd orders.
We also record the elementary power bound used in Proposition~\ref{main:onesamp} and Theorem~\ref{main:lo}.

\begin{lemma}\label{s:lem-level}
List the $s=|\Q|+1$ orders as $q_1<\cdots<q_{s-1}$ and $q_s=\infty$, and let $\mathbf T_{\mathrm{signed}}=(T_1,\ldots,T_s)$ and $\mathbf T_{\mathrm{signed}}^*=(T_1^*,\ldots,T_s^*)$ be the corresponding signed observed and bootstrap score vectors (indexed by position $l\in\{1,\ldots,s\}$, with parity determined by $q_l$), and let $\mathbf H=(H_1,\ldots,H_s)$ be a reference vector with continuous marginals.
Suppose that under $H_0$, after positive deterministic rescaling of each coordinate,
\[
 \db(\La(\mathbf T_{\mathrm{signed}}),\La(\mathbf H))\to0,
 \qquad
 \db(\La^*(\mathbf T_{\mathrm{signed}}^*),\La(\mathbf H))\xrightarrow{\PP}0,
\]
and that there exist deterministic $\delta_l'\ge0$ with $\sum_{l=1}^s\delta_l'=o(1)$ such that the event
\[
 \sup_x\bigl|\PP^*(T_l^*\le x)-\PP(H_l\le x)\bigr|\le\delta_l'
 \qquad\text{for all }1\le l\le s
\]
holds with probability tending to one, where for at most two exceptional coordinates such as order one and the maximum we may take deterministic sequences $\delta_l'=o(1)$ upper-bounding $\db(\La^*(\mathbf T_{\mathrm{signed}}^*),\La(\mathbf H))$ with high probability.
If $s^2\log(2s)=o(B)$ and $\alpha\in(0,1)$ is fixed, then Algorithm~\ref{alg:calib} (with absolute values taken at odd orders) rejects $H_0$ with probability $\alpha+o(1)$.
\end{lemma}
\begin{proof}
By Proposition~\ref{prop:equiv}, Algorithm~\ref{alg:calib} produces the exact same decision as Algorithm~\ref{alg:cutoff}, and positive deterministic rescaling of each score and its draws leaves all decisions unchanged.
Work in the rescaled units.
Let $\widehat P$ be the empirical law of the $B$ conditionally independent bootstrap vectors $\mathbf T_{\mathrm{signed}}^{*(1)},\ldots,\mathbf T_{\mathrm{signed}}^{*(B)}$, with marginal CDFs $\widehat F_l$, and let $F_l$ be the CDF of $H_l$.
Conditional on the data, the Dvoretzky--Kiefer--Wolfowitz inequality and a union bound control $\max_l\sup_x|\widehat F_l(x)-\PP^*(T_l^*\le x)|$ by $O_{\PP}(\sqrt{\log(2s)/B})$, while the VC inequality for boxes in $\R^s$ (whose shatter coefficient on $2B$ points is at most $(2B+1)^{2s}$) gives $\db(\widehat P,\La^*(\mathbf T_{\mathrm{signed}}^*))\xrightarrow{\PP}0$ since $s\log(2B)/B\to0$.
Because $s\sqrt{\log(2s)/B}\to0$ and $\sum_l\delta_l'=o(1)$, there exist deterministic $\delta,\delta_1,\ldots,\delta_s\ge0$ with $\delta+\sum_{l=1}^s\delta_l=o(1)$ such that the event
\begin{equation}\label{s:good}
 \db(\widehat P,\La(\mathbf H))\le\delta,
 \qquad
 \sup_x|\widehat F_l(x)-F_l(x)|\le\delta_l\quad(1\le l\le s)
\end{equation}
has probability tending to one.

Now fold each odd-order coordinate by taking absolute values in the observed, bootstrap, and reference vectors.
For any $x\ge0$, $\{|y|\le x\}=\{-x\le y\le x\}$, so every lower orthant $\prod_{l=1}^s(-\infty,x_l]$ in the folded coordinates pulls back to a single rectangle (possibly empty) in the original signed coordinates.
Consequently, on \eqref{s:good}, the lower-orthant error for the folded vectors remains at most $\delta$, and each folded marginal CDF error is at most $2\delta_l$ (using $\widehat F_l(x)-\widehat F_l((-x)^-)$ and continuity of $F_l$ at $-x$).
Denote the folded reference coordinates and their continuous marginal CDFs by $\widetilde H_l$ and $\widetilde F_l$, and write $\epsilon_l=2\delta_l+1/B$.

For $t\in[0,1]$, put $b_l(t)=\widetilde F_l^{-1}(1-t)$ (with $b_l(0)=+\infty$, $b_l(1)=-\infty$) and define $R(t)=\PP(\exists\,l:\ \widetilde H_l>b_l(t))$.
Continuity of $\widetilde F_l$ gives $R(0)=0$, $R(1)=1$, $R(t)\ge t$, and $0\le R(t')-R(t)\le s(t'-t)$ for $t'\ge t$.
On \eqref{s:good}, for every $j\in\{0,\ldots,J_B\}$ and $t=j/B$, the cutoff $c_l(j)$ of Algorithm~\ref{alg:cutoff} satisfies
\[
 b_l(\min(1,t+\epsilon_l))\le c_l(j)\le b_l(\max(0,t-\epsilon_l)),
\]
because the folded empirical CDF is at least $1-t$ at $c_l(j)$ and its left limit is at most $1-t-1/B$.
Perturbing each marginal tail by $\epsilon_l$ changes the reference union probability by at most $\sum_{l=1}^s\epsilon_l$, so the empirical rejection fraction in \eqref{s:rule} lies within $\eta=\delta+\sum_{l=1}^s\epsilon_l=o(1)$ of $R(j/B)$ uniformly in $j$.

Setting $\widehat t=\widehat j/B$, we have $R(\widehat t)\le\alpha+\eta$.
If $\widehat j<J_B$, then $j=\widehat j+1$ fails \eqref{s:rule}, so $R(\widehat t)\ge R(\widehat t+1/B)-s/B>\alpha-\eta-s/B$.
If $\widehat j=J_B$, then $R(\widehat t)\ge\widehat t\ge\alpha-1/B$.
Hence $\widehat t$ lies in the deterministic interval $\{t\in[0,1]:|R(t)-\alpha|\le\eta+s/B\}$ with endpoints $t_-\le t_+$.
On \eqref{s:good}, the random rejection event of Algorithm~\ref{alg:cutoff} is therefore sandwiched between the two deterministic unions $\{\exists\,l:\ S_l>b_l((t_--\epsilon_l)_+)\}$ and $\{\exists\,l:\ S_l>b_l(\min(1,t_++\epsilon_l))\}$.
Their complements are rectangles in the original signed coordinates with reference probabilities $1-\alpha+o(1)$.
Applying $\db(\La(\mathbf T_{\mathrm{signed}}),\La(\mathbf H))\to0$ to both deterministic complements yields $\PP_{H_0}(\mathrm{reject})=\alpha+o(1)$.
\end{proof}

\paragraph{General consistency bound.}
For any coordinate $l\in\{1,\ldots,s\}$ of the folded score vector $\mathbf S$ and any deterministic threshold $x\in\R$, one bootstrap draw satisfies
\begin{equation}\label{s:pow-count}
 \PP(\text{no rejection})
 \le\PP(S_l\le x)+\frac{s}{\alpha}\PP(S_l^{*(1)}>x),
\end{equation}
where the second probability averages over both the data and multipliers.
Indeed, in Algorithm~\ref{alg:cutoff}, put $j_0=\lfloor\lfloor B\alpha\rfloor/s\rfloor$.
Because at most $j_0$ bootstrap draws strictly exceed $c_m(j_0)$ in each coordinate $m$, at most $sj_0\le\lfloor B\alpha\rfloor$ draws exceed any cutoff, so $\widehat j\ge j_0$ and $c_l(\widehat j)\le c_l(j_0)$.
If $S_l>x$ and the test fails to reject, then $c_l(j_0)\ge S_l>x$, so at least $j_0+1$ of the $B$ draws satisfy $S_l^{*(b)}>x$.
Applying Markov's inequality to their count and using $B/(j_0+1)\le s/\alpha$ proves \eqref{s:pow-count}.

\subsection{Proof of Proposition~\texorpdfstring{\ref{main:onesamp}}{2}}\label{s:prop2-proof}

\begin{proof}
Under $H_0$, $\widetilde{\mathbf X}_i=\boldsymbol\varepsilon_i$, so Theorem~\ref{main:joint} and \eqref{s:marg} verify all hypotheses of Lemma~\ref{s:lem-level}, yielding rejection probability $\alpha+o(1)$.

For consistency under a shift $\boldsymbol\Delta$, consider first the finite-order condition in (\ref{m:onesamp-snr}), namely $\max_{q\in\Q}|m_q|/\sqrt{\mathcal V_q+sD_q}\to\infty$.
Fix an order $q\in\Q$ attaining the maximum and put $C_{nq}=\binom nq$.
Writing $\widetilde{\mathbf X}_i=\boldsymbol\varepsilon_i+\boldsymbol\Delta$, for any subset $J\subseteq\{1,\ldots,n\}$ of size $r\in\{0,\ldots,q\}$ set
\[
 b_J=\sum_{j=1}^d\Delta_j^{q-r}\prod_{i\in J}\varepsilon_{ij},
 \qquad
 a_r=\E(b_J^2),
 \qquad
 c_r=\binom{n-r}{q-r},
\]
with $\Delta_j^0=1$ and the empty product equal to $1$.
For each $q$-subset $I$, its summand equals $\sum_{J\subseteq I}b_J$, and terms indexed by distinct subsets $J$ are orthogonal because the noise vectors are independent and centered.
Each $b_J$ appears $c_r$ times in $U_q$, whereas in $U_q^*$ distinct subsets $I$ are orthogonal over the multipliers.
Hence
\[
 \mathcal V_q=\sum_{r=1}^q V_{qr},
 \qquad
 V_{qr}=\frac{\binom nr c_r^2}{C_{nq}}a_r,
 \qquad
 \E_{\boldsymbol\Delta}\{(U_q^*)^2\}
 =\sum_{r=0}^q\binom qr a_r
 =\frac{m_q^2}{C_{nq}}+\sum_{r=1}^q\frac{V_{qr}}{c_r},
\]
using $\binom nr c_r=C_{nq}\binom qr$, $V_{qq}=D_q$, and $c_q=1$.
Because $c_r\ge n-q+1$ for $1\le r<q$, we obtain the exact signal-leakage bound
\begin{equation}\label{s:signal-leak}
 \E_{\boldsymbol\Delta}\{(U_q^*)^2\}
 \le D_q+\frac{\mathcal V_q-D_q}{n-q+1}+\frac{m_q^2}{\binom nq}.
\end{equation}
Setting $x=|m_q|/2$ in \eqref{s:pow-count} and applying Chebyshev's inequality (using $\big||U_q|-|m_q|\big|\le|U_q-m_q|$ at odd orders) together with \eqref{s:signal-leak} yields
\[
 \PP_{\boldsymbol\Delta}(\text{no rejection})
 \le\frac{4\mathcal V_q}{m_q^2}+\frac{4s}{\alpha m_q^2}\E_{\boldsymbol\Delta}\{(U_q^*)^2\}
 \le C_\alpha\left\{\frac{\mathcal V_q+sD_q}{m_q^2}+\frac{s}{\binom nq}\right\}
 =o(1),
\]
because $s\le Q+1=o(n)$ and $\binom nq\ge n$ for $1\le q\le Q$.

Under the maximum condition $\sqrt n\,\mx{\boldsymbol\Delta}/\sqrt{\ell\max_j\Sigma_{jj}}\to\infty$, set $t=\sqrt n\,\mx{\boldsymbol\Delta}$ and $\sigma_+=\max_j\sqrt{\Sigma_{jj}}$, so $t/(\sigma_+\sqrt\ell)\to\infty$.
Evaluating at a coordinate attaining $\mx{\boldsymbol\Delta}$, Chebyshev's inequality gives $\PP_{\boldsymbol\Delta}(M_0\le t/2)\le4\sigma_+^2/t^2\to0$.
For the bootstrap maximum,
\[
 M_0^*\le\mx{n^{-1/2}\sum_{i=1}^n\xi_i\boldsymbol\varepsilon_i}+t\left|\frac1n\sum_{i=1}^n\xi_i\right|.
\]
Each $\xi_i\varepsilon_{ij}/\sigma_+$ is uniformly sub-exponential by Assumption~\ref{ass:tail} and the sub-Gaussianity of $\xi_i$.
Bernstein's inequality and a union bound over $j=1,\ldots,d$ give
\[
 \PP_{\boldsymbol\Delta}(M_0^*>t/2)
 \le 2d\exp\bigl\{-c\min(t^2/\sigma_+^2,\sqrt n\,t/\sigma_+)\bigr\}+2\exp(-n/32)
 =o(1/s),
\]
since $\ell=o(n)$ and $s\le n$.
Applying \eqref{s:pow-count} at $x=t/2$ completes the proof.
\end{proof}

\section{Proof of Theorem~\texorpdfstring{\ref{main:lo}}{3}}\label{sec:proof-thm3}

Throughout this section, let $N=n$ and $n_e=n$ in one sample (part~(a)), and let $N=n_m=\min(n_1,n_2)$ and $n_e=n_1n_2/(n_1+n_2)$ in two samples (part~(b)), with $\ell=\log(2dN)$.
Let $\mathbf e_i$ denote the centered error vector of observation $i$ ($\boldsymbol\varepsilon_i$ in one sample, and $\boldsymbol\varepsilon_i$ or $\boldsymbol\eta_k$ in two samples).
Define the standardized inputs
\[
 \tZ_{ij}=a_{g(i)}\frac{e_{ij}}{\sigma_j},
 \qquad
 a_g=\begin{cases}
  1, & \text{one sample},\\
  \sqrt{n_e/n_1}, & \text{sample 1 of two samples},\\
  -\sqrt{n_e/n_2}, & \text{sample 2 of two samples}.
 \end{cases}
\]
With $z_i=\tZ_i/\sqrt{n_{g(i)}}$ as in Section~\ref{s:rows}, we have $\tS=\sum_i\Cov(z_i)=\mathbf R$ and $\tsig_j=1$.
Since $|a_g|\le1$ and $\min_j\sigma_j\ge c_0$, the sub-Gaussian tail assumption yields $\max_{1\le i\le n_+,\,1\le j\le d}\E\exp(\tZ_{ij}^2/(B_0/c_0)^2)\le2$.
For every deterministic $\mathbf u\in\R^d$, $\mathbf u^\top\tZ_i=\sum_j(a_{g(i)}u_j/\sigma_j)e_{ij}$, so the linear projection condition (\ref{ass:errors}) holds for $\tZ_i$ with the same $(p,K_0)$.
Lemma~\ref{lem:projection} then verifies \eqref{s:kernel} for all coordinate-product forms.
Write $\kappa_q=D_q^{-1}\sum_{j,l=1}^d|R_{jl}|^q$.
At even orders $\kappa_q=1$ and $D_q\ge d$.
At odd orders Assumption~\ref{ass:kappa} gives $\kappa_q\le C_0$ and hence $D_q\ge d/C_0>0$.
All hypotheses of Section~\ref{s:rows} therefore hold for the oracle scores $U_q$ and ideal population-centered bootstrap scores $U_q^*$ (defined at known scales $\sigma_j$ and known means, before dividing by $\sqrt{D_q}$).

\subsection{Cross-sample centering error under \texorpdfstring{$H_0$}{H0}}\label{s:center}

Let $T_q^{*,0}$ denote the feasible-centering bootstrap score at known population scales $\sigma_j$.
In one sample, $T_q^{*,0}=U_q^*$ identically.
In two samples, index the multipliers of sample~1 and sample~2 by $i\in\{1,\ldots,n_1\}$ and $n_1+k$ ($k\in\{1,\ldots,n_2\}$), respectively.
Take a uniformly random matching of $q$ ordered pairs $(I,J)$ independently of the data, and for any pooled $q$-subset $I'$ of $\{1,\ldots,n_1+n_2\}$, let $E_{I'}$ be the event that $I'$ contains one endpoint of each of the $q$ pairs.
If $I'$ contains $u$ indices from sample~1 and $v=q-u$ from sample~2, then $\PP(E_{I'})=q!/\{(n_1)_u(n_2)_v\}$.
Putting $\xi_A=\prod_{i\in A}\xi_i$, $Z(I')=\sqrt{q!}\,c_{I'}\sum_{j=1}^d\prod_{i\in I'}z_{ij}$, and $p_{AI'}=\PP(E_A\mid E_{I'})$, expanding the differences and multiplier sums in (\ref{m:boot}) separately gives
\[
 U_q^*=\sum_{|I'|=q}\xi_{I'}Z(I'),
 \qquad
 T_q^{*,0}=\sum_{|I'|=q}\sum_{|A|=q}p_{AI'}\xi_A Z(I').
\]
Since $p_{I'I'}=1$, the diagonal terms $A=I'$ reproduce $U_q^*$ exactly, while every term with $A\ne I'$ switches at least one multiplier to its cross-sample partner.
Conditional on $E_{I'}$, if $l$ first-sample endpoints and $k$ second-sample endpoints of $I'$ are switched to partners, those partners form independent uniform subsets in the complements of sizes $n_2-v$ and $n_1-u$, so
\[
 p_{AI'}=\frac{1}{\binom{n_2-v}{l}\binom{n_1-u}{k}}
\]
for feasible switches and zero otherwise.
Using the Beta-integral identity
\[
 \sum_{l=0}^u\frac{\binom ul}{\binom Ml}
 =(M+1)\int_0^1(1-x)^M\left(1+\frac{x}{1-x}\right)^u\dd x
 =\frac{M+1}{M-u+1}
 =1+\frac{u}{M-u+1}
\]
for $M\ge u$, summing $p_{AI'}^2$ over all $A$ yields
\begin{equation}\label{s:cross-mass}
 \sum_{|A|=q}p_{AI'}^2
 =\left(1+\frac{u}{n_2-q+1}\right)\left(1+\frac{v}{n_1-q+1}\right)
 =1+O(q/N).
\end{equation}
Because distinct multiplier sets $A$ are orthogonal over $\boldsymbol\xi$ and distinct observation sets $I'$ are orthogonal over the data, \eqref{s:cross-mass} and Lemma~\ref{s:mass} give
\begin{equation}\label{s:center-err}
 \E\bigl\{(T_q^{*,0}-U_q^*)^2\bigr\}
 =\sum_{|I'|=q}\E\{Z(I')^2\}\sum_{A\ne I'}p_{AI'}^2
 \le\frac{CqD_q}{N}.
\end{equation}

For the two-sample bootstrap maximum at population scales, centering each group $g$ at its sample mean subtracts $\overline{\tZ}_g\cdot n_g^{-1/2}\sum_{i\in g}\xi_i$ from the ideal multiplier sum, where $\overline{\tZ}_g=n_g^{-1}\sum_{i\in g}\tZ_i$.
Sub-Gaussianity gives $\E\mx{\overline{\tZ}_g}^2\le C\ell/n_g$, and independence of the multiplier sum (variance $n_g$) yields expected squared maximum-norm centering error at most $C\ell/N$.
The same calculation bounds the second moments of the population-scale observed and ideal bootstrap maxima by $C\ell$.

\subsection{Uniform control of deleted variances}\label{s:scales}

Write $v_{D,j}=V_{D,j}/\sigma_j^2$ for the standardized variance estimate after omitting deletion set $D$ ($|D|=q$ in one sample, or $q$ observations per group in two samples).
Let $\ell_g=\log(2dn_g)$.
By sub-Gaussianity and Bernstein's inequality, there is an event $\mathcal E_{\mathrm{sc}}$ of probability at least $1-CN^{-6}$ on which, simultaneously across all $g,j,q$ and all allowed deletions $D$, the largest squared entry in group $g$ is at most $C\ell_g$, the full empirical first and second moments lie within $C\sqrt{\ell_g/n_g}$ of their population values, and deleting at most $q$ observations changes them by at most $CQ\ell_g/n_g$.
Using $\ell_g/n_g\le\ell/N$, we obtain on $\mathcal E_{\mathrm{sc}}$:
\begin{equation}\label{s:scaleshigh}
 \max_{D,j,q}|v_{D,j}-1|\le C\bigl(\sqrt{\ell/N}+Q\ell/N\bigr)=o(1/Q).
\end{equation}

\begin{lemma}\label{s:anova}
For each fixed allowed deletion pattern $D$, there exists a bounded function $e_j$ of the retained observations of feature $j$ that agrees with $v_{D,j}^{-q/2}-1$ on $\mathcal E_{\mathrm{sc}}$ for all sufficiently large $N$.
Writing $e_j=\sum_S e_{j,S}$ for its orthogonal Hoeffding decomposition in the independent retained observations (including $S=\varnothing$), we have
\begin{equation}\label{s:anovaeq}
 \E(e_j^2)\le\frac{Cq^2}{N},
 \qquad
 \sum_S\binom{q+|S|}{q}\E(e_{j,S}^2)\le\frac{Cq^3}{N}.
\end{equation}
\end{lemma}
\begin{proof}
Let $m_g,r_g$ be the retained empirical first and second moments of $\tZ_{\cdot j}$ in group $g$ (with retained size $u_g=n_g-|D_g|$).
In the one-sample case, $v_{D,j}=r_1$.
In the two-sample case, $v_{D,j}=\sum_{g=1}^2 u_g(r_g-m_g^2)/(u_g-1)$.
Clip each $m_g$ to $[-2,2]$ and then clip the resulting $v_{D,j}-1$ to $[-1/(2q),1/(2q)]$, smoothing each clipping function by convolution with $q+2$ uniform densities of half-width $1/(128q^2)$ so that the smoothed clip equals the identity throughout the interior away from the endpoints by more than $(q+2)/(128q^2)$.
Applying $x\mapsto(1+x)^{-q/2}-1$ to the smoothed clipped error defines $e_j$ and ensures $e_j=v_{D,j}^{-q/2}-1$ on $\mathcal E_{\mathrm{sc}}$ for large $N$.

Write $u$ for the variance error after smoothing the group means but before the final clip $\chi$, and set $f(x)=(1+x)^{-q/2}-1$.
Each smoothed clip has first derivative bounded by $1$ and $k$th derivative bounded by $(128q^2)^{k-1}$, so by the product rule every mixed derivative of $u$ of order $1\le b\le q$ is bounded by $C^b q^{2(b-1)}$.
In Fa\`a di Bruno's partition formula for $(f\circ\chi)^{(a)}$ on $[-1/(2q),1/(2q)]$ (where $|f^{(k)}|\le(Cq)^k$), a partition into $k$ blocks contributes at most $(Cq)^k(Cq^2)^{a-k}$, and summing over at most $a^a\le q^a$ partitions gives $\|(f\circ\chi)^{(a)}\|_\infty\le(Cq^3)^a$.
Composing once more with $u$ bounds the $a$th partial derivatives of $e_j$ ($2\le a\le q$) by $q^a\max_{1\le k\le a}(Cq^3)^k(Cq^2)^{a-k}\le(Cq^4)^a\le(Cq^5)^a$, while the chain rule directly bounds first derivatives by $Cq$.
Evaluating at population moments leaves bias $O(q/N)$ from the unbiased divisors, while each empirical moment fluctuates in $L^2$ by $O(N^{-1/2})$, proving $\E(e_j^2)\le Cq^2/N$.

Let $\E_i$ integrate over observation $i$ and set $\partial_T=\prod_{i\in T}(1-\E_i)$.
Because $e_{j,S}=\partial_S\prod_{i\notin S}\E_i e_j$, orthogonality and Vandermonde's identity give
\[
 \sum_S\binom{q+|S|}{q}\E(e_{j,S}^2)
 =\sum_{a=0}^q\binom qa\sum_{|T|=a}\|\partial_T e_j\|_{L^2}^2.
\]
Expressing $\partial_T e_j$ as a conditional expectation of mixed replacement differences with independent copies in $T$ and applying the iterated fundamental theorem of calculus bounds $\|\partial_T e_j\|_{L^2}$ by the derivative bound times the product of independent moment-increment $L^2$ norms, each at most $C/n_{g(i)}$.
Since $\sum_i n_{g(i)}^{-2}\le 2/N$, the $a=1$ term is at most $Cq^3/N$, while the terms $a\ge2$ sum to at most $\sum_{a=2}^q(Cq^{11}/N)^a=O(q^{22}/N^2)=o(q^3/N)$.
This proves \eqref{s:anovaeq}.
\end{proof}

\subsection{Summation over coordinates and null conclusions of Theorem~\texorpdfstring{\ref{main:lo}}{3}}\label{s:lin-cancel}

Let $T_q^\circ$ and $T_q^{*,\circ}$ denote the leave-out observed and bootstrap scores computed with the bounded weight extensions $1+e_j$ of Lemma~\ref{s:anova}.
Adding repeated-index tuples and using $c_I\le C$ gives the positive semidefinite bound
\begin{equation}\label{s:schur}
 \sum_{|I|=q}q!c_I^2 S_I\preceq C\mathbf R^{\circ q}.
\end{equation}
In both one and two samples, expanding the observed score over active $q$-subsets $I$ of centered observations (after subtracting the common mean in two samples) leaves unused deletions that are uniform over the complements by symmetry.
Let $e_I$ be the extended weight-error vector averaged over those unused deletions.
Then $e_I$ is independent of the observations in $I$ and
\[
 T_q^\circ-U_q=\sqrt{q!}\sum_{|I|=q}c_I\sum_{j=1}^d e_{I,j}\prod_{i\in I}z_{ij}.
\]
Decomposing $e_I=\sum_{S\cap I=\varnothing}e_{I,S}$ orthogonally, each summand is centered in every observation of $I\cup S$, so distinct unions $I\cup S$ are orthogonal.
Because a fixed union $I\cup S$ admits at most $\binom{q+|S|}{q}$ choices of $I$, Cauchy--Schwarz within each union yields
\[
 \E\bigl\{(T_q^\circ-U_q)^2\bigr\}
 \le\sum_{|I|=q}q!c_I^2\tr(S_I W_I),
 \qquad
 W_I=\sum_{S\cap I=\varnothing}\binom{q+|S|}{q}\E(e_{I,S}e_{I,S}^\top).
\]
Padding unused projections by zero and defining the positive semidefinite functional $W(e)=\sum_S\binom{q+|S|}{q}\E(e_Se_S^\top)$, for any matching weights $\pi_D\ge0$ ($\sum_D\pi_D=1$) directionwise Jensen's inequality gives $W(\sum_D\pi_D e_D)\preceq\sum_D\pi_D W(e_D)$.
Since observations are iid within each group and every deletion pattern $D$ omits $q$ rows per group, every $W(e_D)$ equals a common matrix $W_{\mathrm{obs}}$ whose diagonal—and hence all absolute entries—are at most $Cq^3/N$ by Lemma~\ref{s:anova}.
Applying \eqref{s:schur} gives
\begin{equation}\label{s:obserr}
 \E\bigl\{(T_q^\circ-U_q)^2\bigr\}
 \le C\tr(\mathbf R^{\circ q}W_{\mathrm{obs}})
 \le\frac{C\kappa_q D_q q^3}{N}.
\end{equation}

For the bootstrap difference $T_q^{*,\circ}-T_q^{*,0}$, distinct active multiplier sets are orthogonal over $\boldsymbol\xi$.
In one sample, independence of each active set $I$ from its complement, the first bound in \eqref{s:anovaeq}, and \eqref{s:schur} directly give $\E\{(T_q^{*,\circ}-T_q^{*,0})^2\}\le C\kappa_q D_q q^2/N$.
In two samples, insert inside $Z(I')$ the weight error $e_{AI',j}$ averaged over matchings conditional on $E_A\cap E_{I'}$.
For $A=I'$, orthogonality over $A$ and the first bound of Lemma~\ref{s:anova} again yield $C\kappa_q D_q q^2/N$.
For $I'\ne A$ at fixed $A$, the projection argument of \eqref{s:obserr} with the same dominating matrix $W_{\mathrm{obs}}$ and \eqref{s:cross-mass} yields
\[
 \sum_{|I'|=q}q!c_{I'}^2\tr(S_{I'}W_{\mathrm{obs}})\sum_{A\ne I'}p_{AI'}^2
 \le\frac{C\kappa_q D_q q^4}{N^2}.
\]
Combining the two parts gives $\E\{(T_q^{*,\circ}-T_q^{*,0})^2\}\le C\kappa_q D_q q^2/N$ in both settings.

Putting together \eqref{s:center-err}, \eqref{s:obserr}, the bootstrap scale bound, and $\PP(\mathcal E_{\mathrm{sc}}^c)\le CN^{-6}$ (recall $\kappa_q\le C_0$ for all $q\in\Q$ by Assumption~\ref{ass:kappa}):
\begin{itemize}
\item For all finite orders $q\ge2$, the summed unconditional probability of a normalized perturbation exceeding $h$ is at most $C\{N^{-6}+Q^4/(Nh^2)\}=o(L^{-4})$, transferring both box convergence and the marginal bound \eqref{s:marg} to $(T_q,T_q^*)$ for $q\ge2$.
\item If $1\in\Q$, the normalized mean squared error of the bounded extension $(T_1^\circ,T_1^{*,\circ})$ relative to $(U_1,T_1^{*,0})$ is $O(1/N)$.
Combining width $N^{-1/3}$ and Chebyshev's inequality with $\PP(\mathcal E_{\mathrm{sc}}^c)\le CN^{-6}$ and the bounded density of $H_1\sim N(0,1)$ transfers the comparison to $(T_1,T_1^*)$ at cost $O(N^{-1/3})=o(1)$.
\item For the maxima $M$ and $M^*$, \eqref{s:scaleshigh} gives $|V_j^{-1/2}-\sigma_j^{-1}|\sigma_j=O(\sqrt{\ell/N})$ uniformly on $\mathcal E_{\mathrm{sc}}$, while the population-scale maxima have second moments $O(\ell)$.
Including the two-sample centering error, the probability of a perturbation exceeding $v$ is at most $O(N^{-6}+\ell^3/(Nu^2))=o(1)$.
\end{itemize}
Applying Markov's inequality for conditional probabilities and bracketing rectangles by widths $h$ and $v$ yields $\db(\La(\mathbf T/\sqrt{\mathbf D}),\La(\mathbf H))\to0$ and $\db(\La^*(\mathbf T^*/\sqrt{\mathbf D}),\La(\mathbf H))\xrightarrow{\PP}0$ (dividing each finite coordinate by $\sqrt{D_q}$).
For the full-sample Gaussian reference $\mathbf T^{\mathbf g}$ defined in Section~\ref{sec:plugin}, applying Lemma~\ref{s:mass} to the Gaussian sample ($\mathbf g_1,\ldots,\mathbf g_n$ in one sample, and $\mathbf g_1^X,\ldots,\mathbf g_{n_1}^X$ together with $\mathbf g_1^Y,\ldots,\mathbf g_{n_2}^Y$ in two samples) gives $\db(\La(\mathbf T^{\mathbf g}/\sqrt{\mathbf D}),\La(\mathbf H))\le C\Omega+CQ^3/(Nh^2)=o(1)$.
By the triangle inequality and scale invariance of $\db$, (\ref{m:box}) holds in both parts~(a) and~(b).
Finally, Lemma~\ref{s:lem-level} (using \eqref{s:marg} for $q\ge2$ and the joint error for order one and the maximum) establishes asymptotic level $\alpha+o(1)$ under $H_0$.

\paragraph{Two-sample unstandardized (Raw) cross-sample test.}
Retain the two-sample setup of Theorem~\ref{main:lo}(b), including its sub-Gaussian tail and linear projection assumptions on $\boldsymbol\varepsilon_1$ and $\boldsymbol\eta_1$, the contrast variance lower bound $\min_j\sigma_j\ge c_0$, $Q+2\le n_m$, and the dimension and order growth conditions \eqref{s:growth}, while replacing Assumption~\ref{ass:kappa} by raw nondegeneracy $D_q^{\mathrm{raw}}=\sum_{j,l=1}^d\Sigma_{jl}^q>0$ for every $q\in\Q$.
Omit all scale denominators $V_j(I,J)$ and $V_j$ from (\ref{m:two}) and (\ref{m:boot}) to form the feasible two-sample raw scores $\mathbf U_{\mathrm{raw}}=((U_{q,\mathrm{raw}})_{q\in\Q},M_0)$ with $M_0=\mx{\mathbf W}$ and their cross-sample bootstrap $\mathbf U_{\mathrm{raw}}^*=((U_{q,\mathrm{raw}}^*)_{q\in\Q},M_0^*)$ (using the cross-sample multipliers $w_{ik}$ in (\ref{m:swap})) with $M_0^*=\mx{\mathbf W^*}$, and likewise omit $\sigma_j$ from the two-sample Gaussian reference to define $\mathbf U_{\mathrm{raw}}^{\mathbf g}=((U_{q,\mathrm{raw}}^{\mathbf g})_{q\in\Q},M_0^{\mathbf g})$.
Under $H_0$, setting $\tZ_{ij}=a_{g(i)}e_{ij}/c_0$ (without dividing by feature-specific $\sigma_j$) satisfies every condition of Section~\ref{s:rows} with $\tS=\boldsymbol\Sigma/c_0^2$ and $\widetilde D_q=c_0^{-2q}D_q^{\mathrm{raw}}$, so the $c_0^{-q}$ scaling cancels identically after normalizing by $\widetilde D_q^{1/2}$, and the centering error bound \eqref{s:center-err} applies verbatim using $D_q^{\mathrm{raw}}$ without invoking the scale-estimation layer of Section~\ref{s:scales}.
Consequently, $\db(\La(\mathbf U_{\mathrm{raw}}),\La(\mathbf U_{\mathrm{raw}}^{\mathbf g}))\to0$ and $\db(\La^*(\mathbf U_{\mathrm{raw}}^*),\La(\mathbf U_{\mathrm{raw}}^{\mathbf g}))\xrightarrow{\PP}0$ under $H_0$, and for fixed $\alpha\in(0,1)$ with $s^2\log(2s)=o(B)$, Algorithm~\ref{alg:calib} has asymptotic level $\alpha+o(1)$.
Note that $D_q^{\mathrm{raw}}>0$ is distinct from Assumption~\ref{ass:kappa} on $\mathbf R$, and this null corollary does not automatically extend to the leave-out power condition (\ref{m:lo-snr}).

\subsection{Global consistency under location shifts}\label{s:lo-power}

Consider now location shifts with standardized shift $\theta_j=\sqrt{n_e}\,\Delta_j/\sigma_j$ and $t=\mx{\boldsymbol\theta}$.

\paragraph{Case 1: $t\ge 4\sqrt\ell$.}
Choose a deterministic coordinate $j$ attaining $|\theta_j|=t$.
Because the centered contrast at feature $j$ has variance $\sigma_j^2$, $|W_j|/\sigma_j\ge t-O_{\PP_{\boldsymbol\Delta}}(1)$.
In two samples, $V_j$ is translation invariant, so $\sqrt{V_j}/\sigma_j=1+o_{\PP_{\boldsymbol\Delta}}(1)$ by \eqref{s:scaleshigh}.
In one sample, the triangle inequality gives
\[
 \frac{\sqrt{V_j}}{\sigma_j}
 \le\left\{\frac1n\sum_{i=1}^n\frac{(\widetilde X_{ij}-\Delta_j)^2}{\sigma_j^2}\right\}^{1/2}+\frac{t}{\sqrt n}
 =1+o_{\PP_{\boldsymbol\Delta}}(1)+\frac{t}{\sqrt n}.
\]
Since $\ell=o(N)$ and $t/(1+t/\sqrt N)$ increases with $t$, we have $\PP_{\boldsymbol\Delta}(M>2\sqrt\ell)\to1$ in either setting.

For the bootstrap maximum $M^*$, conditional on the data, each nonzero summand $W_j^*/\sqrt{V_j}$ is a linear combination of the independent $1$-sub-Gaussian multipliers whose squared coefficients sum to exactly $1$ in one sample and to
\[
 \frac{n_e}{V_j}\left\{\frac{(n_1-1)\widehat\sigma_{X,j}^2(\varnothing)}{n_1^2}+\frac{(n_2-1)\widehat\sigma_{Y,j}^2(\varnothing)}{n_2^2}\right\}\le1
\]
in two samples.
Hence $W_j^*/\sqrt{V_j}$ is conditionally $1$-sub-Gaussian for every $j$ and every data realization, and a union bound gives
\[
 \PP^*(M^*>2\sqrt\ell)
 \le 2d\exp(-2\ell)
 =\frac{1}{2dN^2}
 =o(1/s).
\]
Averaging over the data and applying \eqref{s:pow-count} at $x=2\sqrt\ell$ proves $\PP_{\boldsymbol\Delta}(\mathrm{reject})\to1$.

\paragraph{Case 2: $t<4\sqrt\ell$ and the finite-order condition in (\ref{m:lo-snr}) holds.}
Let $U_q^{\boldsymbol\Delta}$ be the oracle score obtained by replacing each variance estimate in $T_q$ with $\sigma_j^2$, and set $\eta_q=m_q/\sqrt{D_q}$.
For $0\le r\le q$, let $\mathbf v_{qr}=(\theta_j^{q-r})_{j=1}^d$ (with $0^0=1$ and entrywise matrix powers satisfying $\mathbf R^{\circ 0}=\mathbf1\mathbf1^\top$) and define
\begin{align*}
 C_{qr}&=\frac{\binom qr}{(q-r)!\,D_q},
 & L_{qr}&=C_{qr}\mathbf v_{qr}^\top\mathbf R^{\circ r}\mathbf v_{qr},
 & L_q&=\sum_{r=1}^{q-1}L_{qr},\\
 \Pi_{qr}&=C_{qr}|\mathbf v_{qr}|^\top|\mathbf R|^{\circ r}|\mathbf v_{qr}|,
 & \Pi_q&=\sum_{r=0}^q \Pi_{qr}.
\end{align*}
Note that $\Pi_{q0}=(\sum_{j=1}^d|\theta_j|^q)^2/(q!D_q)=\bar m_q^2/(g_q^2D_q)$ and $\Pi_{qq}=\kappa_q\le C_0$.
Expanding $U_q^{\boldsymbol\Delta}$ by the number $r$ of noise factors gives, with $b_I=\prod_g n_g^{r_g(I)}/(n_g)_{r_g(I)}$,
\begin{equation}\label{s:mixpoly}
 \frac{U_q^{\boldsymbol\Delta}}{\sqrt{D_q}}
 =\frac{g_q}{\sqrt{q!D_q}}\sum_{r=0}^q(q)_r\sum_{|I|=r}b_I\sum_{j=1}^d v_{qr,j}\prod_{i\in I}z_{ij}.
\end{equation}
Because terms with distinct noise sets $I$ are orthogonal and $(q)_r^2/(q!r!)=\binom qr/(q-r)!$, the tuple calculation of Lemma~\ref{s:mass} yields
\begin{equation}\label{s:pow-var}
 \frac{\mathcal V_q}{D_q}=\frac{\var_{\boldsymbol\Delta}(U_q^{\boldsymbol\Delta})}{D_q}
 =g_q^2\{1+O(q^2/N)\}(1+L_q).
\end{equation}

Because $t<4\sqrt\ell$, the one-sample second-moment shift $\theta_j^2/n=O(\ell/n)=o(n^{-1/2})$ produces a squared bias of order $(q\theta_j^2/n)^2=O(q^2\ell^2/n^2)=o(q^2/n)$ in $e_j$, preserving \eqref{s:scaleshigh} and Lemma~\ref{s:anova} (while two-sample variances are translation invariant).
To unify the observed and two-sample bootstrap mixed-term weight errors at any degree $r\in\{0,\ldots,q\}$, write $B_{qr}=\diag(\mathbf v_{qr})$, $a_{qr}=g_q(q)_r/\sqrt{q!D_q}$, and $S_\varnothing=\mathbf1\mathbf1^\top$.
For any collection of multiplier index sets $A$ with deterministic matching weights $p_{AI}\ge0$ and extended weight error $e_{AI}$ averaged over compatible unused deletions given $(A,I)$, set $E_{r,A}=a_{qr}\sum_{|I|=r}b_I p_{AI}\sum_{j=1}^d v_{qr,j}e_{AI,j}\prod_{i\in I}z_{ij}$.
Holding $A$ fixed, applying the orthogonal Hoeffding decomposition of $e_{AI}$ over retained subsets $S\cap I=\varnothing$, grouping by $I\cup S$ (at most $\binom{r+|S|}{r}\le\binom{q+|S|}{q}$ choices of $I$), and using the directionwise Jensen bound of Section~\ref{s:lin-cancel} (yielding a shifted dominating matrix $W_{\mathrm{obs},\boldsymbol\Delta}$ with entrywise bound $Cq^3/N$) together with $r!\sum_{|I|=r}b_I^2S_I\preceq C\mathbf R^{\circ r}$ and $a_{qr}^2/r!=g_q^2C_{qr}$ yields
\[
 \sum_A\E(E_{r,A}^2)
 \le a_{qr}^2\sum_{|I|=r}b_I^2\left(\sum_A p_{AI}^2\right)\tr(S_I B_{qr}W_{\mathrm{obs},\boldsymbol\Delta}B_{qr})
 \le C\left(\sup_I\sum_A p_{AI}^2\right)\frac{q^3}{N}\Pi_{qr}.
\]
For the observed LO numerator in \eqref{s:mixpoly}, taking a single dummy index $A$ with $p_{AI}=1$ bounds each degree $r\ge1$ by $Cq^3\Pi_{qr}/N$, while the pure shift term ($r=0$) uses the first bound of Lemma~\ref{s:anova} and Jensen's inequality to yield $Cq^2\Pi_{q0}/N$.
Applying Cauchy--Schwarz over $1\le r\le q$ gives
\begin{equation}\label{s:pow-loobs}
 \frac{\E_{\boldsymbol\Delta}|T_q^\circ-U_q^{\boldsymbol\Delta}|^2}{D_q}
 \le\frac CN\bigl\{q^2\Pi_{q0}+q^4(\Pi_q-\Pi_{q0})\bigr\}.
\end{equation}
For the bootstrap scores under the shift:
\begin{itemize}
\item In one sample, write $l_0=q-r$ for the number of shift factors. For a fixed multiplier index set $I$, the deleted weight depends only on observations outside $I$, and distinct noise subproducts are orthogonal.
Retaining only shift-induced terms ($r<q$, where $l_0!\,n^{-l_0}\le 1/n$), the fixed-scale shift leakage divided by $D_q$ equals $\sum_{r=0}^{q-1}l_0!\,n^{-l_0}L_{qr}\le C(\eta_q^2/g_q^2+L_q)/n$, while the random scale-error second moment is bounded by $(Cq^2/n)\sum_{r=0}^q l_0!\,n^{-l_0}\Pi_{qr}\le (Cq^2/n)(\kappa_q+\Pi_q/n)$ in variance units.
\item In two samples, let $T_q^{*,\boldsymbol\Delta}$ and $T_q^{*,\mathrm{cen}}$ denote the shifted and central extended cross-sample scores coupled by the same errors and multipliers (sharing the exact same translation-invariant deleted variances).
For a term with $r<q$ noise factors in \eqref{s:mixpoly}, put $l_0=q-r$ and fix a noise set $I$ with group counts $u=|I\cap G_1|$ and $v=|I\cap G_2|$ ($u+v=r$), where $G_1,G_2$ denote the index sets of the two samples.
Conditional on assigning the $r$ noise endpoints to $r$ distinct pairs, let $p_{AI}$ be the probability that a random matching permits a specified $q$-set $A$ of multiplier indices (one per pair).
Put $t_1=|(I\setminus A)\cap G_1|$ and $t_2=|(I\setminus A)\cap G_2|$ for the switched noise endpoints, and let $a=|(A\setminus I)\cap G_1|-t_2$ count how many of the $l_0$ unoccupied pairs supply first-group multipliers ($0\le a\le l_0$).
Then $A$ chooses $t_2+a$ first-group indices outside $I$ and $t_1+l_0-a$ second-group indices outside $I$ uniformly in the complements, while assigning $a$ of the $l_0$ unoccupied slots to sample~1, so
\[
 p_{AI}=\frac{\binom{l_0}{a}}{\binom{n_1-u}{t_2+a}\binom{n_2-v}{t_1+l_0-a}}
 \qquad(0\le a\le l_0),
\]
and $p_{AI}=0$ otherwise.
Summing over the disjoint choices of $(t_1,t_2,a)$ and $A$ yields
\[
 \sum_{|A|=q}p_{AI}^2
 =\sum_{t_1=0}^{u}\sum_{t_2=0}^{v}\sum_{a=0}^{l_0}
  \frac{\binom{u}{t_1}\binom{v}{t_2}\binom{l_0}{a}^2}
       {\binom{n_1-u}{t_2+a}\binom{n_2-v}{t_1+l_0-a}}
 \le e^{Cq^2/N}l_0!\,n_e^{-l_0},
\]
where the inequality replaces falling factorials in the denominators by powers of $n_1,n_2$ at cost $e^{Cq^2/N}$, uses $(t_2+a)!\le a!\,q^{t_2}$ and $(t_1+l_0-a)!\le(l_0-a)!\,q^{t_1}$, and evaluates the three binomial sums via $n_1^{-1}+n_2^{-1}=n_e^{-1}$.
Now split $T_q^{*,\boldsymbol\Delta}-T_q^{*,\mathrm{cen}}$ into its fixed-scale shift part and its random LO weight-error part.
For each degree $r<q$, orthogonality across distinct multiplier sets $A$ together with the bound on $\sum_A p_{AI}^2$ and \eqref{s:schur} bounds the normalized second moment of the fixed-scale part by $Cl_0!\,n_e^{-l_0}L_{qr}$ (with $L_{q0}=\eta_q^2/g_q^2$), while the unified projection bound above yields $Cl_0!\,n_e^{-l_0}q^3\Pi_{qr}/N$ for the weight-error part.
Applying Minkowski's inequality across $0\le r\le q-1$ and using $\sum_{l_0=1}^q\sqrt{l_0!\,n_e^{-l_0}}\le CN^{-1/2}$ (since $q\le Q=o(N)$) yields
\begin{equation}\label{s:cross-alt}
 \frac{\E|T_q^{*,\boldsymbol\Delta}-T_q^{*,\mathrm{cen}}|^2}{D_q}
 \le\frac CN\left(\eta_q^2+L_q+\frac{q^3}{N}\Pi_q\right).
\end{equation}
\end{itemize}
Combining these bounds with the null variance bounds of Section~\ref{s:lin-cancel} yields, in both one and two samples,
\begin{equation}\label{s:pow-loboot}
 \frac{\E_{\boldsymbol\Delta}|T_q^{*,\circ}|^2}{D_q}
 \le C\left(1+\frac{q^2\kappa_q+\eta_q^2+L_q}{N}+\frac{q^3\Pi_q}{N^2}\right).
\end{equation}

Now choose $q\in\Q$ maximizing $|m_q|/\sqrt{\mathcal V_q+sD_q+(q^2/N)\bar m_q^2}$.
Because $g_q$ is uniformly bounded away from zero under \eqref{s:growth}, (\ref{m:lo-snr}) and \eqref{s:pow-var} imply $(s+L_q)/\eta_q^2\to0$ and $q^2\Pi_{q0}/(N\eta_q^2)\to0$.
For $1\le r\le q$ and $\Pi_{q0}>0$, H\"older's inequality over feature pairs $(j,l)$ and the weighted AM--GM inequality yield
\[
 \Pi_{qr}
 \le\binom qr\frac{(q!)^{1-r/q}}{(q-r)!}\Pi_{q0}^{1-r/q}\kappa_q^{r/q}
 \le\binom qr\left(\frac{e}{q^3}\right)^r(\Pi_{q0}+q^{3q}\kappa_q),
\]
using $(q)_r/(q!)^{r/q}\le e^r$.
Summing over $1\le r\le q$ gives $\Pi_q-\Pi_{q0}\le Cq^{-2}(\Pi_{q0}+q^{3q}\kappa_q)$, where $q^{3q}\le N^{1/2+o(1)}$ under \eqref{s:growth}.
Substituting this into \eqref{s:pow-loobs} and \eqref{s:pow-loboot} gives
\[
 \frac{\E_{\boldsymbol\Delta}|T_q^\circ-U_q^{\boldsymbol\Delta}|^2}{D_q}
 \le\frac{Cq^2\Pi_{q0}}{N}+o(1)=o(\eta_q^2),
 \qquad
 \frac{s\,\E_{\boldsymbol\Delta}|T_q^{*,\circ}|^2}{D_q}=o(\eta_q^2),
\]
using $sq^3\Pi_{q0}/N^2=(sq/N)(q^2\Pi_{q0}/N)$ and $sq/N=o(1)$.
Consequently, $T_q-m_q=o_{\PP_{\boldsymbol\Delta}}(|m_q|)$ (since $\PP(\mathcal E_{\mathrm{sc}}^c)=O(N^{-6})=o(1/s)$), so the folded score ($|T_q|$ at odd orders, or $T_q$ at even orders where $m_q\ge0$) exceeds $|m_q|/2$ with probability tending to $1$, while $\PP_{\boldsymbol\Delta}(|T_q^*|>|m_q|/2)=o(1/s)$ by Markov's inequality.
Applying \eqref{s:pow-count} at $x=|m_q|/2$ completes the proof of Theorem~\ref{main:lo}.
\qed

\section{Proof of Proposition~\texorpdfstring{\ref{main:fail}}{4}}\label{sec:proof-prop4}

\begin{proof}
Set $\tau=t^2$, $\bar s=(1+\tau)/2$, $W_j=\sqrt{n/2}\,(\overline X_j-\overline Y_j)$, and $V_j=\{\widehat\sigma_{X,j}^2(\varnothing)+\widehat\sigma_{Y,j}^2(\varnothing)\}/2$.
Write $T_L=T_2$ for the observed LO quadratic score, $T_F$ for the same average with each $V_j(I,J)$ replaced by $V_j$, and $T_L^*,T_F^*$ for their cross-sample bootstraps.
Let $T_{\mathrm u}^*$ and $T_{\mathrm c}^*$ denote the bootstrap quadratics with LO denominators obtained by replacing each difference by $\xi_i^X X_{ij}-\xi_k^Y Y_{kj}$ and $\xi_i^X(X_{ij}-\overline X_j)-\xi_k^Y(Y_{kj}-\overline Y_j)$, respectively.
Put $A_X=n^{-1/2}\sum_{i=1}^n\xi_i^X$ and $A_Y=n^{-1/2}\sum_{k=1}^n\xi_k^Y$.

\emph{Part~(b): proposed cross-sample LO.}
Both $T_L$ and $T_L^*$ are invariant under a common location shift.
The centered observations satisfy all conditions of Theorem~\ref{main:lo}(b) with $\mathbf R=\mathbf I_d$ and $D_2=d$, since $\log d=O(\log n)$.
For the Gaussian reference, $H_2=(2d)^{-1/2}\sum_{j=1}^d(G_j^2-1)\Rightarrow N(0,1)$ by the independent-coordinate CLT, so by Theorem~\ref{main:lo}(b), $T_L/\sqrt d\Rightarrow N(0,1)$ and the conditional CDF of $T_L^*/\sqrt d$ converges uniformly in probability to $\Phi$.
As $B\to\infty$, the Dvoretzky--Kiefer--Wolfowitz inequality yields the same uniform convergence for the conditional empirical CDF, so its $95$th percentile converges in probability to $\Phi^{-1}(0.95)$ and the rejection probability tends to $0.05$.

\emph{Part~(a): separate weighting.}
For any lists $I,J$ of length two, $2(n-3)V_j(I,J)\sim\chi_{n-3}^2+\tau\chi_{n-3}^{\prime 2}$ with independent components, and by Gaussian independence of sample means and sample variances it is jointly independent of the four deleted observations and the two retained means (hence also of the residuals entering that product).
For large $n$, $b_n=\E\{V_j(I,J)^{-1}\}=1/\bar s+O(n^{-1})$ and $\E\{V_j(I,J)^{-2}\}=O(1)$.
Conditional on the multipliers, the uncentered product has mean $(\xi_i^X-\xi_k^Y)(\xi_{i'}^X-\xi_{k'}^Y)$ before dividing by $V_j(I,J)$, whereas the group-centered product has mean $-(\xi_i^X\xi_{i'}^X+\tau\xi_k^Y\xi_{k'}^Y)/n$ because distinct residuals within a sample have covariances $-1/n$ and $-\tau/n$, respectively.
Averaging over all ordered lists with $n_e=n/2$ gives
\begin{align*}
 \frac{\E(T_{\mathrm u}^*\mid\boldsymbol\xi)}{d}
 &=\frac{b_n}{2\sqrt2}\left\{\frac{n}{n-1}(A_X^2+A_Y^2-2)-2A_XA_Y\right\},\\
 \frac{n\,\E(T_{\mathrm c}^*\mid\boldsymbol\xi)}{d}
 &=\frac{b_n n}{2\sqrt2(n-1)}\bigl\{(1-A_X^2)+\tau(1-A_Y^2)\bigr\}.
\end{align*}
For either score, each feature sums $O(n^2)$ distinct sign pairs, each appearing in $O(n^2)$ lists of weight $O(n^{-3})$ whose summands have bounded second moments, so sign-pair orthogonality yields a bounded unconditional second moment per feature.
Conditional on $\boldsymbol\xi$, features are independent, so $\E\{|T^*-\E(T^*\mid\boldsymbol\xi)|^2\}=O(d)$ for $T^*\in\{T_{\mathrm u}^*,T_{\mathrm c}^*\}$.
Since $d/n^2\to\infty$,
\[
 \frac{T_{\mathrm u}^*}{d}
 =\frac{(A_X-A_Y)^2/2-1}{\sqrt2\,\bar s}+o_{\PP}(1),
 \qquad
 \frac{nT_{\mathrm c}^*}{d}
 =\frac{(1-A_X^2)+\tau(1-A_Y^2)}{2\sqrt2\,\bar s}+o_{\PP}(1).
\]
By Markov's inequality on the conditional remainders and $(A_X,A_Y)\Rightarrow(K_X,K_Y)\sim N_2(\mathbf0,\mathbf I_2)$, the conditional laws of $T_{\mathrm u}^*/d$ and $nT_{\mathrm c}^*/d$ converge in probability to the laws of $(K^2-1)/(\sqrt2\,\bar s)$ (where $K=(K_X-K_Y)/\sqrt2\sim N(0,1)$) and $H_\tau=\{(1-K_X^2)+\tau(1-K_Y^2)\}/(2\sqrt2\,\bar s)$, respectively.
Because $\PP(K^2>1)=2\Phi(-1)\approx0.3173>0.05$ and $\PP(H_\tau>0)\ge\PP(|K_X|<1,|K_Y|<1)=\{2\Phi(1)-1\}^2\approx0.466>0.05$, both continuous limiting laws have strictly positive $95$th percentiles, to which the empirical $95$th percentiles converge in probability as $B\to\infty$.
Since $T_L=O_{\PP}(\sqrt d)$ and $d/n^2\to\infty$, both $T_L/d\xrightarrow{\PP}0$ and $nT_L/d\xrightarrow{\PP}0$, so either test rejects with probability tending to $0$.

\emph{Part~(c): full-sample standardization.}
Suppressing $j$, expanding the average of $(X_i-Y_k)(X_{i'}-Y_{k'})$ over ordered distinct pairs yields $(\overline X-\overline Y)^2-\{\widehat\sigma_X^2(\varnothing)+\widehat\sigma_Y^2(\varnothing)\}/n=(2/n)(W^2-V)$.
Dividing by $V$ and multiplying by $(n/2)/\sqrt2$ gives the exact identity
\[
 T_F=\frac{1}{\sqrt2}\sum_{j=1}^d\left(\frac{W_j^2}{V_j}-1\right).
\]
Under Gaussianity, $W_j\sim N(0,\bar s)$ is independent of $V_j$, and $2(n-1)V_j\sim\chi_{n-1}^2+\tau\chi_{n-1}^{\prime 2}$.
Setting $h_j=V_j/\bar s-1$, we have $\E h_j=0$, $\E h_j^2=c_t/(n-1)$ with $c_t=2(1+\tau^2)/(1+\tau)^2\ge1$, $\E h_j^3=O(n^{-2})$, $\E h_j^8=O(n^{-4})$, and bounded inverse moments of $V_j$ for large $n$.
Expanding $(1+h_j)^{-1}=1-h_j+h_j^2-h_j^3+h_j^4/(1+h_j)$ yields
\[
 \beta_n:=\bar s\,\E(V_j^{-1})-1=\frac{c_t}{n}+O(n^{-2}),
 \qquad
 \E\!\left(\frac{W_j^2}{V_j}-1\right)=\beta_n .
\]
With $Z_j=W_j/\sqrt{\bar s}$ and $G_{2,d}=(2d)^{-1/2}\sum_{j=1}^d(Z_j^2-1)$, independence across features and $\|(W_j^2/V_j-1)-(Z_j^2-1)\|_{L^2}=O(n^{-1/2})$ give
\[
 \frac{T_F}{\sqrt d}=G_{2,d}+\sqrt{\frac d2}\,\beta_n+o_{\PP}(1),
\]
so $T_F/(d/n)\xrightarrow{\PP}c_t/\sqrt2>0$ whenever $d/n^2\to\infty$.
In the cross-sample bootstrap $T_F^*$, exchangeability across observations gives the common expectation $(2/n)\beta_n$ for every ordered pair $(X_{ij}-Y_{kj})(X_{i'j}-Y_{k'j})/V_j$.
Averaging $(\xi_i^X+\xi_k^Y)(\xi_{i'}^X+\xi_{k'}^Y)$ over ordered pairs yields
\[
 \frac{\E(T_F^*\mid\boldsymbol\xi)}{d}
 =\frac{\beta_n}{\sqrt2}\left(\frac{A_X^2+A_Y^2-2}{n-1}+\frac{2A_XA_Y}{n}\right).
\]
Conditional on $\boldsymbol\xi$, the feature contributions $f_j^*$ are independent with $\E\{(f_1^*)^2\}=O(1)$ by the sign-pair orthogonality bound of Part~(a) and bounded Gaussian inverse moments of $V_j$, so
\[
 \E\{(T_F^*)^2\}
 =d\,\E\{(f_1^*)^2\}+2d(d-1)\beta_n^2\left\{\frac{1}{n(n-1)}+\frac{1}{n^2}\right\}
 =O\!\left(d+\frac{d^2}{n^4}\right).
\]
Because $d/n^2\to\infty$, applying \eqref{s:pow-count} to order two at $x=c_t d/(4n)$ gives, for any fixed $s=|\Q|+1$ with $2\in\Q$,
\[
 \PP(\text{no rejection})
 \le\PP\!\left(T_F\le\frac{c_t d}{4n}\right)
  +\frac{s}{\alpha}\frac{16n^2}{c_t^2 d^2}\E\{(T_F^*)^2\}
 =o(1)+O\!\left(\frac{n^2}{d}+\frac{1}{n^2}\right)=o(1).
\]
Thus both the standalone quadratic test and any fixed-order joint test in Algorithm~\ref{alg:calib} containing order two reject with probability tending to $1$.
\end{proof}

\section{Proof of Theorem~\texorpdfstring{\ref{main:sep}}{5}}\label{sec:proof-thm5}

\begin{proof}
Here $\widetilde{\mathbf X}_i=\boldsymbol\theta/\sqrt n+\boldsymbol\varepsilon_i$ with $\boldsymbol\varepsilon_i\stackrel{\mathrm{iid}}{\sim}N_d(\mathbf0,\mathbf R)$, where $R_{jj}=1$ and $R_{jl}=\rho=d^{-1/q_0}$ for $j\ne l$, $d=n^2$, $k=\lfloor d^{3/4}\rfloor$, and $a=d^{-\delta}$ with $\delta=(4q_0+2)^{-1}$.
Gaussian vectors satisfy Assumption~\ref{ass:tail} and the linear projection condition (\ref{ass:errors}) at $p=4$, so $\gamma=1/4$ and $2\gamma/3=1/6$.
Hence $d=n^2$ and $Q\le\log n/(6\log\log n)$ satisfy \eqref{s:growth} (Theorem~\ref{main:joint}).

Set $q_*=\max(2q_0,3)$, $D_q=d\{1+(d-1)\rho^q\}$, and $b_q=k^2a^{2q}/D_q$.
Then $\eta_q^2=\frac{(n)_q}{n^q q!}b_q\le b_q/q!$ for every $q\in\Q$, and $\eta_{q_0}^2\sim b_{q_0}/q_0!$ because $q_0$ is fixed.
For $q<q_*$, the exponent of $b_q$ on the $d$ scale is
\[
 \tfrac32-2q\delta-\max(1,2-q/q_0).
\]
This exponent increases with slope $1/q_0-2\delta>2\delta$ up to $q=q_0$, where it equals $\tfrac12-2q_0\delta=\delta$, and decreases with slope $-2\delta$ for $q>q_0$.
Because $1/q_0>4\delta$ for every integer $q_0\ge1$, we have $b_{q_0}\asymp d^\delta$ and $b_q\le Cd^{-\delta}$ for every integer $q<q_*$ with $q\ne q_0$.
For $q\ge q_*$, since $a=d^{-\delta}<1$,
\[
 b_q\le d^{1/2}a^{2q_*}=d^{1/2-2q_*\delta}\le d^{-3/10},
\]
as $1/2-2q_*\delta$ equals $-1/2$ for $q_0=1$, $-3/10$ for $q_0=2$, and $(1-2q_0)\delta\le-5/14$ for $q_0\ge3$.

Next, let $L_q=\sum_{r=1}^{q-1}L_{qr}$ with $L_{qr}=\frac{\binom qr}{(q-r)!D_q}\mathbf v_{qr}^\top\mathbf R^{\circ r}\mathbf v_{qr}$ and $v_{qr,j}=\theta_j^{q-r}$.
Separating diagonal and off-diagonal entries of $\mathbf R^{\circ r}$ gives $\mathbf v_{qr}^\top\mathbf R^{\circ r}\mathbf v_{qr}\le ka^{2(q-r)}+k^2a^{2q}(\rho/a^2)^r$.
Since $D_q\ge d$ and $(q-r)!\ge1$,
\[
 L_q\le\frac kd\bigl\{(1+a^2)^q-1\bigr\}+b_q\bigl\{(1+\rho/a^2)^q-1\bigr\}
 \le Cq\left(d^{-1/4}a^2+b_q\frac{\rho}{a^2}\right),
\]
using $Qa^2\to0$ and $Q\rho/a^2=Qd^{-(1/q_0-2\delta)}\to0$.
Since $\rho/a^2\le d^{-2\delta}$, we obtain $L_{q_0}\le Cq_0(d^{-1/4}a^2+d^{-\delta})\to0$, $L_q\le Cd^{-\delta}$ for all $q<q_*$ with $q\ne q_0$, and $L_q\le Cq(d^{-1/4}a^2+d^{-3/10})$ for all $q\ge q_*$.

\emph{Case 1: $q_0\in\Q$.}
Substituting $\boldsymbol\Delta=\boldsymbol\theta/\sqrt n$ into the variance decomposition in Section~\ref{s:prop2-proof} gives $V_{qr}/D_q=\{(n-r)_{q-r}/n^{q-r}\}L_{qr}$ for $1\le r<q$ and $V_{qq}=D_q$, hence $\mathcal V_q/D_q\le 1+L_q$.
Hence $\mathcal V_{q_0}\le D_{q_0}(1+L_{q_0})=O(D_{q_0})$, and since $s\le Q+1=O(\log n)$,
\[
 \frac{|m_{q_0}|}{\sqrt{\mathcal V_{q_0}+sD_{q_0}}}
 \gtrsim\frac{|\eta_{q_0}|}{\sqrt s}
 \asymp\frac{d^{\delta/2}}{\sqrt{s\,q_0!}}\to\infty.
\]
Proposition~\ref{main:onesamp} therefore gives $\PP_{\boldsymbol\theta}(\mathrm{reject})=1-o(1)$.

\emph{Case 2: $q_0\notin\Q$.}
Couple the shifted observed and bootstrap vectors $\mathbf U(\widetilde{\mathbf X})$ and $\mathbf U^*(\widetilde{\mathbf X})$ to the null vectors $\mathbf U(\boldsymbol\varepsilon)$ and $\mathbf U^*(\boldsymbol\varepsilon)$ using the same errors $\boldsymbol\varepsilon_i$ and multipliers $\boldsymbol\xi$.
Expanding by noise degree as in Section~\ref{s:prop2-proof} (dropping the $r=q$ pure-noise term) gives, for every $q\in\Q$,
\[
 \E\!\left\{\left(\frac{U_q(\widetilde{\mathbf X})-U_q(\boldsymbol\varepsilon)}{\sqrt{D_q}}\right)^2\right\}
 \le\eta_q^2+L_q,
 \qquad
 \E\!\left\{\left(\frac{U_q^*(\widetilde{\mathbf X})-U_q^*(\boldsymbol\varepsilon)}{\sqrt{D_q}}\right)^2\right\}
 \le\frac{\eta_q^2}{\binom nq}+\frac{L_q}{n-q+1}
 \le\frac{\eta_q^2+L_q}{n-q+1}.
\]
Set $w_q=d^{-\delta/4}$ for $q<q_*$ and $w_q=d^{-1/8}$ for $q\ge q_*$.
For the observed finite scores, Chebyshev's inequality yields
\[
 \sum_{q\in\Q}\PP\!\left(\frac{|U_q(\widetilde{\mathbf X})-U_q(\boldsymbol\varepsilon)|}{\sqrt{D_q}}>w_q\right)
 \le Cq_*d^{-\delta/2}+Cd^{1/4}\bigl(Q^2d^{-3/10}+Q^2d^{-1/4}a^2\bigr)
 =o(1).
\]
By \eqref{s:top}, the boundary probability of the Gaussian reference $\mathbf H$ across all finite margins at widths $w_q$ is at most
\[
 \sum_{q\in\Q}C\sqrt q\,w_q^{1/q}
 \le C'q_*^{3/2}d^{-\delta/(4q_*)}+C'Q^{3/2}\exp\!\left(-\frac{\log d}{8Q}\right)
 =o(1),
\]
because $Q\le\log n/(6\log\log n)=\log d/(12\log\log n)$ implies $\exp\{-(\log d)/(8Q)\}\le(\log n)^{-3/2}$.
For the bootstrap finite scores, the additional $(n-q+1)^{-1}$ factor makes the summed exceedance probability at widths $w_q$ at most $O(n^{-1})=o(L^{-4})$, so by Markov's inequality the conditional exceedance probability is $o_{\PP}(L^{-2})$, preserving both the conditional box comparison and the summed marginal bound $\sum_{q\in\Q}\delta_q'=o(1)$ from \eqref{s:marg} (using width $\max(h,w_q)$ at each $q\in\Q$).
For the maxima, $|M_0(\widetilde{\mathbf X})-M_0(\boldsymbol\varepsilon)|\le a$ deterministically and $\E\{|M_0^*(\widetilde{\mathbf X})-M_0^*(\boldsymbol\varepsilon)|^2\}\le a^2/n$.
Because $a\sqrt{\log(2d)}=d^{-\delta}\sqrt{\log(2d)}\to0$, Nazarov's inequality \citep{Nazarov} bounds the boundary cost of both maxima by $o(1)$.

Combining these perturbation bounds with Theorem~\ref{main:joint} for $(\mathbf U(\boldsymbol\varepsilon),\mathbf U^*(\boldsymbol\varepsilon))$ shows that the shifted pair $(\mathbf U(\widetilde{\mathbf X}),\mathbf U^*(\widetilde{\mathbf X}))$ still satisfies the null rectangle approximations and marginal error bounds relative to $\mathbf H$ in Lemma~\ref{s:lem-level}.
Applying Lemma~\ref{s:lem-level} therefore yields $\PP_{\boldsymbol\theta}(\mathrm{reject})=\alpha+o(1)$.
\end{proof}

\section{Proof of Theorem~\texorpdfstring{\ref{main:moving}}{6}}\label{sec:proof-thm6}

\begin{proof}
Here $\boldsymbol\Sigma=\mathbf I_d$ (so $D_q=d$ for every $q\in\Q$), $d>n\to\infty$, $k=\lfloor\sqrt d\,e^{-w}\rfloor$ coordinates of $\boldsymbol\theta$ have magnitude $a>0$ with arbitrary signs (denote their support by $\mathcal S_0$), $w\to\infty$, $w=o(\log d)$, $a^2\le Cw$, and \eqref{s:growth} holds with $N=n$.
Set $\ell_d=\log d$ and $e_q=g_q ka^q/\sqrt{d\,q!}$, where $g_q=\sqrt{(n)_q/n^q}$, so $|\eta_q|\le e_q$ with equality at even $q$.
Since $d>n$, \eqref{s:growth} gives $Q=O(\log n/\log\log n)=o(\ell_d)$.

\paragraph{Step 1: Mixed variance and signal-leakage bounds.}
Under $\boldsymbol\Sigma=\mathbf I_d$, the mixed variance $L_q=\sum_{r=1}^{q-1}L_{qr}$ takes the form
\[
 L_q=\frac kd\sum_{l=1}^{q-1}\binom ql\frac{a^{2l}}{l!}.
\]
Because $k/d\le d^{-1/2}e^{-w}$, $a^2\le Cw$, and $e^{-w}w^l/l!\le1$ for all $l\ge0$,
\[
 L_q\le d^{-1/2}\sum_{l=1}^{q-1}\binom ql C^l\le d^{-1/2}(1+C)^q\le d^{-1/2+o(1)}
\]
uniformly over $q\in\Q$, since $Q=o(\ell_d)$.
Similarly, using $e^{-2w}(2w)^q/q!\le1$,
\[
 e_q^2\le\frac{k^2a^{2q}}{d\,q!}\le e^{-2w}\frac{(Cw)^q}{q!}\le(C/2)^q\le(C/2+1)^Q=n^{o(1)},
\]
because $Q=O(\log n/\log\log n)$.
At order one, $|\eta_1|\le e_1\le ka/\sqrt d\le e^{-w}\sqrt{Cw}=o(1)$.

Couple the shifted observed and bootstrap vectors $\mathbf U(\widetilde{\mathbf X})$ and $\mathbf U^*(\widetilde{\mathbf X})$ to the null vectors $\mathbf U(\boldsymbol\varepsilon)$ and $\mathbf U^*(\boldsymbol\varepsilon)$ using the same errors and multipliers.
For every $q\in\Q$, substituting $\boldsymbol\Delta=\boldsymbol\theta/\sqrt n$ into the noise-degree expansion of Section~\ref{s:prop2-proof} (where $V_{qr}/D_q=\{(n-r)_{q-r}/n^{q-r}\}L_{qr}\le L_{qr}$ for $1\le r<q$) gives
\[
 \E\!\left\{\left(\frac{U_q(\widetilde{\mathbf X})-U_q(\boldsymbol\varepsilon)}{\sqrt d}-\eta_q\right)^2\right\}
 \le L_q\le d^{-1/2+o(1)},
\]
and (dropping the $r=q$ pure-noise term in \eqref{s:signal-leak})
\[
 \E\!\left\{\left(\frac{U_q^*(\widetilde{\mathbf X})-U_q^*(\boldsymbol\varepsilon)}{\sqrt d}\right)^2\right\}
 \le\frac{e_q^2}{\binom nq}+\frac{L_q}{n-q+1}
 \le n^{-1+o(1)}.
\]
Since $d>n$ and $s\le Q+1=O(\log n)$, Chebyshev's inequality at width $n^{-1/6}$ yields
\[
 \sum_{q\in\Q}\PP\!\left(\left|\frac{U_q(\widetilde{\mathbf X})-U_q(\boldsymbol\varepsilon)}{\sqrt d}-\eta_q\right|>n^{-1/6}\right)
 \le s\,n^{1/3}d^{-1/2+o(1)}=o(1),
\]
and
\[
 \sum_{q\in\Q}\PP\!\left(\frac{|U_q^*(\widetilde{\mathbf X})-U_q^*(\boldsymbol\varepsilon)|}{\sqrt d}>n^{-1/6}\right)
 \le s\,n^{-2/3+o(1)}=o(L^{-4}).
\]

\paragraph{Step 2: Coupling the observed and bootstrap maxima.}
For the bootstrap maximum, $|M_0^*(\widetilde{\mathbf X})-M_0^*(\boldsymbol\varepsilon)|\le a|n^{-1}\sum_{i=1}^n\xi_i|$, whose $L^2$ norm is $a/\sqrt n\le\sqrt{Cw/n}=o(\ell_d^{-1/2})$ because $w=o(\ell_d)$ and $\ell_d^3\log n=o(n)$.
For the observed maximum, split $M_0(\widetilde{\mathbf X})=\max\{M_0^{\mathrm{in}}(\widetilde{\mathbf X}),M_0^{\mathrm{out}}(\boldsymbol\varepsilon)\}$ and $M_0(\boldsymbol\varepsilon)=\max\{M_0^{\mathrm{in}}(\boldsymbol\varepsilon),M_0^{\mathrm{out}}(\boldsymbol\varepsilon)\}$, where $M_0^{\mathrm{in}}$ takes the maximum over $j\in\mathcal S_0$ and $M_0^{\mathrm{out}}$ over $j\notin\mathcal S_0$.
Put $x_0=\sqrt{1.5\,\ell_d}$ and let $\mathbf G\sim N_d(\mathbf0,\mathbf I_d)$.
Because $a\le\sqrt{Cw}=o(\sqrt{\ell_d})$ and $k\le\sqrt d\,e^{-w}$, standard Gaussian tail bounds give
\[
 \PP\!\left(\max_{j\in\mathcal S_0}|G_j+\theta_j|>x_0\right)
 \le 2k\bigl\{1-\Phi(x_0-a)\bigr\}
 \le 2\sqrt d\,e^{-w}e^{-(x_0-a)^2/2}=o(1),
\]
similarly $\PP(\max_{j\in\mathcal S_0}|G_j|>x_0)=o(1)$, while for the $d-k\sim d$ unshifted coordinates,
\[
 \PP\!\left(\max_{j\notin\mathcal S_0}|G_j|\le x_0\right)
 =\{2\Phi(x_0)-1\}^{d-k}
 \le\exp\bigl[-2(d-k)\{1-\Phi(x_0)\}\bigr]\to0.
\]
Applying the maximum-only Gaussian comparison of Section~\ref{s:replacement} (which holds uniformly over deterministic translations) separately to $\mathcal S_0$ and $\mathcal S_0^c$ yields $\PP(M_0^{\mathrm{in}}(\widetilde{\mathbf X})>x_0)\to0$, $\PP(M_0^{\mathrm{in}}(\boldsymbol\varepsilon)>x_0)\to0$, and $\PP(M_0^{\mathrm{out}}(\boldsymbol\varepsilon)\le x_0)\to0$.
Hence $\PP\{M_0(\widetilde{\mathbf X})=M_0(\boldsymbol\varepsilon)\}\to1$.

\paragraph{Step 3: Central product normal approximation under $\boldsymbol\Sigma=\mathbf I_d$.}
In \eqref{s:target}, $H_q=d^{-1/2}\sum_{j=1}^d h_q(G_j)$ sums iid centered unit-variance terms across coordinates, with $\E(H_qH_r)=\ind\{q=r\}$.
For $Z\sim N(0,1)$, the Hermite product formula and orthogonality give
\[
 \E\{h_q(Z)^4\}=\sum_{m=0}^q\binom qm^2\binom{2m}{m}
 \le\left(\sum_{m=0}^q\binom qm 2^m\right)^2=9^q,
\]
so $\E|h_q(Z)|^3\le3^q$ by Cauchy--Schwarz.
Let $\mathbf Z_{\mathrm{ind}}=(Z_q)_{q\in\Q}\sim N_{|\Q|}(\mathbf0,\mathbf I_{|\Q|})$ be independent of $H_\infty=\mx{\mathbf G}$.
Smoothing any finite-coordinate box indicator at width $h'=d^{-1/30}$ in each coordinate (third directional derivative bounded by $Ch'^{-3}\|\cdot\|_1^3$) and replacing coordinates $(h_q(G_j))_{q\in\Q}$ one by one with independent Gaussian vectors of matching mean and covariance costs at most $Cs^3h'^{-3}d^{-1/2}3^Q+Csh'=o(1)$ since $Q=o(\ell_d)$.
To decouple $H_\infty$ from $(H_q)_{q\in\Q}$, fix any $x>0$ with $\PP(H_\infty\le x)\ge1/d$, and couple an unconditional $\mathbf G$ to the law of $\mathbf G$ conditional on $\{H_\infty\le x\}$ by replacing each coordinate with $|G_j|>x$ by an independent truncated copy.
The per-coordinate replacement probability $p_x=\PP(|G_1|>x)$ satisfies $p_x\le\ell_d/d$.
By H\"older's inequality and $\E\{h_q(Z)^4\}\le9^q$, the expected displacement of $H_q$ is at most
\[
 C\sqrt d\,9^{Q/4}\bigl\{p_x^{3/4}+p_x/(1-p_x)^{1/4}\bigr\}
 =o(h'/s),
\]
because $Q=o(\ell_d)$.
A union bound over $q\in\Q$ and subtraction across two maximum thresholds (noting that events with $\PP(H_\infty\le x)<1/d$ are negligible) establishes
\[
 \db\bigl(\La(\mathbf H),\La(\mathbf Z_{\mathrm{ind}},H_\infty)\bigr)\to0,
\]
with individual finite-margin Berry--Esseen errors at most $C(h'+3^Q/\sqrt d)=O(d^{-c})$.

\paragraph{Step 4: Joint power profile.}
Combining Steps~1--3 with Theorem~\ref{main:joint} and \eqref{s:marg}, the observed vector $((U_q(\widetilde{\mathbf X})/\sqrt d)_{q\in\Q},M_0(\widetilde{\mathbf X}))$ approaches $\La(\mathbf Z_{\mathrm{ind}}+\boldsymbol\eta,H_\infty)$ in rectangle distance, while the conditional bootstrap vector $((U_q^*(\widetilde{\mathbf X})/\sqrt d)_{q\in\Q},M_0^*(\widetilde{\mathbf X}))$ approaches the central product law $\La(\mathbf Z_{\mathrm{ind}},H_\infty)$ in probability.
For every $q\in\Q\setminus\{1\}$, the one-dimensional Berry--Esseen bound of Step~3 implies $\omega_q(x)\le Cx+C3^Q/\sqrt d$ for all $x>0$.
Substituting $h=O(n^{-\gamma/2})$ in \eqref{s:marg} together with the $n^{-1/6}$ perturbation width from Step~1 yields uniform deterministic marginal Kolmogorov bounds $\delta_l'=o(1/s)$ across all $q\in\Q\setminus\{1\}$ (and $o(1)$ for the maximum, and for $q=1$ if $1\in\Q$).
Under the central product reference $(\mathbf Z_{\mathrm{ind}},H_\infty)$, after folding odd orders as in Lemma~\ref{s:lem-level}, the union rejection probability at common marginal tail $t\in[0,1]$ is $R(t)=1-(1-t)^s$ with inverse $R^{-1}(r)=1-(1-r)^{1/s}$, whose derivative satisfies $\sup_{r\in I}|(R^{-1})'(r)|\le C_I/s$ on any fixed compact neighborhood $I\Subset(0,1)$ of $\alpha$.
Because the empirical bootstrap errors satisfy $\delta+\sum_{l=1}^s\epsilon_l=o(1)$ (and $\epsilon_l=o(1/s)$ for finite $q_l\ge2$ since $s^2\log(2s)=o(B)$), applying only the bootstrap cutoff bounds in the proof of Lemma~\ref{s:lem-level} with the central product reference yields $|R(\widehat t)-\alpha|=o_{\PP}(1)$, which together with $1/B=o(1/s)$ directly gives $\widehat t=\widehat j/B=t_s+o_{\PP}(1/s)$, bounding every finite-order marginal tail ($q_l\ge2$) within $t_s\{1+o(1)\}$ and the remaining margins (the maximum, and $q_l=1$ if $1\in\Q$) within $t_s+o(1)$.

For $Z\sim N(0,1)$ and any $\eta\in\R$, let
\[
 B_\eta^{\mathrm{even}}(t)=1-\Phi(z_t-\eta),
 \qquad
 B_\eta^{\mathrm{odd}}(t)=\PP(|Z+\eta|>z_{t/2})
 =1-\bigl\{\Phi(z_{t/2}-\eta)-\Phi(-z_{t/2}-\eta)\bigr\}.
\]
Differentiating with respect to $t\in(0,1)$ gives $(B_\eta^{\mathrm{even}})'(t)=e^{\eta z_t-\eta^2/2}$ (nonincreasing in $t$ when $\eta\ge0$, which holds at every even order since $\eta_q\ge0$) and $(B_\eta^{\mathrm{odd}})'(t)=e^{-\eta^2/2}\cosh(\eta z_{t/2})$ (nonincreasing in $t$ for every $\eta\in\R$).
Hence both functions are concave on $[0,1]$ and vanish at $t=0$, so replacing $t_s$ by $t_s\{1+o(1)\}$ changes $B_{\eta_q}^{\mathrm{even}}(t_s)$ or $B_{\eta_q}^{\mathrm{odd}}(t_s)$ by a relative $o(1)$ factor uniformly in $\eta_q$ (for $q=1$, $|\eta_1|=o(1)$ directly ensures an absolute $o(1)$ change under $t_s+o(1)$).
Write $\pi_q=1-B_{\eta_q}^{\mathrm{even}}(t_s)$ for even $q$ and $\pi_q=1-B_{\eta_q}^{\mathrm{odd}}(t_s)$ for odd $q$.
If $\sum_{q\in\Q}(1-\pi_q)$ stays bounded along a subsequence, telescoping the product shows that the upper and lower bounding nonrejection products both equal $v_s\prod_{q\in\Q}\pi_q+o(1)$.
If $\sum_{q\in\Q}(1-\pi_q)\to\infty$, both products vanish together with $v_s\prod_{q\in\Q}\pi_q$.
Applying the observed rectangle approximation to both deterministic bounding orthants yields (\ref{m:profile}).
\end{proof}

\section{Additional Simulation Results and Diagnostics}\label{sec:supp-sim}

This section provides the companion $10\%$ null calibration tables for Sections~\ref{sec:sim-one} and~\ref{sec:sim-two}, analyzes the high-dimensional conservatism of the unwhitened direct sample-mean $\ell_q$-norm competitor Vstats, presents the numerical verification of Proposition~\ref{main:fail}, reports the null calibration for Figure~\ref{fig:sim-orders}(b), and summarizes sensitivity diagnostics for the breast cancer application of Section~\ref{sec:realdata}.
All method abbreviations follow Sections~\ref{sec:sim-one} and~\ref{sec:sim-two} of the main article.

\subsection{Null Calibration at the 10\% Level and V-Statistic Calibration Analysis}

Tables~\ref{tab:supp-one-10} and~\ref{tab:supp-two-10} report the empirical null rejection percentages at the $10\%$ nominal level on the exact same simulated samples used for Tables~\ref{tab:sim-one} and~\ref{tab:sim-two} of the main article.

\begin{table}[htbp]
\centering\linespread{1.08}\small
\caption{One-sample null rejection percentages at the $10\%$ level on the same simulated samples as Table~\ref{tab:sim-one} of the main article.}\label{tab:supp-one-10}
\smallskip
\begin{tabular*}{\linewidth}{@{\extracolsep{\fill}}lrr*{8}{r}@{}}
\toprule
Errors & $n$ & $d$ & LO & Raw & Oracle & Quad & Max & HXWP & ZWS & Vstats\\
\midrule
AR & 60 & 500 & 11.10 & 11.15 & --- & 9.00 & 12.10 & 10.55 & 11.55 & 2.45\\
 & 60 & $2{,}000$ & 9.20 & 9.65 & --- & 9.90 & 10.65 & 11.60 & 10.75 & 1.50\\
 & 120 & 500 & 9.70 & 10.00 & --- & 9.10 & 9.35 & 8.65 & 10.30 & 3.20\\
 & 120 & $2{,}000$ & 10.80 & 11.05 & --- & 9.25 & 10.60 & 10.95 & 11.80 & 2.35\\
Factor & 60 & 500 & 10.25 & 9.90 & --- & 10.45 & 10.15 & 3.45 & 6.70 & 9.50\\
 & 60 & $2{,}000$ & 11.05 & 11.00 & --- & 9.55 & 9.35 & 3.60 & 6.50 & 8.70\\
 & 120 & 500 & 10.15 & 10.95 & --- & 10.75 & 10.45 & 3.60 & 6.75 & 10.20\\
 & 120 & $2{,}000$ & 10.75 & 10.10 & --- & 10.15 & 10.20 & 4.15 & 6.90 & 9.95\\
Beta & 60 & 500 & 9.55 & 9.30 & --- & 11.35 & 9.35 & 10.00 & 11.40 & 2.70\\
 & 60 & $2{,}000$ & 11.25 & 11.20 & --- & 9.50 & 9.75 & 15.60 & 11.25 & 2.65\\
 & 120 & 500 & 10.25 & 10.10 & --- & 10.00 & 10.60 & 9.40 & 10.95 & 2.90\\
 & 120 & $2{,}000$ & 9.85 & 10.05 & --- & 9.80 & 9.55 & 10.40 & 10.60 & 2.50\\
Heteroscedastic & 60 & 500 & 10.80 & 10.80 & 11.55 & 9.70 & 10.55 & 10.75 & 11.45 & 2.55\\
 & 60 & $2{,}000$ & 9.60 & 9.50 & 9.40 & 9.55 & 10.70 & 11.70 & 10.85 & 1.70\\
 & 120 & 500 & 9.45 & 9.65 & 9.85 & 9.65 & 9.20 & 8.00 & 9.70 & 3.10\\
 & 120 & $2{,}000$ & 10.60 & 10.45 & 10.40 & 9.80 & 10.40 & 10.90 & 11.80 & 2.45\\
\bottomrule
\end{tabular*}
\end{table}

\begin{table}[htbp]
\centering\linespread{1.08}\small\setlength{\tabcolsep}{2.5pt}
\caption{Two-sample null rejection percentages at the $10\%$ level on the same simulated samples as Table~\ref{tab:sim-two} of the main article.}\label{tab:supp-two-10}
\smallskip
\begin{tabular*}{\linewidth}{@{\extracolsep{\fill}}lcr*{9}{r}@{}}
\toprule
Errors & $(n_1,n_2)$ & $d$ & LO & Raw & Oracle & Quad & Max & HXWP & ZWS & WX & Vstats\\
\midrule
AR & $(100,120)$ & 500 & 9.30 & 8.10 & --- & 9.85 & 9.45 & 7.65 & 9.00 & 9.85 & 2.95\\
 & $(100,120)$ & $2{,}000$ & 11.35 & 9.45 & --- & 10.05 & 10.85 & 9.90 & 10.55 & 10.30 & 2.30\\
 & $(200,250)$ & 500 & 11.85 & 11.55 & --- & 11.05 & 9.85 & 10.35 & 9.70 & 10.90 & 6.15\\
 & $(200,250)$ & $2{,}000$ & 11.55 & 11.20 & --- & 10.45 & 11.20 & 10.10 & 11.35 & 10.50 & 2.90\\
Factor & $(100,120)$ & 500 & 7.45 & 7.95 & --- & 8.90 & 10.90 & 5.45 & 5.50 & 9.60 & 8.90\\
 & $(100,120)$ & $2{,}000$ & 7.80 & 8.20 & --- & 9.75 & 11.15 & 5.30 & 6.60 & 10.05 & 10.50\\
 & $(200,250)$ & 500 & 8.05 & 8.25 & --- & 8.60 & 10.10 & 4.90 & 5.70 & 8.60 & 9.15\\
 & $(200,250)$ & $2{,}000$ & 8.95 & 8.95 & --- & 9.45 & 9.75 & 4.75 & 5.85 & 9.55 & 9.75\\
Beta & $(100,120)$ & 500 & 10.30 & 9.65 & --- & 9.60 & 10.20 & 8.75 & 9.55 & 9.45 & 3.35\\
 & $(100,120)$ & $2{,}000$ & 11.15 & 9.45 & --- & 9.65 & 12.25 & 10.40 & 11.15 & 9.40 & 3.20\\
 & $(200,250)$ & 500 & 10.35 & 10.45 & --- & 10.70 & 10.70 & 9.20 & 10.60 & 10.60 & 4.90\\
 & $(200,250)$ & $2{,}000$ & 10.80 & 9.80 & --- & 8.90 & 10.60 & 9.90 & 10.80 & 9.15 & 3.10\\
Heteroscedastic & $(100,120)$ & 500 & 10.65 & 9.65 & 9.85 & 10.15 & 12.30 & 9.30 & 8.95 & 9.40 & 4.60\\
 & $(100,120)$ & $2{,}000$ & 10.40 & 9.15 & 8.85 & 9.55 & 11.20 & 9.25 & 9.70 & 10.05 & 2.25\\
 & $(200,250)$ & 500 & 9.40 & 10.05 & 9.15 & 10.35 & 10.25 & 8.20 & 9.50 & 11.00 & 6.55\\
 & $(200,250)$ & $2{,}000$ & 10.40 & 9.45 & 9.75 & 8.95 & 9.50 & 8.45 & 10.05 & 9.90 & 3.15\\
\bottomrule
\end{tabular*}
\end{table}

At the $10\%$ level, the calibration gaps under strong factor dependence appear cleanly without the local $5\%$ cancellation seen in one-sample ZWS: in Table~\ref{tab:supp-one-10}, HXWP drops to $3.45\%$--$4.15\%$ and ZWS drops to $6.50\%$--$6.90\%$ in the Factor model, while in Table~\ref{tab:supp-two-10} both HXWP and ZWS remain near $4.75\%$--$6.60\%$ in the five-block Factor model.
For a rank-one normal benchmark in which all coordinates share a common standard normal variable $Z$ and the estimated scales match the population variances, the normalized even-order scores approach $h_2(Z)$, $h_4(Z)$, and $h_6(Z)$.
With $c=\Phi^{-1}(0.9^{1/3})\approx1.818$ at the $10\%$ level, the exceedance sets $\{h_4(Z)>c\}$ and $\{h_6(Z)>c\}$ are contained inside $\{h_2(Z)>c\}=\{|Z|>\sqrt{1+\sqrt2\,c}\}$, so the benchmark rejection probability is $2\Phi(-\sqrt{1+\sqrt2\,c})\approx5.88\%$, closely explaining the observed conservatism of ZWS in the $\rho=0.9$ Factor setting; the analogous $5\%$ calculation gives $c=\Phi^{-1}(0.95^{1/3})\approx2.121$ and benchmark rejection probability $4.55\%$, illustrating why the distortion is masked near $5\%$.
In our implementation of HXWP and ZWS, any nonpositive variance estimate $\widehat V_q^{\mathrm{cmp}}$ triggers a zero $p$-value fallback; the simulation summaries did not log separate fallback counts, whereas across all $50$ breast cancer pathways in Section~\ref{sec:realdata} all variance estimates are strictly positive.

\paragraph{Implementation details of the competing procedures.}
Let $U_q^{\mathrm{raw}}$ denote the normalized unstandardized score (with scaling as in Sections~\ref{sec:onesample} and~\ref{sec:lo-two}), and let $R_{g,ij}$ denote the group-centered residual in group $g\in\{1,2\}$.
Writing $E_{g,r,jk}=\binom{n_g}{r}^{-1}e_r((R_{g,ij}R_{g,ik})_{i=1}^{n_g})$ ($E_{g,0,jk}=1$) and $c_{g,r}=n_g/(n_g-1)$ for $r=1$ ($c_{g,r}=1$ for $r\ne1$), the two-sample HXWP and ZWS comparators use the group-centered plug-in variance estimator
\[
 \widehat V_q^{\mathrm{cmp}}
 =n_e^q\sum_{j,k=1}^d\sum_{a+b=q}\binom qa
  \frac{c_{1,a}c_{2,b}E_{1,a,jk}E_{2,b,jk}}{(n_1)_a(n_2)_b},
\]
while in one sample HXWP uses $\sum_{j,k}E_{1,q,jk}$ with uncentered $\widetilde X_{ij}$ and ZWS uses the centered version for $q\in\{2,4,6\}$.
Setting $z_q=U_q^{\mathrm{raw}}/\sqrt{\widehat V_q^{\mathrm{cmp}}}$: HXWP sets $w=\max_j t_j^2-2\log d+\log\log d$ (with one-sample $t$ or two-sample Welch statistics $t_j$), $p_G=1-\exp\{-\exp(-w/2)/\sqrt\pi\}$, and $p_{\min}=\min\{p_G,2\Phi(-|z_q|):1\le q\le6\}$, reporting $1-(1-p_{\min})^7$; ZWS reports $1-\Phi(\max_{q\in\{2,4,6\}} f_q z_q)^3$ with $f_q=n^{q/2}/\sqrt{q!\binom nq}$ in one sample and $f_q=1$ in two samples.
WX uses $\|\overline{\mathbf X}-\overline{\mathbf Y}\|_2^2-\tr(\widehat{\boldsymbol\Sigma}_X)/n_1-\tr(\widehat{\boldsymbol\Sigma}_Y)/n_2$ and disjoint within-group paired half-differences randomized by the shared Rademacher signs (leaving the last observation unpaired in the randomization draw when $n_g$ is odd, such as $n_2=129$).
Vstats sets $c_p^{\mathrm{V}}=\max\{10^{-12},\widehat Q^*_{1-\alpha/6}(\|\mathbf W_0^*\|_p)\}$ in one sample (replacing $\mathbf W_0^*$ by $\mathbf W_V^*$ below in two samples) over $p\in\{2,3,4,5,6,\infty\}$, forms $T=\max_p\|\mathbf W\|_p/c_p^{\mathrm{V}}$, and compares $T$ against the empirical $1-\alpha$ quantile of $T^*$ in simulations (and reports the empirical upper-tail proportion at fixed $\alpha=0.05$ weights in Table~\ref{tab:realdata}).

\paragraph{Quadratic variance inflation in the unwhitened multiplier implementation.}
In the unwhitened multi-norm adaptation Vstats, which borrows the combination structure of \citet{KP} without covariance whitening, each even power $\|\mathbf W_0\|_q^q=\sum_{j=1}^d W_{0j}^q$ is a scaled V-statistic containing repeated-observation products.
In one sample, expanding diagonal and off-diagonal pairs yields the exact variance identity
\[
 \var(\|\mathbf W_0\|_2^2)
 =2\left(1-\frac1n\right)\tr(\boldsymbol\Sigma^2)+\frac1n\var(\|\widetilde{\mathbf X}_1\|_2^2).
\]
Across our AR, Beta, and Heteroscedastic simulation models, $\tr(\boldsymbol\Sigma^2)\asymp d$ and $\var(\|\widetilde{\mathbf X}_1\|_2^2)\asymp d$, so $\var(\|\mathbf W_0\|_2^2)\asymp d$.
By contrast, when Vstats is calibrated feasibly by the empirical Gaussian multiplier $\mathbf W_0^*=n^{-1/2}\sum_{i=1}^n g_i\widetilde{\mathbf X}_i$ with $g_i\stackrel{\mathrm{iid}}{\sim}N(0,1)$, the conditional law of $\mathbf W_0^*$ given the data is $N_d(\mathbf0,\widehat{\boldsymbol\Sigma})$, where $\widehat{\boldsymbol\Sigma}=n^{-1}\sum_{i=1}^n\widetilde{\mathbf X}_i\widetilde{\mathbf X}_i^\top$ has rank at most $n$.
Its conditional quadratic variance satisfies
\[
 \var^*(\|\mathbf W_0^*\|_2^2)
 =2\tr(\widehat{\boldsymbol\Sigma}^2)
 =\frac{2}{n^2}\sum_{i=1}^n\|\widetilde{\mathbf X}_i\|_2^4
  +\frac{2}{n^2}\sum_{i\ne k}(\widetilde{\mathbf X}_i^\top\widetilde{\mathbf X}_k)^2
 \ge\frac{2\{\tr(\widehat{\boldsymbol\Sigma})\}^2}{n},
\]
whose diagonal sum scales as $2(\tr\boldsymbol\Sigma)^2/n\asymp d^2/n$ in these models.
In two samples, Vstats uses the degrees-of-freedom-adjusted empirical Gaussian multiplier
\[
 \mathbf W_V^*=\sqrt{n_e}\left\{
  \frac{\sum_{i=1}^{n_1} g_i(\mathbf X_i-\overline{\mathbf X})}{\sqrt{n_1(n_1-1)}}
  -\frac{\sum_{k=1}^{n_2} g'_k(\mathbf Y_k-\overline{\mathbf Y})}{\sqrt{n_2(n_2-1)}}\right\},
\]
with independent $g_i,g'_k\sim N(0,1)$, distinct from the multiplier vector $\mathbf W^*$ in Section~\ref{sec:lo-two}.
Its conditional covariance is $\widehat{\boldsymbol\Sigma}_{\mathrm{two}}=n_e\{\widehat{\boldsymbol\Sigma}_X/n_1+\widehat{\boldsymbol\Sigma}_Y/n_2\}$ of rank at most $n_1+n_2-2$, where $\widehat{\boldsymbol\Sigma}_X=(n_1-1)^{-1}\sum_{i=1}^{n_1}(\mathbf X_i-\overline{\mathbf X})(\mathbf X_i-\overline{\mathbf X})^\top$ and $\widehat{\boldsymbol\Sigma}_Y$ is defined analogously, producing the same $d^2/n_m$ conditional variance inflation in our balanced-ratio designs where both group traces scale as $d$.
This conditional variance calculation identifies a clear source of inflation for the quadratic component in the non-factor designs (alongside $O(d/n)$ diagonal cumulant biases in non-Gaussian designs such as Beta, where $\sum_{j=1}^d\E W_{0j}^4-3d=-3d/(2n)$), consistent with the conservative rejection frequencies of the combined Vstats procedure in Tables~\ref{tab:sim-one}, \ref{tab:sim-two}, \ref{tab:supp-one-10}, and~\ref{tab:supp-two-10}; a complete rejection-rate derivation for the combined procedure would also require controlling the other norms and their joint cutoffs.
Only in the strongly spiked Factor model, where $\tr(\boldsymbol\Sigma^2)\asymp d^2$, is the $d^2/n$ rank-deficiency term masked by the leading factor variance.

\paragraph{Sensitivity to approximation settings in double precision.}
To assess sensitivity to the fixed approximation configurations used in Sections~\ref{sec:sim-one}--\ref{sec:sim-two}, we re-evaluated the LO joint test on $50$ null data sets from each of the four error models (AR, Factor, Beta, and Heteroscedastic; $200$ data sets in each of the one- and two-sample settings, $400$ overall) in double precision with $B=1{,}000$ shared Rademacher draws.
In one sample with $n=60$ and $d=500$, switching the rational-map Gauss--Legendre configuration from $(L_g,T)=(24,22)$ to $(40,38)$ changed none of the $200$ test decisions at the $5\%$ level, with maximum absolute joint $p$-value difference $0.000$.
In two samples with $n_1=100$, $n_2=120$, and $d=500$, raising $L_t$ from $3$ to $5$ likewise changed none of the $200$ test decisions at the $5\%$ level, with maximum absolute joint $p$-value difference $0.006$.
These comparisons assess sensitivity across the specified approximation settings in double precision; they do not measure error relative to exhaustive leave-out evaluation or isolate floating-point effects.
We also note that under each one-sample null design in Section~\ref{sec:sim-one}, rowwise sign symmetry makes the observed and randomly sign-flipped score vectors exchangeable; evaluating one-sample calibration under asymmetric skewed noise without rowwise sign symmetry remains outside those four designs.

\subsection{Finite-Sample Illustration of Proposition~\texorpdfstring{\ref{main:fail}}{4}}

To illustrate the three diverging regimes of Proposition~\ref{main:fail} of the main article in finite samples, we generate independent entries
\[
 X_{ij}\stackrel{\mathrm{iid}}{\sim}N(1,1),
 \qquad
 Y_{kj}\stackrel{\mathrm{iid}}{\sim}N(1,t^2),
\]
for $i,k=1,\ldots,50$, so that $n_1=n_2=50$, with standard-deviation ratios $t\in\{0.2,0.5,1.0\}$, corresponding to variance ratios $t^2\in\{0.04,0.25,1.0\}$, and dimensions $d\in\{2{,}000,5{,}000,8{,}000,12{,}000\}$.
We compare four quadratic tests for $T_2$ at the $5\%$ level in double precision using $B=1{,}000$ Rademacher draws per data set across $2{,}000$ replications.
Cross LO uses our proposed cross-sample rule with leave-out denominators $V_j(I,J)$ evaluated at Taylor degree $L_t=3$.
Two other schemes pair the observed LO score $T_2$ with separately weighted bootstrap draws sharing the same leave-out denominators $V_j(I,J)$ at $L_t=3$, either uncentered using $\xi_i^X X_{ij}-\xi_k^Y Y_{kj}$, denoted Separate, or group-centered using $\xi_i^X(X_{ij}-\overline X_j)-\xi_k^Y(Y_{kj}-\overline Y_j)$, denoted Demean.
Full uses the cross-sample rule with full-sample Welch denominators $V_j$ in both the observed and bootstrap scores.

\begin{table}[htbp]
\centering\linespread{1.08}\small
\caption{Null rejection percentages at the $5\%$ level for the two-sample quadratic score $T_2$ in the unified Gaussian model of Proposition~\ref{main:fail} with $n_1=n_2=50$.}\label{tab:supp-fail}
\smallskip
\begin{tabular*}{.88\linewidth}{@{\extracolsep{\fill}}cr*{4}{r}@{}}
\toprule
$t$ & $d$ & Cross LO & Separate & Demean & Full\\
\midrule
0.2 & $2{,}000$ & 4.40 & 0.00 & 2.80 & 33.75\\
0.2 & $5{,}000$ & 5.15 & 0.00 & 2.05 & 59.35\\
0.2 & $8{,}000$ & 4.50 & 0.00 & 0.95 & 75.85\\
0.2 & $12{,}000$ & 4.95 & 0.00 & 0.70 & 90.25\\
0.5 & $5{,}000$ & 5.00 & 0.00 & 1.95 & 40.05\\
0.5 & $12{,}000$ & 4.70 & 0.00 & 0.60 & 66.90\\
1.0 & $12{,}000$ & 5.70 & 0.00 & 1.45 & 47.20\\
\bottomrule
\end{tabular*}
\end{table}

Table~\ref{tab:supp-fail} separates all three asymptotic regimes cleanly as $d/n^2$ grows.
Cross LO remains calibrated between $4.40\%$ and $5.70\%$ across all seven settings.
Separate collapses immediately to $0\%$, Demean becomes increasingly conservative down to $0.60\%$--$1.45\%$ across all three values of $t$ at $d=12{,}000$, and Full suffers severe size inflation, reaching $90.25\%$ at $t=0.2$, $66.90\%$ at $t=0.5$, and $47.20\%$ even under equal variances at $t=1.0$.
Rescaling scores and cutoffs by $d^{-1/2}$ at $t=0.2$ and $d=12{,}000$ confirms the mechanism of Proposition~\ref{main:fail}: Cross LO keeps the observed mean near zero at $0.025$ with median $95$th-percentile bootstrap cutoff $1.80$, Separate and Demean inflate the median bootstrap cutoff to $466.87$ and $2.79$, respectively, and Full leaves the median cutoff near $1.70$ while shifting the observed mean upward to $3.053$ (Monte Carlo standard error $0.024$), closely matching its exact finite-sample expectation $3.033$ obtained by integrating the reciprocal of the weighted sum of two independent chi-squared variables, while the first-order asymptotic expansion gives $2.869$.

\subsection{Null Calibration for Section~\texorpdfstring{\ref{sec:sim-orders}}{5.3}}\label{sec:supp-growing}

For Figure~\ref{fig:sim-orders}(a) ($n=120$, $d=10{,}000$, standard normal errors, $2{,}000$ replications), the $5\%$ null rejection rates at $a=0$ are $5.45\%$ for $A_6$, $5.55\%$ for $A_6\setminus\{1\}$, $5.00\%$ for $|U_1|$, and $4.30\%$ for $M_0$.
Table~\ref{tab:supp-growing} reports the empirical null rejection percentages at the $5\%$ level across $2{,}000$ replications with $B=1{,}000$ Rademacher draws for the sparse-impulse model of Figure~\ref{fig:sim-orders}(b) in Section~\ref{sec:sim-orders} of the main article; Figure~\ref{fig:sim-orders}(b) plots alternative power for every $Q\in\{1,\ldots,12\}$, Table~\ref{tab:supp-growing} displays even upper orders $Q\in\{2,4,\ldots,12\}$ under $H_0$, and null rejection rates for all $Q\in\{1,\ldots,12\}$ are archived in the replication output.
Across all three sample-dimension scales and every upper order $Q\in\{1,\ldots,12\}$, the joint multiplier bootstrap maintains empirical size between $4.30\%$ and $5.90\%$.
At the largest scale with $n=100$ and $d=40{,}000$, under the alternative the standalone maximum $M_0$ achieves $6.40\%$ power and standalone $U_{12}$ achieves $59.50\%$ power, whereas the jointly calibrated test $A_{12}$ reaches $98.10\%$.

\begin{table}[htbp]
\centering\linespread{1.08}\small
\caption{Empirical null rejection percentages at the $5\%$ level for the growing-order collections $A_Q=\{1,\ldots,Q,\infty\}$ in Figure~\ref{fig:sim-orders}(b) across $2{,}000$ replications.}\label{tab:supp-growing}
\smallskip
\begin{tabular*}{.92\linewidth}{@{\extracolsep{\fill}}rr*{8}{r}@{}}
\toprule
$n$ & $d$ & $A_2$ & $A_4$ & $A_6$ & $A_8$ & $A_{10}$ & $A_{12}$ & $U_{12}$ & $M_0$\\
\midrule
25 & $10{,}000$ & 5.05 & 4.90 & 5.15 & 5.20 & 5.60 & 5.90 & 5.05 & 4.65\\
50 & $20{,}000$ & 5.45 & 4.75 & 5.30 & 5.15 & 5.00 & 5.05 & 4.25 & 5.20\\
100 & $40{,}000$ & 4.40 & 4.75 & 5.05 & 5.30 & 5.40 & 5.60 & 5.20 & 5.35\\
\bottomrule
\end{tabular*}
\end{table}

\subsection{Diagnostics for the Breast Cancer Pathway Application}\label{sec:supp-real}

We summarize five supplementary diagnostics for the analysis of GSE25066 in Section~\ref{sec:realdata} using $B=5{,}000$ shared Rademacher draws.
First, on the $3{,}977$-gene Hallmark union, Algorithm~\ref{alg:cutoff} places the initial marginal $95$th-percentile cutoffs at ascending rank $4{,}750$, which covers $3{,}880/5{,}000=77.60\%$ of the joint bootstrap draws simultaneously.
Raising the common quantile level to $\widehat u=4{,}942/5{,}000=0.9884$ brings joint bootstrap coverage to $4{,}750/5{,}000=95.00\%$, compared with the Bonferroni marginal tail $0.05/7\approx0.00714$ at ascending rank $4{,}965$.
Second, repeating the two-sample LO analysis across Taylor degrees $L_t\in\{3,4,5\}$ with identical multipliers produces the exact same $32$ unadjusted rejections at the $5\%$ level, confirming stability of the rejected pathway set across these approximation degrees.
Across all $51$ gene sets, the maximum absolute change in LO joint $p$-value relative to $L_t=3$ is $0.0188$ at $L_t=4$ and $0.0282$ at $L_t=5$, both occurring on the reactive oxygen species pathway where all three $p$-values exceed $0.09$; note that although individual extreme deletion subsets can exhibit smaller Taylor-to-exact weight ratios while staying inside $-0.7859\le\delta\le0.0909$ at $q=6$ across all $3{,}977$ genes (so $|\delta|<1$ everywhere), these checks quantify sensitivity of joint $p$-values and stability of the $5\%$ rejection set across the three Taylor degrees.
Third, omitting the linear score $|T_1|$ and recalibrating the remaining six scores on the same multipliers increases the LO joint $p$-value for apical surface from $0.0108$ to $0.0922$ (across all $50$ Hallmark pathways, omitting $|T_1|$ yields $36$ unadjusted rejections at the $5\%$ level, reflecting the trade-off between losing directional sensitivity on pathways like apical surface and reducing multiplicity on undirected pathways).
Fourth, as a descriptive check on Assumption~\ref{ass:kappa}, let $A=\widehat{\boldsymbol\Sigma}_X/68+\widehat{\boldsymbol\Sigma}_Y/129$ using unbiased within-group sample covariances and define the empirical contrast correlation matrix $\widehat{\mathbf R}=\diag(A)^{-1/2}A\diag(A)^{-1/2}$ (with sums below including diagonal entries).
The empirical odd-order cancellation ratios $\widehat\kappa_q=\sum_{j,l}|\widehat R_{jl}|^q/\sum_{j,l}\widehat R_{jl}^q$ across the $50$ pathways range over $[1.02,7.17]$ at $q=1$ (median $2.93$), $[1.00,1.53]$ at $q=3$, and $[1.00,1.06]$ at $q=5$, while on the $3{,}977$-gene union $\widehat\kappa_1=30.00$, $\widehat\kappa_3=4.21$, and $\widehat\kappa_5=1.60$ (where $|T_1|$ alone has $p=0.7436$ and omitting $|T_1|$ changes the LO union $p$-value from $0.0032$ to $0.0024$).
Fifth, we report signed observed leave-out linear scores $T_1$ (at $L_t=3$, which are scale-weighted sums across genes) for direction together with leading raw gene mean differences (pCR minus RD): the test uses $|T_1|$ after summation across genes so opposing gene contributions can cancel, whereas even-order scores are invariant to coordinatewise sign flips but may take negative values.
For the representative pathways, E2F targets has $T_1=+287.23$, MYC targets v1 has $T_1=+219.44$, G2M checkpoint has $T_1=+244.69$ (with all intermediate LO marginal $p$-values for $T_3,T_4,T_5$ at most $0.0018$ across these three proliferation hallmarks), and early estrogen response has $T_1=-100.21$ with \textit{CCND1} difference $-0.916$, while KRAS signaling up has highest-absolute-Welch-statistic gene \textit{MMP11} with difference $-0.549$.

\end{document}